\documentclass[11pt]{article}

\usepackage[margin=1in]{geometry}
\usepackage{amsmath,amssymb,mathtools,amsthm}
\usepackage{booktabs,tabularx,array}
\usepackage{graphicx}
\usepackage{enumitem}
\usepackage{microtype}
\usepackage{float}
\usepackage{setspace}
\usepackage[authoryear,round]{natbib}

\AtBeginDocument{\setlength{\abovedisplayskip}{10pt plus 3pt minus 3pt}%
\setlength{\belowdisplayskip}{10pt plus 3pt minus 3pt}%
\setlength{\abovedisplayshortskip}{2pt plus 2pt}%
\setlength{\belowdisplayshortskip}{5pt plus 2pt minus 2pt}}
\setlist[itemize]{leftmargin=1.5em,itemsep=0.2em,topsep=0.25em}
\setlist[enumerate]{leftmargin=1.7em,itemsep=0.2em,topsep=0.25em}

\theoremstyle{plain}
\newtheorem{theorem}{Theorem}
\newtheorem{proposition}{Proposition}

\newtheorem{corollary}{Corollary}
\theoremstyle{definition}
\newtheorem{example}{Example}
\theoremstyle{plain}

\theoremstyle{definition}
\newtheorem{definition}{Definition}
\newtheorem{assumption}{Assumption}

\theoremstyle{remark}
\newtheorem{remark}{Remark}

\newcommand{\E}{\mathbb{E}}
\makeatletter
\newcommand{\px}{\mathpalette\pxaux{}}
\newcommand{\pxaux}[2]{\mathord{\vbox{\offinterlineskip\ialign{\hfil##\hfil\cr\hbox{\kern.12ex\scalebox{\ifx#1\scriptstyle .88\else\ifx#1\scriptscriptstyle .73\else 1.10\fi\fi}{$\m@th\scriptscriptstyle\circ$}}\cr\noalign{\kern.08ex}\hbox{$\m@th#1x$}\cr}}}}
\makeatother
\newcommand{\Prob}{\mathbb{P}}

\newcommand{\D}{\mathcal{D}}
\newcommand{\T}{\mathcal{T}}
\newcommand{\Sg}{\mathcal{S}}

\newcommand{\X}{\mathcal{X}}
\newcommand{\Y}{\mathcal{Y}}

\begin{document}

\title{Joint Mechanism and Information Design:\\ Information, Incentives, and Economic Coordination}
\author{Guoqiang Tian\\Department of Economics, Texas A\&M University}
\date{First draft: October, 2026; Revised December 11, 2026}
\maketitle
\begin{abstract}
Economic coordination involves three interdependent dimensions: knowledge, incentives, and economic organization. Integrating insights from Hayek, Hurwicz, Coase, and Williamson, we study joint mechanism and information design with hidden information, screening, hidden actions, private learning, partial verification, endogenous information-production technology, and disclosure. Guided by structural invariance and genuine implementation, we examine which established theoretical results survive, which change and why, and what new economic relationships emerge. We establish a revelation principle and characterize joint incentives through choice obedience and global integral monotonicity. Under additional conditions, we obtain choice first-order conditions and a reporting envelope with a verification wedge; under quasilinearity and regularity, we derive verification-adjusted virtual surplus. The epistemic and incentive values of information need not coincide; institutional value ordering follows from replication of contractual information across truthful and jointly deviating paths. Information technology and disclosure share a common payoff-and-incentive valuation, but independent information production can limit the applicability of convex optimization, whereas finite conditional disclosure retains its linear-programming structure. We identify when institutional instruments can substitute for one another and when selective disclosure has independent economic value. Applications to AI oversight, fund ratings, and procurement reveal new relationships among information, implementation costs, and economic allocation. Joint design thus deepens our understanding of economic coordination and provides a theoretical foundation for more effective institutions.
\end{abstract}



\setcounter{tocdepth}{2}
\tableofcontents

\section{Introduction}

Information is central to economic coordination. \citet{Hayek1945} emphasized the epistemic role of information in the communication and utilization of dispersed knowledge, whereas \citet{Hurwicz1960,Hurwicz1972,Hurwicz1973} formalized the informational requirements of economic mechanisms and examined their relationship with incentives and resource allocation. \citet{Coase1937,Coase1960} and \citet{Williamson1975,Williamson1985} further emphasized the costs and comparative institutional arrangements through which economic activity is organized. These complementary perspectives illuminate how the interdependence of information and incentives shapes economic coordination.

As \citet[p.~27]{Hurwicz1973} observed, ``The proper integration of the information and incentive aspects of resource allocation models is perhaps the major unsolved problem in the theory of mechanism design.'' Information serves both epistemic and institutional functions. It shapes beliefs and economic decisions, provides a basis for incentives and implementation, and is itself produced through economic activity. At the system level, these relationships underlie the joint evolution of resource and information allocation through recursive feedback \citep{TianInformationalEvolution2026}. At the institutional level, they imply that the implementation of economic decisions, information-production technology, and information utilization cannot generally be designed independently. Joint mechanism and information design provides a framework for examining these interdependencies and their implications for economic coordination.

\begin{figure}[H]
\centering
\singlespacing
{\setlength{\unitlength}{1pt}\scriptsize
\begin{picture}(448,168)
\put(0,130){\framebox(144,34){\shortstack{Hayek\\Dispersed knowledge\\Knowledge utilization}}}
\put(152,130){\framebox(144,34){\shortstack{Hurwicz\\Informational requirements\\Incentives and implementation}}}
\put(304,130){\framebox(144,34){\shortstack{Coase--Williamson\\Institutional costs\\Economic organization}}}
\multiput(72,122)(152,0){3}{\line(0,1){8}}
\put(72,122){\line(1,0){304}}
\put(224,122){\vector(0,-1){7}}
\put(25,98){\framebox(398,17){\textbf{Information, Incentives, and Economic Coordination}}}
\put(224,98){\vector(0,-1){7}}
\put(25,74){\framebox(398,17){\textbf{Organization of Economic Activity}}}
\put(224,74){\vector(0,-1){7}}
\put(0,19){\framebox(448,48){}}
\put(224,59){\makebox(0,0){\textbf{Joint Mechanism and Information Design}}}
\put(0,51){\line(1,0){448}}
\put(149,19){\line(0,1){32}}
\put(299,19){\line(0,1){32}}
\put(74,35){\makebox(0,0){\shortstack{Implementation of\\Economic Decisions}}}
\put(224,35){\makebox(0,0){\shortstack{Information-Production\\Technology}}}
\put(374,35){\makebox(0,0){\shortstack{Information Utilization\\(Disclosure)}}}
\put(224,19){\line(0,-1){4}}
\put(112,15){\line(1,0){224}}
\put(112,15){\vector(0,-1){5}}
\put(336,15){\vector(0,-1){5}}
\put(112,5){\makebox(0,0){\textbf{Economic Understanding}}}
\put(336,5){\makebox(0,0){\textbf{Institutional Effectiveness}}}
\end{picture}}
\caption{Intellectual foundations of joint institutional design: integrating information, incentives, and economic organization to deepen economic understanding and improve institutional effectiveness.}
\label{fig:intellectual_roadmap}
\end{figure}
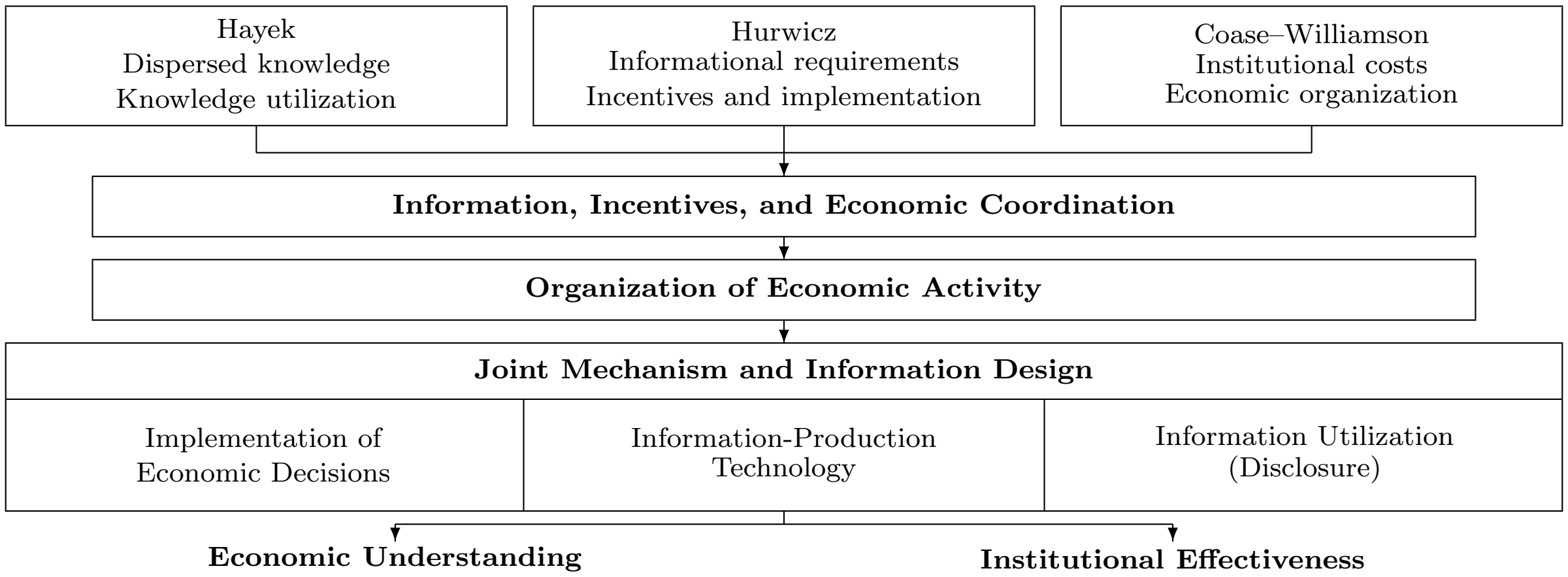

Two fundamental considerations in Hurwicz's work guide this integration: structural invariance and genuine implementation. As \citet[p.~238]{Hurwicz1962Structural} emphasizes, ``The concept of structure is relative to the domain of modifications anticipated.'' Changes in economic decisions (function values) are fundamentally different from changes in decision rules (functions). Economic relationships established when particular institutional dimensions are treated separately need not remain invariant when they become jointly endogenous. Consequently, policies or institutions designed on the basis of the original economic structure may no longer implement or achieve their intended objectives. In his 2007 Nobel lecture, \citet{Hurwicz2008Guardians} emphasizes the distinction between the strategies prescribed by an institution and those actually available to its participants. Joint design serves a dual purpose: it provides a basis for designing more effective institutions and deepens our understanding of the economic relationships underlying established theories. By jointly endogenizing interdependent institutional decisions, we examine which theoretical results survive, which cease to hold and why, and what new economic relationships and analytical methods emerge. Our analysis of joint implementation addresses the concern for institutional effectiveness within the specified domains of feasible deviations.

The economic value of information depends not only on what can be learned but also on what can be implemented. When economic behavior determines the possibilities for information production, information technology and information utilization become interdependent with economic incentives and resource allocation. Effective institutional design therefore requires identifying not only the economic functions of individual institutional instruments, but also the extent to which these functions are complementary or substitutable. Information that improves knowledge of economic fundamentals may be ineffective in distinguishing desired behavior from privately profitable deviations; conversely, evidence with little epistemic value may sustain incentive-compatible arrangements.

This paper seeks to integrate these economic insights and develop their implications within a formal framework of joint mechanism and information design. We jointly consider hidden information and screening, hidden actions (privately implemented, noncontractible choices), private learning, partial verification, endogenous information-production technology, and information disclosure. These factors have been studied individually or in various combinations; their joint treatment here is motivated by the interdependence of their economic functions rather than by generality alone. Verification restricts substantiable reports, privately implemented allocations affect the evidence that can be produced, and disclosure and rewards determine the payoff consequences of reporting and private-choice deviations. Reporting incentives consequently depend on subsequent private-choice opportunities, while private-choice incentives depend on information production and utilization. Even within lawful economic activity, verification of a report does not by itself ensure obedience to the associated recommendation. How should interdependent institutional instruments be jointly designed to improve economic coordination? This is the central question of the paper.

To give these economic insights a common analytical foundation, we first examine what economic decisions can be implemented when private information, actual choices, and information-production possibilities are jointly relevant to incentives. General, potentially infinite-dimensional allocation spaces accommodate consumption, production, services, and assignments of private and public goods under joint allocation constraints. The framework allows multiple agents, interdependent and non-quasilinear preferences, correlated private information, and heterogeneous beliefs without imposing a common prior. Private types encompass allocation capacities, preferences, beliefs, private-signal characteristics, and information-production capacities, all of which may vary jointly. The designer selects an allocation rule, an information-production technology, a disclosure rule, and a reward rule. Privately implemented economic choices affect the evidence produced, subject to true private capacities, while the primitive private-signal law is taken as given.

Matching recommendations alone need not preserve actual choices or their informational consequences. We formulate joint Bayesian Nash equilibrium (JBNE) and joint Bayesian incentive compatibility (JBIC), and reestablish the Revelation Principle under the stated correspondence conditions (Theorem~\ref{thm:GM_static_revelation}). For scalar-indexed private types with one-sided verification, Theorem~\ref{thm:GM_verified_scalar_CO_GIM} provides necessary and sufficient conditions for JBIC in terms of choice obedience (CO) and global integral monotonicity (GIM). Crucially, agents may jointly deviate from truthful reporting and prescribed choices. We also derive nested incentive restrictions and a directional first-order characterization of CO under additional regularity. Partial verification changes the reporting deviations underlying the usual envelope equality, introducing a nonnegative verification wedge; the ordinary envelope form is recovered when this wedge vanishes.

How does this joint incentive structure affect the costs and effectiveness of economic institutions? We establish a conditional rent identity, revenue equivalence, and a verification-adjusted virtual-surplus representation (Theorem~\ref{thm:multiagent_virtual_surplus}). Drawing on the Coase--Williamson transaction-cost perspective, we compare first-, second-, third-, and fourth-best institutional arrangements in terms of information rents, implementation costs, and allocation distortions. Hidden information restricts implementable allocations and contracts through reporting incentives and generates rent adjustments, while hidden actions also restrict implementable allocations and contracts through choice incentives, without necessarily introducing a separate additive rent. Partial verification restricts reporting deviations and shapes information rents. Peer information can discipline reporting under predictive separation, but with continuous types first-order gains from small deviations can dominate second-order quadratic-score losses regardless of the finite score weight (Theorem~\ref{thm:dynamic_peer_discipline}). Even conditionally independent evidence can induce coupled private-choice incentives through a common reward system.

Our central contribution concerns the institutional value of information and the organization of economic activity. Information-production technology, disclosure, allocations, and rewards must be evaluated jointly because the evidence attainable from economic behavior determines the incentives that can be provided. We distinguish posterior consistency, technological attainability, and joint incentive compatibility. Bayes plausibility alone does not ensure technological attainability. We establish existence of joint optimal design, characterize continuity of optimal values by necessary and sufficient conditions, and establish upper hemicontinuity of optimal-rule correspondences under these conditions (Theorem~\ref{thm:recursive_information_design} and Proposition~\ref{prop:GM_joint_information_transfer}). An institutional ordering of information technologies based on replication of contractual record laws across truthful and jointly deviating paths preserves implementable contracts and orders optimized values (Theorem~\ref{prop:GM_information_production_dominance}). Greater statistical informativeness along the recommended path can nevertheless yield strictly lower institutional value.

The interdependence of institutional instruments also affects the applicability of established optimization methods. Information technology and disclosure share a common payoff-and-incentive valuation but exhibit different optimization structures. We establish componentwise necessary and global sufficient conditions for conditionally optimal information technology (Theorem~\ref{thm:GM_optimal_information_production}) and necessary and sufficient dual conditions for optimal finite disclosure (Theorem~\ref{thm:GM_general_optimal_disclosure}). Conditional optimization over independent information technologies is multilinear and may exhibit a strict duality gap even with convex individual capacities, whereas finite conditional disclosure is a linear program with evidence scores incorporating the shadow values of joint incentive constraints. Information technology determines the possibilities for information utilization, while optimal utilization determines its institutional value. The independent value of selective disclosure depends on the availability of institutional substitutes. We further establish payoff-replication and atomless-evidence purification conditions under which redesigned rewards can substitute for selective disclosure while preserving implementation and payoffs. Restrictions on rewards or nonlinear payoffs with atomic evidence can make selective disclosure strictly valuable. Payoff invariance, incentive-gap invariance, and implementability invariance are distinct; even incentive-gap invariance does not ensure separability of optimal design.

\paragraph{Economic Applications.}
Three applications illustrate how the interdependence of information and incentives affects economic coordination. In scalable AI oversight, better behavioral evidence need not resolve supervisory certification incentives. In fund performance ratings, precise information production and selective public disclosure can be jointly optimal even when hidden-action incentives are slack. In procurement, superior evidence-production capacity can make a physically more costly supplier optimal, even with costless full disclosure. Together, these applications show how information design affects implementability, implementation costs, and resource allocation.

\paragraph{Related Literature.}

The paper relates to partial verification and mechanisms with evidence \citep{GreenLaffont1986,Tian1989,Tian1993,BenPorathDekelLipman2019}, report-dependent probabilistic testing and joint screening and costly inspection \citep{BallKattwinkel2025,AhmadzadehWaizmann2026}, acquisition of stochastic evidence, including privately chosen signal distributions \citep{BenPorathDekelLipman2026}, and information design with endogenous state verification \citep{Yang2026}. We distinguish report verification from contractual evidence production, jointly designing technology within true private capacities and its disclosure when actual choices affect evidence.

The analysis also relates to screening and moral hazard \citep{Holmstrom1979,LaffontTirole1986,Picard1987,GuesneriePicardRey1989} and endogenous information acquisition, which interacts with allocative efficiency and contractual incentives \citep{BergemannValimaki2002,Szalay2009}. Related work jointly designs monitoring and contracts \citep{GeorgiadisSzentes2020,LiYang2020}, studies monitoring for dynamic screening and incentives \citep{Bhaskar2025}, and uses peer information to induce effort and truthful reports \citep{Azrieli2021}. Here private capacities constrain evidence production, and common disclosure must sustain joint reporting and private-choice incentives, linking monitoring to screening rents. Our institutional ordering complements statistical and contractual comparisons of information \citep{Blackwell1953,Gjesdal1982,Kim1995,BergemannMorris2016} by ranking attainable contractual experiments through replication across truthful and jointly deviating paths.

Information design includes Bayesian persuasion of privately chosen actions through committed experiments \citep{KamenicaGentzkow2011,BergemannMorris2019}, moral hazard \citep{Higashi2024,SaeediShourideh2026}, and joint screening and persuasion \citep{BergemannHeumannMorris2026,BergemannHeumannMorrisJPE2026}. Whereas \citet*{BergemannHeumannMorris2026} establish a common linear optimization structure through majorization and quantile functions, we show that this convex optimization structure need not survive when the organization of information production becomes endogenous. Information disclosure also affects economic performance through its implications for risk sharing and capital formation \citep{CarvajalRostekSublet2018}. We distinguish production of action-dependent evidence from disclosure, evaluate both through joint incentives, and identify when alternative contractual instruments replicate disclosure's payoff and incentive effects. Unlike strategic disclosure with adaptable terms of trade \citep{AliKleinerZhang2026} or evidence design under voluntary disclosure \citep{Shishkin2026}, the designer commits to a disclosure rule over action-dependent evidence.

In AI-agent mechanism design, \citet{BergemannKohMorris2026} study honesty and obedience under privately known alignment and capabilities, deriving nested incentive restrictions and peer-discipline results. Privately known action capacities constitute hidden information; noncontractibility of actual choices is distinct. Their baseline rewards can depend directly on actual actions, whereas here jointly designed evidence and rewards must sustain noncontractible choices. To our knowledge, existing static work has not jointly treated screening, noncontractible actions, private learning, partial report verification, and endogenous information-production technology and disclosure. Verification changes the reporting envelope, while evidence used to induce private choices can affect screening rents and optimal information institutions.

Dynamic mechanism design \citep{PavanSegalToikka2014,EsoSzentes2017} studies intertemporal incentives. Related work in this research program examines joint resource and information allocation and endogenous future feasibility at the system level \citep{TianInformationalEvolution2026}, and general dynamic contracting and information design with hidden actions but without partial report verification \citep{TianGeneralDynamic2026}. Here we isolate static interdependence of information production, utilization, and joint incentives: dynamic mechanisms can additionally use informational feedback for continuation incentives, whereas committed terminal rewards and penalties contingent on post-choice contractual evidence govern current incentives here. Partial report verification is distinct; the conventional reporting envelope is recovered when the verification wedge vanishes.

The remainder of the paper is organized as follows. Section~2 specifies the economic environment and verification. Section~3 defines indirect and direct mechanisms, JBNE and JBIC, and establishes the Revelation Principle. Section~4 studies joint incentives and institutional costs through optimal mechanism design. Section~5 examines information value and institutional organization through joint optimal mechanism and information design. Section~6 develops the three applications. Section~7 concludes.

\section{Economic Environment}

We consider a static multi-agent economy with privately known
types, hidden and noncontractible choices of actual allocations,
and partial verification of reports. The economy distinguishes privately held knowledge from the capacity to generate evidence about economic activity, and distinguishes recommended allocations from actual choices. These distinctions capture the dual role of information in guiding economic choices and providing incentives for their implementation.

\subsection{Economic primitives, preferences, and information}

Let $N=\{1,\ldots,n\}$ denote the finite set of agents and $\theta\in\Theta$ the payoff-relevant state. For each $i\in N$, let $X_i$ be agent $i$'s allocation-coordinate space, and set
\(
X:=\prod_{i\in N}X_i.
\)
Allocation coordinates may represent consumption, production, services, or assignments of private or public goods; they may be multidimensional or infinite-dimensional and need not be nonnegative. The designer's \emph{allocation-authorization boundary} $A\subseteq X$ incorporates joint resource-balance, production, and capacity constraints. Recommended and actual allocations satisfy $\px{}\in A$ and $x\in X$, respectively, with possibly $x\notin A$.

All primitive, message, allocation, and outcome spaces are standard Borel spaces. Primitive uncertainty and mechanism randomization are defined on $(\Omega,\mathcal A,\mathbb P)$. All functions, correspondences, strategies, random variables, stochastic kernels, and induced mappings are measurable with respect to their domains, codomains, and relevant information $\sigma$-algebras; conditional laws admit regular probability-kernel versions. Function spaces and collections of subsets carry measurable structures supporting the stated mappings and kernels.

For a measurable space $B$, $\Delta(B)$ denotes the set of probability measures on $B$. For sets $A$ and $B$, $A^B$ denotes the space of functions from $B$ to $A$. We write $\mathbb P(B\mid\mathbf c;\boldsymbol\eta)$ for the probability of an event $B$, where $\mathbf c$ denotes conditioning information and $\boldsymbol\eta$ denotes parameters; this convention also applies to conditional probability measures with indices or superscripts. A hat denotes a report or deviation; random variables and their realizations are distinguished by the probabilistic context rather than by extra adornments.

Agent $i$'s \emph{payoff function} is $u_i\in U_i:=\{u:X\times\Theta\times\mathbb R\to\mathbb R\}$, which need not be quasilinear. Where specified, the designer's payoff is $u_P:X\times\Theta\times\mathbb R^n\to\mathbb R$. Joint authorization through $A$ couples recommended allocations through resource or production constraints, whereas payoff interdependence through $u_i(x,\theta,t_i)$ captures strategic complements, substitutes, congestion, competition, or coordination even without binding joint constraints. Neither presumes observability of others' actual choices.

Each agent privately observes a five-component type
\(\tau_i=(\mathcal X_i,u_i,b_i,\mathcal S_i,\mathcal Y_i)\in T_i,\)
where
\(T_i\subseteq(2^{X_i}\setminus\{\varnothing\})\times U_i\times B_i\times S_i\times Y_i.\)
The five components represent private allocation capacity, preferences, subjective beliefs, private-signal characteristics, and information-production capacity, respectively. They may be correlated and non-scalar.

The privately known capacity $\mathcal X_i=\mathcal X_i(\tau_i)$ restricts actual choices to $x_i\in\mathcal X_i(\tau_i)$, independently of the report $\widehat\tau_i$. Private knowledge of allocation capacity constitutes hidden information, whereas the privately implemented, noncontractible choice within that capacity constitutes hidden action. Reports may affect recommendations but do not guarantee obedience. Let $T:=\prod_{i\in N}T_i$, $T_{-i}:=\prod_{j\ne i}T_j$, and $\tau=(\tau_i)_{i\in N}\in T$. An agent's belief satisfies $b_i\in B_i\subseteq\Delta(\Theta\times T_{-i})$. An initial reference joint law for $(\theta,\tau)$ is $\mathbb P_0\in\Delta(\Theta\times T)$. This law allows correlation across agents and with the state. No common-prior restriction is imposed: interim incentive comparisons use $b_i$, whereas ex ante outcome laws use $\mathbb P_0$.

Let $s=(s_i)_{i\in N}\in S$, $y=(y_i)_{i\in N}\in Y$, and $d\in D$ denote private signals, produced information, and disclosed information, respectively; $Y$ is the product of the individual realized-information spaces. The corresponding conditional kernels $\mathcal S$, $\mathcal Y$, and $\mathcal D$ take values in $\Delta(S)$, $\Delta(Y)$, and $\Delta(D)$. For a probability measure $\mu$ on $Y$, write $\mu_i$ for its marginal on the $i$-th coordinate; the same subscript convention applies to conditional probability kernels, with parentheses distinguishing $(\mathcal Y)_i$ from the capacity $\mathcal Y_i$.

The kernel $\mathcal S$ is the primitive private-signal law, whereas $\mathcal Y$ governs evidence production and $\mathcal D$ its disclosure. The selected information-production technology $\mathcal Y$ is subject to true-type technological restrictions. As formalized in Section~3.1, produced-information components are conditionally independent given the inputs of the information-production kernel. This restriction does not impose independence on types, signals, or allocations; the joint private-signal kernel need not factor across agents. Each agent observes only its own $s_i$, and the restriction does not presume that the designer observes the hidden conditioning variables. Information-acquisition effort, when modeled, is a component of the allocation choice $x_i$, not a separate primitive decision stage. Produced information may depend on $x$, including when $x\ne\px{}$; information production and disclosure remain distinct operations.

Let $t=(t_i)_{i\in N}\in\mathbb R^n$ be the terminal reward profile, with agent payoff $u_i(x,\theta,t_i)$. A monetary interpretation allows signed transfers ($t_i>0$ received, $t_i<0$ paid), including taxes and subsidies, without requiring budget balance; more generally $t_i$ may represent a real-valued reward. The reward rule does not restrict the dimension or economic composition of $X$. The settlement record $d$ is available for contracted rewards, whereas $y$ and $x$ need not be directly contractible.\footnote{The designer may choose no, partial, or full disclosure when these policies belong to the disclosure domain; none is presumed optimal. Exogenous information-production technology or disclosure rules close a choice margin without making the associated information constant.}

\begin{remark}\label{rem:GM_nested_economic_environments}
The framework covers exchange and production economies, screening, hidden choices, and information-intensive organizations. Private variation in $u_i$ yields conventional screening. Privately chosen actual allocations create a hidden-action problem; variation in allocation capacity $\mathcal X_i$, beliefs $b_i$, private-signal characteristics $\mathcal S_i$, or information-production capacity $\mathcal Y_i$ creates additional frictions. These dimensions may vary jointly. Principal--agent contracting is one application, not a defining assumption of the economy.
\end{remark}

\subsection{Partial verification}

\emph{Partial verification} reflects an asymmetry in substantiation: an agent may withhold evidence of its private characteristics but cannot substantiate claims unsupported by its true type. This asymmetry restricts reporting deviations without requiring full observability of private information \citep{GreenLaffont1986,Tian1989,Tian1993,BenPorathDekelLipman2019,BergemannKohMorris2026}.
\begin{definition}[Verification preorder]\label{def:GM_verification_preorder}
For each $i\in N$, a \emph{verification preorder} $\succeq_i$ is a reflexive and transitive relation on $T_i$. Its verifiable-report correspondence is
\(\mathcal T_i(\tau_i):=\{\widehat\tau_i\in T_i:\tau_i\succeq_i\widehat\tau_i\},\; \tau_i\in T_i.\)
The relation $\tau_i\succeq_i\widehat\tau_i$ means that type $\tau_i$ can substantiate claims or pass verification tests available to $\widehat\tau_i$.
\end{definition}
The preorder applies to the full five-component type, and different capacities need not be comparable. Inclusion of capacity sets can motivate one-sided substantiation but does not by itself characterize $\succeq_i$ on the entire type space.

\section{Mechanisms, Equilibrium, and Implementation}
\label{sec:GM_mechanisms}

Implementing economic decisions requires coordinating reporting and private-choice incentives, rather than merely communicating recommended allocations. We formulate the corresponding mechanism, equilibrium, and implementation concepts and establish the Revelation Principle. Superscript $I$ denotes indirect-mechanism objects; direct objects carry no such superscript.

\subsection{Indirect mechanisms and attainable outcomes}

For each $i\in N$, let $M_i$ be an indirect message space, $M:=\prod_{i\in N}M_i$ the message-profile space, and $m=(m_i)_{i\in N}\in M$ a report profile. The nonempty correspondence $\mathcal M_i:T_i\rightrightarrows M_i$ restricts messages by type, with $m_i\in\mathcal M_i(\tau_i)$ and $\mathcal M_i(\widehat\tau_i)\subseteq\mathcal M_i(\tau_i)$ if $\tau_i\succeq_i\widehat\tau_i$. Let $\mathcal M=(\mathcal M_i)_{i\in N}$.

The \emph{outcome function} $\px{}^{I}:M\to A^S$ assigns a recommended allocation function to each report profile $m$.  A reporting strategy of agent $i$ is a function $m_i^I(\cdot):T_i\to M_i$ with $m_i^I(\tau_i)\in\mathcal M_i(\tau_i)$ for every $\tau_i\in T_i$.  For a type profile $\tau=(\tau_i)_{i\in N}$, write
$m^I(\tau):=(m_i^I(\tau_i))_{i\in N}\in M$. Let $\px{}:T\to A^S$ be a given \emph{social choice (allocation) rule}.
The outcome function $\px{}^{I}$ is independent of the reporting strategy in the sense that $\px{}^{I}\circ m^{I}=\px{}^{I}\circ m^{I\prime}=\px{}$ for all reporting strategies $m^{I}$ and $m^{I\prime}$. The maintained restriction simplifies indirect mechanism design by keeping the type-dependent recommendation fixed across message strategies at a given type profile. In the direct representation, reports specify type profiles directly and the recommendation $\px{}(\widehat\tau)$ may vary with the reported profile, while the objective remains $\px{}(\tau)$. The recommended allocation $\px{}_i(\tau)(s)$ may depend on the full type profile $\tau$ but not on $s_{-i}$. For all $i\in N$, $\tau\in T$, $m\in M$, and $s,s'\in S$, $s_i=s_i'$ implies $\px{}_i(\tau)(s)=\px{}_i(\tau)(s')$ and $\px{}_i^{I}(m)(s)=\px{}_i^{I}(m)(s')$.

The primitive joint private-signal kernel is $\mathcal S:\Theta\times T\times M\times A^S\to\Delta(S)$. The information-production technology and disclosure rules and the terminal transfer rule are
\begin{align}
\mathcal Y^I &: \Theta\times T\times M\times A^S\times X\longrightarrow\Delta(Y),\label{eq:GM_indirect_rules}\\
\mathcal D^I &: M\times A^S\times Y\longrightarrow\Delta(D),\notag\\
t^I &: M\times A^S\times D\longrightarrow\mathbb R^n.\label{eq:GM_indirect_transfer}
\end{align}
For each message space $M$, the true-type information-production capacity $\mathcal Y_i\in Y_i$ specifies a nonempty set of complete conditional experiments with input domain $\Theta\times M\times A^S\times X$ and codomain $\Delta(\{y_i:y\in Y\})$. For every $\tau\in T$ and $i\in N$, require
\((\mathcal Y^I)_i(\cdot\mid\cdot,\tau,\cdot,\cdot,\cdot)\in\mathcal Y_i.\)
The primitive conditional-independence restriction in Section~2.1 is, for every input in the domain of $\mathcal Y^I$,
\begin{equation}\label{eq:GM_conditional_independence_Y}
\mathcal Y^I(\cdot\mid\theta,\tau,m,\px{}(\cdot),x)
=\prod_{i\in N}
 (\mathcal Y^I)_i(\cdot\mid\theta,\tau,m,\px{}(\cdot),x).
\end{equation}
The same information-production capacity restriction applies to direct mechanisms.

Information-production technology depends on $x$, including when $x\ne\px{}^{I}(m)(s)$.\footnote{As specified, the information-production kernel does not take the realized signal $s$ as a separate argument. Conditional on its listed inputs, $s$ therefore affects produced evidence only through the actual allocation choice $x$; this is a restriction of the present information technology, not an implication of conditional independence.} Disclosure need not reveal the private action, and the transfer rule is committed before reporting. Nothing in the domain of $\mathcal Y^I$ guarantees that $\mathcal Y_i$ contains an experiment perfectly revealing the hidden choice $x_i$. The type-contingent law describes the physical experiment, not observation of the true types or actual allocations by the designer before committing to a rule.

\begin{definition}[Indirect mechanism]
\label{def:GM_indirect_mechanism}
An \emph{indirect mechanism} is
\(\Gamma^I=(M,\mathcal M\,;\,
\px{}^{I},\mathcal Y^I,\mathcal D^I,t^I).\)
\end{definition}

For $\Gamma^I$, the five-stage causal sequence is as follows.
\begin{enumerate}
\item \textbf{Private type and message.} Agent $i$ observes $\tau_i$ and reports $m_i\in\mathcal M_i(\tau_i)$.
\item \textbf{Allocation recommendation.} The mechanism communicates $\px{}_i^{I}(m)(\cdot)$ to each agent $i$.
\item \textbf{Private signal and allocation choice.} Nature draws $s\sim\mathcal S(\cdot\mid\theta,\tau,m,\px{}^{I}(m))$. Agent $i$ observes $s_i$, evaluates $\px{}_i^{I}(m)(s)$, and privately chooses $x_i\in\mathcal X_i(\tau_i)$; the realized joint allocation is $x\in X$.
\item \textbf{Information production and disclosure.} Draw $y\sim\mathcal Y^I(\cdot\mid\theta,\tau,m,\px{}^{I}(m),x)$, then $d\sim\mathcal D^I(\cdot\mid m,\px{}^{I}(m),y)$.
\item \textbf{Transfer settlement.} The committed rule determines $t=t^I(m,\px{}^{I}(m),d)$, with final payoffs $u_i(x,\theta,t_i)$.
\end{enumerate}
The corresponding \emph{transition roadmap} is
\begin{equation}\label{eq:GM_timing_roadmap_mechanism}
(\theta,\tau)\longrightarrow m\longrightarrow \px{}^{I}(m)
\xrightarrow{\mathcal S}s\longrightarrow \px{}^{I}(m)(s)\longrightarrow x
\xrightarrow{\mathcal Y^I}y\xrightarrow{\mathcal D^I}d\xrightarrow{t^I}t.
\end{equation}
The mechanism observes neither the private signal nor the actual choice. Unlike the dynamic environment of \citet{TianGeneralDynamic2026}, in which private signals precede reports and transfers are announced before actions, the recommendation here precedes private learning and evidence-based transfers follow actual choices. This timing permits guidance contingent on subsequent private information, while committed rewards and penalties based on action-generated contractual evidence align current incentives without relying on intertemporal feedback.

After the mechanism's
 recommendation and the private signal, agent $i$ follows a
\emph{private-allocation choice strategy}
\[
x_i^I:\{(\tau_i,m_i,\px{}_i(\cdot),s_i):\ \tau_i\in T_i,\ m_i\in\mathcal M_i(\tau_i),\ \px{}_i(\cdot)\in\{\px{}_i(\cdot):\px{}(\cdot)\in A^S\},\ s_i\in\{s_i:s\in S\}\}\to X_i,
\]
with $x_i^I(\tau_i,m_i,\px{}_i(\cdot),s_i)\in\mathcal X_i(\tau_i)$ for every argument in its domain.
Agent $i$'s strategy is $(m_i^I(\cdot),x_i^I(\cdot))$, with joint deviations $(\widehat m_i^I(\cdot),\widehat x_i^I(\cdot))$.

Given $\Gamma^I$ and $(m^I(\cdot),x^I(\cdot))$, the actual-choice kernel $\mathcal X$ is the conditional law of
$x=(x_i^I(\tau_i,m_i^I(\tau_i),\px{}_i^{I}(m^I(\tau)),s_i))_{i\in N}$ induced by $x^I(\cdot)$.
By the chain rule for conditional probabilities, writing $m=m^I(\tau)$, the four specified conditional kernels induce the composite kernel
\begin{equation}\label{eq:GM_joint_kernel_static}
\begin{aligned}
&\mathcal K\bigl(ds,dx,dy,dd\mid\theta,\tau,m;x^I(\cdot)\bigr)
=\mathcal S\bigl(ds\mid\theta,\tau,m,\px{}^{I}(m)\bigr)
\cdot\mathcal X\bigl(dx\mid\theta,\tau,m,\px{}^{I}(m),s;x^I(\cdot)\bigr)\\
&\qquad\cdot\mathcal Y^I\bigl(dy\mid\theta,\tau,m,\px{}^{I}(m),x\bigr)
\cdot\mathcal D^I\bigl(dd\mid m,\px{}^{I}(m),y\bigr).
\end{aligned}
\end{equation}

The reference law $\mathbb P_0$, the outcome function, the strategy profile, and the composite
kernel induce a complete joint interaction law, including reports. Its
marginal on the economic-outcome space
$W:=\Theta\times T\times A^S\times S\times X\times Y\times D\times\mathbb R^n$
is $\mathbb P_W(\cdot;\Gamma^I,m^I(\cdot),x^I(\cdot),\mathbb P_0)$.
For interim payoffs, fix $\tau_i$ and integrate the conditional interaction law against $b_i(d\theta,d\tau_{-i})$. Let $\mathbb P_i(\cdot\mid\tau_i; \Gamma^I,m^I(\cdot),x^I(\cdot),b_i)$ be the resulting subjective conditional law over complete interaction outcomes. Define agent $i$'s \emph{interim expected payoff} by
\begin{equation}\label{eq:GM_conditional_payoff_integral}
\begin{aligned}
\Pi_i^I(m^I(\cdot),x^I(\cdot);\tau_i)
&:=\mathbb E_i\!\left[u_i(x,\theta,t_i)\mid\tau_i;
 \Gamma^I,m^I(\cdot),x^I(\cdot),b_i\right]\\
&=\int_{\Theta\times T_{-i}}\!\int_{S\times X\times Y\times D}
 u_i(x,\theta,t_i^I(m^I(\tau),\px{}^{I}(m^I(\tau)),d))\\
&\qquad\cdot\mathcal K\bigl(ds,dx,dy,dd
 \mid\theta,\tau,m^I(\tau);x^I(\cdot)\bigr)
 \,b_i(d\theta,d\tau_{-i}),
\end{aligned}
\end{equation}
where $\tau=(\tau_i,\tau_{-i})$.
Integrability is imposed in Assumption~\ref{ass:GM_static_regularity}.
\begin{definition}[Joint Bayesian Nash equilibrium]\label{def:GM_JBNE}
A reporting and private-choice strategy profile $(m^{I*}(\cdot),x^{I*}(\cdot))$ is a \emph{joint Bayesian Nash equilibrium} (JBNE) of $\Gamma^I$ if, for all $i\in N$, $\tau_i\in T_i$, and $(\widehat m_i^I(\cdot),\widehat x_i^I(\cdot))$ satisfying
\(
(\widehat m_i^I(\tau_i'),\widehat x_i^I(\tau_i',m_i,\px{}_i(\cdot),s_i))
\in\mathcal M_i(\tau_i')\times\mathcal X_i(\tau_i')
\)
for all arguments in their respective domains,
\begin{equation}\label{eq:GM_JBNE}
\Pi_i^I(m^{I*}(\cdot),x^{I*}(\cdot);\tau_i)\ge\Pi_i^I\bigl((\widehat m_i^I(\cdot),m_{-i}^{I*}(\cdot)),(\widehat x_i^I(\cdot),x_{-i}^{I*}(\cdot));\tau_i\bigr).
\end{equation}
\end{definition}
JBNE evaluates joint reporting--private-choice deviations at the interim stage. In its private-choice strategy position, $\px{}(\cdot)$ denotes the existence of a private-choice strategy profile satisfying the equilibrium conditions and yielding $x=\px{}(\tau)(s)$ almost surely conditional on every $(\theta,\tau)$.

\begin{definition}[Implementation in JBNE]\label{def:GM_implementation}
An indirect mechanism $\Gamma^I$ \emph{implements} $\px{}$ \emph{in JBNE} if there exists $m^{I*}(\cdot)$ such that $(m^{I*}(\cdot),\px{}(\cdot))\in\operatorname{JBNE}(\Gamma^I)$.
\end{definition}

\begin{assumption}[Regularity of the environment]
\label{ass:GM_static_regularity}
For all mechanisms and strategy profiles:
\begin{enumerate}
\item[(i)] \emph{Payoff integrability.} For each $i\in N$ and $\tau_i\in T_i$,
\begin{equation}\label{eq:GM_regularity_integrability}
\mathbb E_i\!\left[|u_i(x,\theta,t_i)|\mid\tau_i;\Gamma^I,m^I(\cdot),x^I(\cdot),b_i\right]<\infty,\qquad
\mathbb E_i\!\left[|u_i(x,\theta,t_i)|\mid\tau_i;\Gamma,\widehat\tau,x(\cdot),b_i\right]<\infty.
\end{equation}

\item[(ii)] \emph{Attainment.} For all $i\in N$, $\tau_i\in T_i$, and $\widehat m_i^I(\cdot):T_i\to M_i$ with $\widehat m_i^I(\tau_i')\in\mathcal M_i(\tau_i')$ for all $\tau_i'\in T_i$,
\begin{equation}\label{eq:GM_regularity_attainment}
\begin{aligned}
&\forall(\px{}_i(\cdot),s_i)\in
\operatorname{Dom}x_i^I(\tau_i,\widehat m_i^I(\tau_i),\cdot,\cdot),\\
&\operatorname*{arg\,max}_{z_i\in\mathcal X_i(\tau_i)}
\mathbb E_i\!\left[u_i\bigl((z_i,x_{-i}),\theta,t_i\bigr)
\middle|\tau_i,\widehat m_i^I(\tau_i),\px{}_i(\cdot),s_i;\right.\\
&\hspace{5em}\left.\Gamma^I,(\widehat m_i^I(\cdot),m_{-i}^I(\cdot)),
(z_i,x_{-i}^I(\cdot)),b_i\right]\ne\varnothing.
\end{aligned}
\end{equation}
The conditional expectations in~\eqref{eq:GM_regularity_attainment} are specified also at null conditioning pairs, and the argmax admits a measurable selection. The same conditions hold for direct mechanisms.

\item[(iii)] \emph{Consistency of induced laws.} For every $i\in N$ and $\tau_i\in T_i$,
\begin{equation}\label{eq:GM_regularity_laws}
\begin{aligned}
&\mathbb P_i(B\mid\tau_i;\Gamma^I,m^I(\cdot),x^I(\cdot),b_i)
=\!\!\!\int_{\Theta\times T_{-i}}\!\int_{S\times X\times Y\times D}\!\\
&\qquad \mathbf1_B\!\left(\theta,\tau,\px{}^{I}(m^I(\tau)),s,x,y,d,
t^I(m^I(\tau),\px{}^{I}(m^I(\tau)),d)\right)\\
&\qquad\cdot\mathcal K\bigl(ds,dx,dy,dd\mid\theta,\tau,m^I(\tau);x^I(\cdot)\bigr)
\,b_i(d\theta,d\tau_{-i}), B\in\mathcal B(W).
\end{aligned}
\end{equation}

\item[(iv)] \emph{Compatibility under message relabeling.} For every indirect-mechanism equilibrium reporting rule $m^{I*}:T\to M$, $\tau\in T$, and $i\in N$, $
(\mathcal Y^I)_i(\cdot\mid\cdot,\tau,m^{I*}(\cdot),\cdot,\cdot)\in\mathcal Y_i.$
The direct mechanism admits the private-signal law $
\mathbb P(ds\mid\theta,\tau,\widehat\tau,\px{}(\widehat\tau);\Gamma)
=\mathcal S(ds\mid\theta,\tau,m^{I*}(\widehat\tau),\px{}(\widehat\tau)) $
for every $(\theta,\tau,\widehat\tau)\in\Theta\times T\times T$.
\end{enumerate}
\end{assumption}

\subsection{Direct Mechanisms and Revelation Principle}
\label{subsec:GM_direct_mechanisms}

\begin{definition}[Direct mechanism]\label{def:GM_direct_mechanism}
\(\Gamma=(T,\mathcal T\,;\,\px{},\mathcal Y,\mathcal D,t),
\quad \mathcal T=(\mathcal T_i)_{i\in N},\)
is a \emph{direct mechanism}.
Its committed allocation, information-production, disclosure, and
reward rules have the respective domains
\begin{equation}\label{eq:GM_direct_rules}
\begin{aligned}
\px{} &:T\longrightarrow A^S, &\qquad \mathcal Y &: \Theta\times T\times T\times A^S\times X\longrightarrow\Delta(Y),\\
\mathcal D &:T\times A^S\times Y\longrightarrow\Delta(D), &\qquad t &: T\times A^S\times D\longrightarrow\mathbb R^n.
\end{aligned}
\end{equation}
The social choice or allocation rule $\px{}$ assigns the allocation function $\px{}(\widehat\tau):S\to A$ to report $\widehat\tau$. The two $T$ arguments of $\mathcal Y$ correspond to $\tau$ and $\widehat\tau$, respectively.
\end{definition}

The direct sequence follows the roadmap~\eqref{eq:GM_timing_roadmap_mechanism} with $m=\widehat\tau$ and the superscript $I$ suppressed.
A reporting strategy is $\widehat\tau_i(\cdot):T_i\to T_i$, with $\widehat\tau_i(\tau_i)\in\mathcal T_i(\tau_i)$ for every $\tau_i\in T_i$. Private-choice strategies are defined as for $\Gamma^I$, with $m_i$ replaced by $\widehat\tau_i$. Use $\Pi_i(\widehat\tau,x(\cdot);\tau_i)$ for the direct-mechanism counterpart of~\eqref{eq:GM_conditional_payoff_integral}, using the induced
subjective law and private-choice functions.

\begin{definition}[JBIC and truthful implementation]\label{def:GM_JBIC}
A direct mechanism $\Gamma$ is \emph{joint Bayesian incentive compatible}
(JBIC) for $\px{}$ if $\px{}$ is truthfully implementable in JBNE:
\refstepcounter{equation}\label{eq:GM_direct_truthful_implementation}\((\tau,\px{}(\cdot))\in\operatorname{JBNE}(\Gamma)\).\nobreak\hspace{0.3em}\textup{(\theequation)}
\end{definition}


\begin{theorem}[\textbf{Revelation Principle}]
\label{thm:GM_static_revelation}
Under Assumption~\ref{ass:GM_static_regularity}(i), (iii), and (iv), $\px{}$ is implementable in JBNE by an indirect mechanism if and only if it is truthfully implementable in JBNE by a direct mechanism.
\end{theorem}
\noindent All proofs are collected in Appendix~\ref{app:proofs}.
The revelation principle builds on the literature on mechanisms with partial verification and evidence \citep{GreenLaffont1986,Tian1989,Tian1993,BenPorathDekelLipman2019,BenPorathDekelLipman2026}. Unlike in standard revelation arguments, relabeling messages by types need not by itself yield an admissible direct mechanism in this environment. The direct-mechanism reduction survives under the stated correspondence conditions, but matching recommended allocations alone is insufficient. The reduction must preserve feasible joint deviations and their informational and payoff consequences. Thus, the Revelation Principle remains a valid analytical tool without eliminating the economic restrictions underlying institutional implementation.

\section{Optimal Mechanism Design: Joint Incentives and Institutional Costs}

Incentives determine which physically feasible allocations can be implemented and at what cost. We characterize joint reporting and private-choice incentives under hidden information, hidden actions, and partial verification, and examine how these frictions affect information rents, implementation possibilities, and optimal allocations. These results provide the foundation for joint mechanism and information design in Section~5.

To characterize screening and contracting incentives, we adopt the scalar-type approach of \citep{Myerson1981,Rochet1987}. Related approaches to multidimensional private information appear in \citet[Sections 3--5]{MengTian2013} and \citet[Section 3]{BergemannKohMorris2026}. Each agent's private type is indexed by a scalar:
\[
\tau_i=\tau_i(\eta_i)=\bigl(\mathcal X_i(\eta_i),u_i(\eta_i),b_i(\eta_i),\mathcal S_i(\eta_i),\mathcal Y_i(\eta_i)\bigr),
\qquad \eta_i\in E_i=[\underline\eta_i,\overline\eta_i]\subseteq\mathbb R.
\]

All five components may vary with the index.

Joint feasibility through $A$ and payoff interdependence couple agents' incentive constraints. In the spirit of Coase and Williamson, we compare institutional arrangements in terms of what they can elicit, verify, and implement, subject to physical feasibility. Let $\mathrm{HI}$, $\mathrm{HA}$, and $\mathrm{V}$ denote hidden information, hidden action, and one-sided verification, respectively. We consider six regimes:

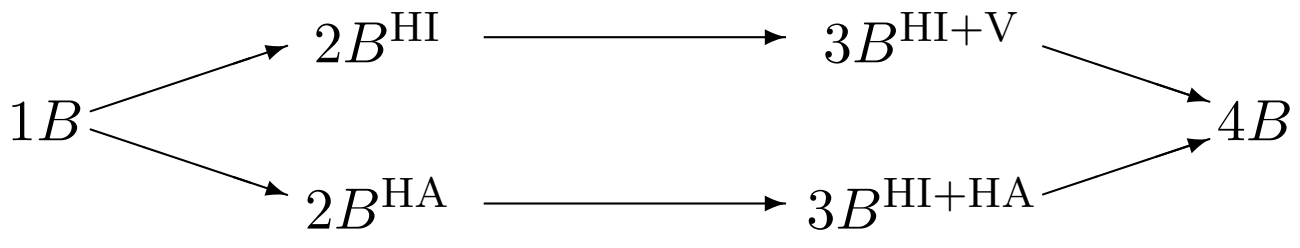
\begin{center}
\setlength{\unitlength}{1mm}
\begin{picture}(88,14)(0,-7)
\linethickness{0.4pt}

\put(4,0){\makebox(0,0){\(1B\)}}

\put(26,5.5){\makebox(0,0){\(2B^{\mathrm{HI}}\)}}
\put(62,5.5){\makebox(0,0){\(3B^{\mathrm{HI+V}}\)}}

\put(26,-5.5){\makebox(0,0){\(2B^{\mathrm{HA}}\)}}
\put(62,-5.5){\makebox(0,0){\(3B^{\mathrm{HI+HA}}\)}}

\put(84,0){\makebox(0,0){\(4B\)}}

\put(7,0.6){\vector(3,1){13}}
\put(33,5.5){\vector(1,0){20}}
\put(70,4.9){\vector(3,-1){11}}

\put(7,-0.6){\vector(3,-1){13}}
\put(33,-5.5){\vector(1,0){20}}
\put(70,-4.9){\vector(3,1){11}}

\end{picture}
\end{center}

The full-information benchmark $1B$ permits directly assigned allocations; $2B^{\mathrm{HI}}$ and $2B^{\mathrm{HA}}$ introduce hidden information and hidden action, respectively; $3B^{\mathrm{HI+V}}$ and $3B^{\mathrm{HI+HA}}$ combine the indicated frictions; $4B$ combines all three. These labels distinguish incentive constraints, not a universal welfare ranking.\footnote{The first- and second-best terminology follows \citet{LipseyLancaster1956}; the third- and fourth-best labels are descriptive.}

\subsection{Joint Incentives: Characterization of JBIC}

Consider private-choice functions $x(\cdot)$ satisfying $x=\px{}(\tau)(s)$ almost surely conditional on every $(\theta,\tau)$ under truthful reports.
For every $i\in N$, $\tau_i\in T_i$,
$\widehat\tau_i\in\mathcal T_i(\tau_i)$, and private-choice strategy
$\widehat x_i(\cdot)$ satisfying
$\widehat x_i(\tau_i',\widehat\tau_i',\px{}_i(\cdot),s_i)\in\mathcal X_i(\tau_i')$
throughout its domain, the joint incentive compatibility inequality is
\begin{equation}\label{eq:GM_static_joint_reporting_action_IC}
\Pi_i(\tau,x(\cdot);\tau_i)
\geq \Pi_i\bigl((\widehat\tau_i,\tau_{-i}),
(\widehat x_i(\cdot),x_{-i}(\cdot));\tau_i\bigr).
\end{equation}

A direct mechanism $\Gamma$ is JBIC if and only if there exists such an $x(\cdot)$ satisfying~\eqref{eq:GM_static_joint_reporting_action_IC} for all these deviations. To characterize~\eqref{eq:GM_static_joint_reporting_action_IC} along $\tau_i(E_i)\subseteq T_i$, for each $i\in N$ and $\eta_i,\widehat\eta_i\in E_i$ with $\tau_i(\widehat\eta_i)\in\mathcal T_i(\tau_i(\eta_i))$, let
\begin{equation}\label{eq:GM_Pi_scalar_mapping}
\widehat x_i(\cdot)\in\arg\max_{\substack{x_i(\cdot):\\ x_i(\tau_i',\widehat\tau_i',\px{}_i(\cdot),s_i)\in\mathcal X_i(\tau_i')}}
\Pi_i\bigl((\tau_i(\widehat\eta_i),\tau_{-i}),(x_i(\cdot),x_{-i}(\cdot));\tau_i(\eta_i)\bigr),
\end{equation}
with attainment under Assumption~\ref{ass:GM_static_regularity}(ii). Define $\Pi_i(\widehat\eta_i;\eta_i):=\Pi_i\bigl((\tau_i(\widehat\eta_i),\tau_{-i}),(\widehat x_i(\cdot),x_{-i}(\cdot));\tau_i(\eta_i)\bigr)$.

\begin{assumption}[Verification and payoff regularity]
\label{ass:GM_scalar_payoff_regularity}
For $\Gamma$, $x(\cdot)$, and each $i\in N$:
\begin{enumerate}[label=(\roman*)]
\item \textbf{One-sided verification.} \(\{\widehat\eta_i\in E_i:\tau_i(\widehat\eta_i)\in\mathcal T_i(\tau_i(\eta_i))\}=[\underline\eta_i,\eta_i], \forall\eta_i\in E_i.\)
\item \textbf{Regularity.} Assumption~\ref{ass:GM_static_regularity}(i)--(iii) holds for $\Gamma$, $(\tau_i,\widehat\tau_i)\in T_i\times\mathcal T_i(\tau_i)$, and all $x_i(\cdot)$ satisfying $x_i(\tau_i',\widehat\tau_i',\px{}_i(\cdot),s_i)\in\mathcal X_i(\tau_i')$ throughout its domain.
\item \textbf{Absolute continuity.} $\eta_i\mapsto\Pi_i(\tau,x(\cdot);\tau_i(\eta_i))$ is absolutely continuous on $E_i$, and $\eta_i\mapsto\Pi_i(\widehat\eta_i;\eta_i)$ is absolutely continuous on $[\widehat\eta_i,\overline\eta_i]$ for every $\widehat\eta_i\in E_i$.
\item \textbf{Concavity and directional differentiability.} For each $\tau_i\in T_i$ and $(\px{}_i(\cdot),s_i)\in\operatorname{Dom}x_i(\tau_i,\tau_i,\cdot,\cdot)$, $\mathcal X_i(\tau_i)\subseteq X_i$ is convex in a real vector space, and \(x_i\longmapsto\mathbb E_i[u_i(x,\theta,t_i)\mid\tau_i,\widehat\tau_i=\tau_i,\px{}_i(\cdot),s_i;\,x_i]\) is concave and right-directionally differentiable along segments of $\mathcal X_i(\tau_i)$.
\item \textbf{Diagonal chain rule.} For a.e. $\eta_i\in\operatorname{int}E_i$, the following derivatives exist, the partial derivatives are integrable, and
\[
\frac{d}{d\eta_i}\Pi_i(\eta_i;\eta_i)
=\left.\frac{\partial}{\partial\eta_i}\Pi_i(\widehat\eta_i;\eta_i)\right|_{\widehat\eta_i=\eta_i}
+\left.\frac{\partial^-}{\partial\widehat\eta_i}\Pi_i(\widehat\eta_i;\eta_i)\right|_{\widehat\eta_i=\eta_i},
\]
where $\partial^-$ denotes the left derivative.
\end{enumerate}
\end{assumption}

Under Assumptions~\ref{ass:GM_static_regularity}(i)--(iii) and~\ref{ass:GM_scalar_payoff_regularity}(i)--(iii), for $\tau_i,\widehat\tau_i\in\tau_i(E_i)$, JBIC~\eqref{eq:GM_static_joint_reporting_action_IC} is equivalent to
\begin{equation}\label{eq:nested_IC}
\Pi_i(\tau,x(\cdot);\tau_i(\eta_i))
\geq\Pi_i(\widehat\eta_i;\eta_i),\quad
\forall i\in N,\ \eta_i\in E_i,\ 
\widehat\eta_i\in[\underline\eta_i,\eta_i].
\end{equation} Under
Assumption~\ref{ass:GM_scalar_payoff_regularity}(v), define the
\emph{verification wedge} by
\begin{equation}\label{eq:GM_Pi_verification_wedge}
\mathrm{vw}_i(\eta_i):=
\frac{d\Pi_i(\tau,x(\cdot);\tau_i(\eta_i))}{d\eta_i}
-\left.\frac{\partial}{\partial \eta_i}\left[\Pi_i(\widehat\eta_i;\eta_i)\right]\right|_{\widehat\eta_i=\eta_i}.
\end{equation}

A false report changes not only the recommended allocation but potentially the agent's subsequent private choices and their informational consequences. The following characterization distinguishes reporting and choice incentives while preserving their interdependence and accounting for the restrictions imposed by verification.

\begin{theorem}[\textbf{Characterization of JBIC}]
\label{thm:GM_verified_scalar_CO_GIM}
Under Assumptions~\ref{ass:GM_static_regularity}(i)--(iii) and~\ref{ass:GM_scalar_payoff_regularity}(i)--(iii), JBIC~\eqref{eq:nested_IC} is equivalent to (i)--(ii) and, under Assumption~\ref{ass:GM_scalar_payoff_regularity}(v), implies (iii).
\begin{enumerate}[label=(\roman*)]
\item \textbf{Choice obedience (CO).}
\begin{equation}\label{eq:GM_verified_scalar_CO}
\Pi_i(\tau,x(\cdot);\tau_i(\eta_i))
=\Pi_i(\eta_i;\eta_i),
\quad\forall i\in N,\ \eta_i\in E_i.
\end{equation}
Under Assumption~\ref{ass:GM_scalar_payoff_regularity}(iv), CO is equivalent to
\begin{equation}\label{eq:GM_verified_scalar_CO_FOC}
\begin{aligned}
&\left.D_{z_i-\px{}_i(s_i)}
\mathbb E_i
\!\left[u_i(x,\theta,t_i)\,\middle|\,
\tau_i,\widehat\tau_i=\tau_i,\px{}_i(\cdot),s_i;\,x_i\right]
\right|_{x_i=\px{}_i(s_i)}\leq0,\\
&\qquad \mathbb P_i\text{-a.s. simultaneously for all }z_i\in\mathcal X_i(\tau_i(\eta_i)).
\end{aligned}
\end{equation}
If $\px{}_i(s_i)$ is an algebraic interior point of $\mathcal X_i(\tau_i(\eta_i))$ and directional derivatives are linear, \eqref{eq:GM_verified_scalar_CO_FOC} holds with equality.
\item \textbf{Global integral monotonicity (GIM) with verification.} For every $i\in N$, $\eta_i\in E_i$, and $\widehat\eta_i\in[\underline\eta_i,\eta_i]$,
\begin{equation}\label{eq:GM_verified_scalar_GIM}
\int_{\widehat\eta_i}^{\eta_i}\Bigg[
\frac{d}{dz}\Pi_i(\tau,x(\cdot);\tau_i(z))
-\frac{\partial}{\partial z}\Pi_i(\widehat\eta_i;z)\Bigg]dz\geq0.
\end{equation}
\item \textbf{Verification wedge.} For every $i\in N$,
\begin{equation}\label{eq:GM_verified_scalar_boundary_FOC}
\mathrm{vw}_i(\eta_i)
=\left.\frac{\partial^-}{\partial\widehat\eta_i}\left[\Pi_i(\widehat\eta_i;\eta_i)\right]
\right|_{\widehat\eta_i=\eta_i}\geq0
\quad\text{for a.e. }\eta_i\in\operatorname{int}E_i.
\end{equation}
\end{enumerate}
\end{theorem}

If Assumption~\ref{ass:GM_scalar_payoff_regularity}(i)--(iii) holds for every $x(\cdot)$ satisfying $x=\px{}(\tau)(s)$ almost surely conditional on every $(\theta,\tau)$ under truthful reports, $\Gamma$ is JBIC on $\tau_i(E_i)$ if and only if (i)--(ii) hold for some such $x(\cdot)$. If $\tau_i(E_i)=T_i$ for every $i\in N$, the characterization holds on $T$.

\paragraph{Verification and the envelope condition.}
Under CO and Assumption~\ref{ass:GM_scalar_payoff_regularity}(v), GIM is equivalent to
\begin{equation}\label{eq:GM_verified_scalar_wedge_GIM}
\begin{aligned}
\int_{\widehat\eta_i}^{\eta_i}\Bigg[
&\left.\frac{\partial}{\partial z}\Pi_i(\widehat\eta_i;z)
\right|_{\widehat\eta_i=z} -\frac{\partial}{\partial z}\Pi_i(\widehat\eta_i;z)
+\mathrm{vw}_i(z)\Bigg]dz\geq0.
\end{aligned}
\end{equation}
For $x(\cdot)$, $\Gamma$ is \emph{envelope compatible} if $\mathrm{vw}_i(\eta_i)=0$
for a.e. $\eta_i\in E_i$, for every $i\in N$. One-sided verification makes truthful reporting a boundary optimum, so the conventional envelope equality need not survive. The resulting nonnegative verification wedge enters marginal information rents rather than constituting an additional IC constraint. Under envelope compatibility and
Assumption~\ref{ass:GM_scalar_payoff_regularity}(iii),
\[
\begin{aligned}
\Pi_i(\tau,x(\cdot);\tau_i(\eta_i))
={}&\Pi_i(\tau,x(\cdot);\tau_i(\underline\eta_i))+\int_{\underline\eta_i}^{\eta_i}
\left.\frac{\partial}{\partial z}
\Pi_i(\widehat\eta_i;z)
\right|_{\widehat\eta_i=z}\,dz.
\end{aligned}
\]
The derivative may reflect changes in the subjective law and true capacities;
it need not equal an expected primitive utility derivative. For obedient comparisons in which the recommended choice is feasible for the true type, under a fixed-report envelope restriction eliminating
the contribution of changes in the induced law and permitting differentiation
under the integral,
\[
\frac{\partial \Pi_i\bigl((\tau_i(\widehat\eta_i),\tau_{-i}),(\px{}_i(\cdot),\px{}_{-i}(\cdot));\tau_i(\eta_i)\bigr)}{\partial\eta_i}
=\int u_{i,\eta_i}(x,\theta,t_i;\eta_i)\,
 d\mathbb P_i(\cdot\mid\eta_i,\widehat\eta_i;\mathrm{ob}).
\]
Replacing the optimized derivative by this obedient derivative additionally
requires equality of the two fixed-report derivatives at the diagonal.

\paragraph{Nested monotonicity.}
Under the hypotheses of Theorem~\ref{thm:GM_verified_scalar_CO_GIM},
CO and the pointwise condition \(\frac{d \Pi_i(\tau,x(\cdot);\tau_i(z))}{dz} \geq \frac{\partial \Pi_i(\widehat\eta_i;z)} {\partial z} \qquad \text{for a.e. }z\in[\widehat\eta_i,\overline\eta_i],\) for every $\widehat\eta_i\in E_i$ imply GIM by integration. The pointwise
condition is sufficient, not necessary.

\paragraph{Direct assignment and conventional screening.}
Under Assumptions~\ref{ass:GM_static_regularity}(i)--(iii) and~\ref{ass:GM_scalar_payoff_regularity}(i)--(iii) and (v), consider direct assignment $x_i=\px{}_i(\widehat\tau)(s)\in\mathcal X_i(\tau_i(\eta_i))$ for all $i\in N$, $\eta_i\in E_i$, and $\widehat\eta_i\in[\underline\eta_i,\eta_i]$. By envelope compatibility and \eqref{eq:GM_verified_scalar_wedge_GIM}, CO is automatic and~\eqref{eq:nested_IC} is equivalent to
{\small
\[
\begin{aligned}
\int_{\widehat\eta_i}^{\eta_i}\Bigg[
&\left.\frac{\partial}{\partial z}
\Pi_i\bigl((\tau_i(\widehat\eta_i),\tau_{-i}),
(\px{}_i(\cdot),\px{}_{-i}(\cdot));\tau_i(z)\bigr)
\right|_{\widehat\eta_i=z} -\frac{\partial}{\partial z}
\Pi_i\bigl((\tau_i(\widehat\eta_i),\tau_{-i}),
(\px{}_i(\cdot),\px{}_{-i}(\cdot));\tau_i(z)\bigr)
\Bigg]dz\geq0.
\end{aligned}
\]}

For unrestricted reporting, replace Assumption~\ref{ass:GM_scalar_payoff_regularity}(i) by $\mathcal T_i(\tau_i(\eta_i))\cap\tau_i(E_i)=\tau_i(E_i)$, extend the fixed-report absolute continuity in (iii) to $E_i$, and replace $\partial^-$ by $\partial$ in (v). Under direct assignment for all $\eta_i,\widehat\eta_i\in E_i$, IC implies envelope compatibility by interior report optimality a.e. Conversely, envelope compatibility and the preceding integral inequality for all $\eta_i,\widehat\eta_i\in E_i$ imply IC by~\eqref{eq:GM_verified_scalar_gap_identity}, recovering conventional static screening in the $2B^{\mathrm{HI}}$ regime (cf.\ \citealp{Rochet1987}).

Theorem~\ref{thm:GM_verified_scalar_CO_GIM} extends scalar screening \citep{Myerson1981,Rochet1987} to joint reporting and private-choice incentives under type-dependent verification, complementing probabilistic verification \citep{BallKattwinkel2025} and one-sided imitation with honesty and obedience \citep{BergemannKohMorris2026}. Its integral characterization incorporates private-choice deviations and the verification wedge. Information technology and disclosure affect the profitability of these deviations, motivating their joint optimization in Section~5.

\subsection{Optimal Contracting and Verification-Adjusted Virtual Surplus}

In Sections 4.2 and 4.3, transfers are signed monetary transfers and payoffs are quasilinear: \(u_i(x,\theta,t_i)=u_i(x,\theta)+t_i,\qquad u_P(x,\theta,t)=u_P(x,\theta)-\sum_{i\in N}t_i.\) For $\Gamma$ and private-choice functions $x(\cdot)$ satisfying $x=\px{}(\tau)(s)$ almost surely conditional on every $(\theta,\tau)$ under truthful reports, the principal's ex ante payoff under $\mathbb P_0$ is
\begin{equation}\label{eq:GM_principal_ex_ante_objective}
\Pi_P(\Gamma,\tau,x(\cdot);\mathbb P_0)
=\int_W\left[u_P(x,\theta)-\sum_{i\in N}t_i\right]
\,d\mathbb P_W(\cdot;\Gamma,\tau,x(\cdot),\mathbb P_0).
\end{equation}
Let $\mathbb P_W:=\mathbb P_W(\cdot;\Gamma,\tau,x(\cdot),\mathbb P_0)$. The $4B$ contracting problem imposes JBIC and interim individual rationality (IR), with zero outside options:
\begin{equation}\label{eq:GM_static_4B_contracting_program}
\begin{aligned}
\sup_{\Gamma,\,x(\cdot)}\quad &\Pi_P(\Gamma,\tau,x(\cdot);\mathbb P_0)\\
\mathrm{s.t.}\quad &(\tau,x(\cdot))\in\operatorname{JBNE}(\Gamma), \Pi_i(\tau,x(\cdot);\tau_i)\geq0, \forall i\in N,\ \tau_i\in T_i.
\end{aligned}
\end{equation}
By substitution,
\begin{equation}\label{eq:GM_static_transfer_accounting}
u_P(x,\theta,t)
=u_P(x,\theta)+\sum_{i\in N}u_i(x,\theta)-\sum_{i\in N}u_i(x,\theta,t_i).
\end{equation}
For $\eta_i\in E_i$, let $F_i$ and $f_i$ be its reference marginal distribution and density, and set $\Lambda_i(\eta_i):=\frac{1-F_i(\eta_i)}{f_i(\eta_i)}$ with $f_i(\eta_i)>0.$ The rent representation below concerns $\tau_i(E_i)\subseteq T_i$.

The virtual-surplus representation additionally requires the conditional envelope identity
\begin{equation}\label{eq:GM_verified_scalar_derivative_identity}
\left.\frac{\partial}{\partial\eta_i}
\Pi_i(\widehat\eta_i;\eta_i)
\right|_{\widehat\eta_i=\eta_i}
=\mathbb E_{\mathbb P_W}\!\left[
u_{i,\eta_i}(x,\theta;\eta_i)\mid\eta_i\right]
\quad\text{for $F_i$-a.e. }\eta_i\in E_i.
\end{equation}
Here $u_{i,\eta_i}(x,\theta;\eta_i):=\partial u_i(x,\theta;\eta_i)/\partial\eta_i$.

Define the virtual surplus
\begin{equation}\label{eq:multiagent_dynamic_virtual_surplus}
\Phi^N(\eta,x,\theta)
:=u_P(x,\theta)+\sum_{i\in N}\left[
u_i(x,\theta;\eta_i)-\Lambda_i(\eta_i)
u_{i,\eta_i}(x,\theta;\eta_i)\right].
\end{equation}

\begin{assumption}[Regularity for optimal contracting]
\label{ass:GM_optimal_contracting_regularity}
For $\Gamma$, $x(\cdot)$, and each $i\in N$:
\begin{enumerate}[label=(\roman*)]
\item \textbf{Type distribution and rent regularity.} Assumption~\ref{ass:GM_scalar_payoff_regularity}(v) holds, $\operatorname{supp}F_i\subseteq E_i$, and
\[
\begin{gathered}
F_i(\eta_i)=\int_{\underline\eta_i}^{\eta_i}f_i(z)\,dz,
\quad \eta_i\in E_i, f_i>0\ \text{a.e. on }E_i,\\
\eta_i\mapsto\Pi_i(\tau,x(\cdot);\tau_i(\eta_i))\text{ is absolutely continuous on }E_i.
\end{gathered}
\]
\item \textit{Integrability and rent-law compatibility.} $u_P(x,\theta),\ u_i(x,\theta),\ t_i\in L^1(\mathbb P_W)$, and
\begin{equation}\label{eq:GM_scalar_rent_law_compatibility}
\int_W u_i(x,\theta,t_i)\,d\mathbb P_W
=\int_{E_i}\Pi_i(\tau,x(\cdot);\tau_i(z))\,dF_i(z),
\qquad i\in N.
\end{equation}
\item \textit{Conditional envelope identity.} \eqref{eq:GM_verified_scalar_derivative_identity} holds and \(u_{i,\eta_i}(x,\theta;\eta_i),\quad \Lambda_i(\eta_i)u_{i,\eta_i}(x,\theta;\eta_i)\in L^1(\mathbb P_W).\) \item \textit{Nonnegative verification wedge.} $\mathrm{vw}_i(\eta_i)\geq0$ a.e.
\end{enumerate}
\end{assumption}

Joint incentives affect institutional costs through both the rents required to elicit private information and the restrictions on implementing economic choices. We examine how these effects enter the conventional virtual-surplus representation.

\begin{theorem}[\textbf{Verification-Adjusted Virtual-Surplus Representation}]
\label{thm:multiagent_virtual_surplus}
\leavevmode\newline Suppose $(\tau,x(\cdot))\in\operatorname{JBNE}(\Gamma)$, $x=\px{}(\tau)(s)$ almost surely conditional on every $(\theta,\tau)$, and $\Pi_i(\tau,x(\cdot);\tau_i)\geq0$ for all $i\in N$ and $\tau_i\in T_i$. Then:
\begin{enumerate}[label=(\roman*)]
\item \textbf{Conditional rent identity.} Under Assumption~\ref{ass:GM_optimal_contracting_regularity}(i)--(ii),
\begin{equation}\label{eq:GM_verified_multiagent_rent_identity}
\begin{aligned}
\Pi_P={}&\int\!\left[u_P(x,\theta)+\sum_{i\in N}u_i(x,\theta)\right]d\mathbb P_W
-\sum_{i\in N}\Pi_i(\tau,x(\cdot);\tau_i(\underline\eta_i))\\
&-\sum_{i\in N}\int_{E_i}(1-F_i(z))\left[
\left.\frac{\partial}{\partial z}
\Pi_i(\widehat\eta_i;z)
\right|_{\widehat\eta_i=z}+\mathrm{vw}_i(z)\right]dz.
\end{aligned}
\end{equation}
Equivalently, the last integral sum is
\[
\sum_{i\in N}\mathbb E_{\eta_i}\!\left[
\Lambda_i(\eta_i)\left(
\left.\frac{\partial}{\partial\eta_i}
\Pi_i(\widehat\eta_i;\eta_i)
\right|_{\widehat\eta_i=\eta_i}
+\mathrm{vw}_i(\eta_i)\right)\right].
\]
\item \textbf{Virtual-surplus representation.} Under Assumption~\ref{ass:GM_optimal_contracting_regularity}(i)--(iii),
\begin{equation}\label{eq:multiagent_virtual_surplus_representation}
\Pi_P(\Gamma,\tau,x(\cdot);\mathbb P_0)
=\int\!\left[\Phi^N(\eta,x,\theta)
-\sum_{i\in N}\Lambda_i(\eta_i)\mathrm{vw}_i(\eta_i)\right]d\mathbb P_W
-\sum_{i\in N}\Pi_i(\tau,x(\cdot);\tau_i(\underline\eta_i)).
\end{equation}

\item \textbf{Bound and attainment.} Under Assumption~\ref{ass:GM_optimal_contracting_regularity}(i)--(iv),
\begin{equation}\label{eq:multiagent_virtual_upper_bound}
\Pi_P(\Gamma,\tau,x(\cdot);\mathbb P_0)
\leq\int\Phi^N(\eta,x,\theta)\,d\mathbb P_W.
\end{equation}
Moreover,
\[
\Pi_P=\int\Phi^N\,d\mathbb P_W\quad\text{if and only if}\quad
\int\sum_{i\in N}\Lambda_i(\eta_i)\mathrm{vw}_i(\eta_i)\,d\mathbb P_W
+\sum_{i\in N}\Pi_i(\tau,x(\cdot);\tau_i(\underline\eta_i))=0.
\]
If~\eqref{eq:multiagent_virtual_upper_bound} holds throughout~\eqref{eq:GM_static_4B_contracting_program}, and $(\Gamma^*,x^*(\cdot))$ satisfies its constraints and
\begin{equation}\label{eq:GM_virtual_attainment_conditions}
\begin{gathered}
\int\Phi^N\,d\mathbb P_W(\cdot;\Gamma^*,\tau,x^{*}(\cdot),\mathbb P_0)
=\sup_{\substack{\Gamma,\,x(\cdot):\,
(\tau,x(\cdot))\in\operatorname{JBNE}(\Gamma),\\
\Pi_i(\tau,x(\cdot);\tau_i)\geq0\ (\forall i,\tau_i)}}
\int\Phi^N\,d\mathbb P_W(\cdot;\Gamma,\tau,x(\cdot),\mathbb P_0),\\
\mathrm{vw}_i(\eta_i)=0\quad F_i\text{-a.e.},\qquad
\Pi_i(\tau,x^{*}(\cdot);\tau_i(\underline\eta_i))=0,
\quad\forall i\in N,
\end{gathered}
\end{equation}
then $(\Gamma^*,x^{*}(\cdot))$ solves \eqref{eq:GM_static_4B_contracting_program}.
\end{enumerate}
\end{theorem}

Under Assumption~\ref{ass:GM_optimal_contracting_regularity}(i)--(iii), equivalently,
\[
\begin{aligned}
\Pi_P={}&\int\!\left[u_P(x,\theta)+\sum_{i\in N}u_i(x,\theta;\eta_i)\right]d\mathbb P_W
-\sum_{i\in N}\Pi_i(\tau,x(\cdot);\tau_i(\underline\eta_i))\\
&-\int\!\sum_{i\in N}\Lambda_i(\eta_i)u_{i,\eta_i}(x,\theta;\eta_i)\,d\mathbb P_W
-\int\!\sum_{i\in N}\Lambda_i(\eta_i)\mathrm{vw}_i(\eta_i)\,d\mathbb P_W.
\end{aligned}
\]

The inverse-hazard adjustment need not be nonnegative. Verification restricts admissible reporting deviations and can therefore expand implementation opportunities. For a given implementable mechanism, however, the nonnegative verification wedge under Assumption~\ref{ass:GM_optimal_contracting_regularity}(iv) accounts for an additional component of screening rents.

\begin{corollary}[\textbf{Revenue Equivalence}]
\label{cor:GM_static_revenue_equivalence}
Let $\Gamma$ and $\Gamma'$ satisfy
Theorem~\ref{thm:multiagent_virtual_surplus}(i)
for the same marginal type distributions $(F_i)_{i\in N}$. Let
$\Pi_i^{\Gamma}(z)$ and $\Pi_i^{\Gamma'}(z)$ be their respective
truthful interim rents at $\tau_i(z)$, and $\Pi_P^{\Gamma}$ and
$\Pi_P^{\Gamma'}$ be their respective principal payoffs. Suppose
\(
\frac{d\Pi_i^{\Gamma}(z)}{dz}
=\frac{d\Pi_i^{\Gamma'}(z)}{dz}
\quad\text{for a.e. }z\in E_i, \forall i\in N.
\) Then
\begin{equation}\label{eq:GM_static_revenue_equivalence}
\Pi_i^{\Gamma}(z)-\Pi_i^{\Gamma'}(z)
=\Pi_i^{\Gamma}(\underline\eta_i)
-\Pi_i^{\Gamma'}(\underline\eta_i),
\qquad\forall z\in E_i,\ i\in N.
\end{equation}
If, in addition, $\int[u_P(x,\theta)+\sum_{i\in N}u_i(x,\theta)]\,d\mathbb P_W$ is the same under both mechanisms, then
\begin{equation}\label{eq:GM_static_principal_revenue_equivalence}
\Pi_P^{\Gamma}-\Pi_P^{\Gamma'}
=-\sum_{i\in N}\left[
\Pi_i^{\Gamma}(\underline\eta_i)
-\Pi_i^{\Gamma'}(\underline\eta_i)\right].
\end{equation}
In particular, $\Pi_i^{\Gamma}(\underline\eta_i)=\Pi_i^{\Gamma'}(\underline\eta_i)$ for all $i\in N$ implies $\Pi_P^{\Gamma}=\Pi_P^{\Gamma'}$.
\end{corollary}

The corollary retains the classical revenue-equivalence logic \citep{Myerson1981}, but identifies rent derivatives, including verification wedges, rather than conventional envelope integrands alone, as the relevant objects for comparison. The survival of the virtual-surplus representation and revenue-equivalence logic does not imply invariance of optimal contracting rules.
Under envelope compatibility, identical envelope integrands and truthful
interim expected gross payoffs imply that interim expected transfers differ
only by a type-independent constant. Without envelope compatibility,
verification wedges may invalidate this conclusion.

\paragraph{Contracting-regime comparisons.}
Holding the principal's objective~\eqref{eq:GM_static_4B_contracting_program}, interim IR, and the mechanism and allocation domains fixed, the six benchmarks differ in their reporting and private-choice incentive requirements:
\begingroup\small\setlength{\arraycolsep}{3pt}
\begin{equation}\label{eq:GM_static_regime_constraint_reductions}
\begin{array}{c|cccccc}
\text{Regime}&1B&2B^{\mathrm{HI}}&2B^{\mathrm{HA}}&3B^{\mathrm{HI+V}}&3B^{\mathrm{HI+HA}}&4B\\ \hline
\text{Reporting IC}&\text{Observable }\tau&\widehat\tau_i\in T_i&\text{Observable }\tau&\widehat\tau_i\in\mathcal T_i(\tau_i)&\widehat\tau_i\in T_i&\widehat\tau_i\in\mathcal T_i(\tau_i)\\
\text{Private-choice IC}&\text{No}&\text{No}&\text{Yes}&\text{No}&\text{Yes}&\text{Yes}
\end{array}
\end{equation}
\endgroup

For every $i\in N$ and every report in the domain of~\eqref{eq:GM_static_regime_constraint_reductions}, the corresponding incentive constraints are
\begin{equation}\label{eq:GM_static_regime_IC_comparison}
\begin{aligned}
\Pi_i(\tau,\px{}(\cdot);\tau_i)
&\geq\Pi_i((\widehat\tau_i,\tau_{-i}),\px{}(\cdot);\tau_i)
&&\text{(reporting IC)},\\
\Pi_i(\tau,x(\cdot);\tau_i)
&\geq\Pi_i((\widehat\tau_i,\tau_{-i}),
(\widehat x_i(\cdot),x_{-i}(\cdot));\tau_i)
&&\text{(joint IC)}.
\end{aligned}
\end{equation}
When $\tau$ is observable, take $\widehat\tau_i=\tau_i$; when no private-choice IC is required, the benchmark directly executes $x=\px{}(\widehat\tau)(s)$.

For each existing regime label $j$, let $\Pi^{j}$ denote the
supremum of the same $\Pi_P$ over that benchmark's requirements.
For these constraint relaxations of the same underlying direct-design problem (cf. \citealp{TianGeneralDynamic2026}), the ordering follows from constraint inclusion: $\mathcal T_i(\tau_i)\subseteq T_i$, direct execution removes private-choice IC, and observable types remove reporting IC, holding the remaining rules fixed. Thus,
\begin{equation}\label{eq:GM_static_regime_payoff_ordering}
\begin{gathered}
\Pi^{1B}\geq\Pi^{3B^{\mathrm{HI+V}}}\geq\Pi^{2B^{\mathrm{HI}}}\geq\Pi^{3B^{\mathrm{HI+HA}}},\\
\Pi^{1B}\geq\Pi^{2B^{\mathrm{HA}}}\geq\Pi^{4B}\geq\Pi^{3B^{\mathrm{HI+HA}}}, \Pi^{3B^{\mathrm{HI+V}}}\geq\Pi^{4B}.
\end{gathered}
\end{equation}
The first-best-to-fourth-best payoff difference therefore has
two exact decompositions:
\begin{equation}\label{eq:GM_static_regime_payoff_decomposition}
\begin{aligned}
\Pi^{1B}-\Pi^{4B} &={}(\Pi^{1B}-\Pi^{2B^{\mathrm{HI}}}) +(\Pi^{2B^{\mathrm{HI}}}-\Pi^{3B^{\mathrm{HI+V}}})+(\Pi^{3B^{\mathrm{HI+V}}}-\Pi^{4B})\\
&={}(\Pi^{1B}-\Pi^{2B^{\mathrm{HA}}}) +(\Pi^{2B^{\mathrm{HA}}}-\Pi^{3B^{\mathrm{HI+HA}}})+(\Pi^{3B^{\mathrm{HI+HA}}}-\Pi^{4B}).
\end{aligned}
\end{equation}
The verification terms satisfy
$\Pi^{2B^{\mathrm{HI}}}-\Pi^{3B^{\mathrm{HI+V}}}\leq0$
and $\Pi^{3B^{\mathrm{HI+HA}}}-\Pi^{4B}\leq0$;
the other increments along these paths are nonnegative.
No general ordering between $2B^{\mathrm{HI}}$ and $4B$, or
between $2B^{\mathrm{HA}}$ and $3B^{\mathrm{HI+V}}$, follows. The two decompositions distinguish the institutional costs associated with hidden information and hidden actions from the potential gains from verification, revealing how different informational arrangements affect the costs of implementing economic allocation rules.

Consider the type-linear gross payoff $u_i(x,\theta;\eta_i)=\eta_i g_i(x_i,\theta)$, $i\in N$, where $g_i$ is increasing and differentiable in $x_i$. Then $u_{i,\eta_i}=g_i$, and the virtual surplus simplifies to \(\Phi^N(\eta,x,\theta)=u_P(x,\theta)+\sum_{i\in N}\eta_i^{\mathrm{vir}}(\eta_i)g_i(x_i,\theta), \qquad \eta_i^{\mathrm{vir}}(\eta_i):=\eta_i-\Lambda_i(\eta_i).\)

With the law of $(\eta,\theta)$ exogenous to the allocation and no additional across-instance allocation restrictions, consider the pointwise relaxation $\sup_{x\in A}\Phi^N(\eta,x,\theta)$. At an interior maximizer, the first-order conditions are
\begin{equation}\label{eq:multiagent_relaxed_foc}
\eta_i^{\mathrm{vir}}(\eta_i)g_{i,x_i}(x_i,\theta)
+u_{P,x_i}(x,\theta)=0,
\qquad i\in N.
\end{equation}
In particular, if $g_i(x_i,\theta)=x_i$, as in the standard linear valuation model, these conditions reduce to $\eta_i^{\mathrm{vir}}(\eta_i)+u_{P,x_i}(x,\theta)=0$, $i\in N$.

\paragraph{Joint-feasibility first-order conditions.}
Suppose $A$ is convex in a finite-dimensional allocation space and
$\Phi^N(\eta,\cdot,\theta)$ is differentiable and concave on $A$
for almost every $(\eta,\theta)$. For almost every such
$(\eta,\theta)$ and $x\in A$,
\begin{equation}\label{eq:GM_verified_relaxed_joint_VI}
x\in\arg\max_{z\in A}\Phi^N(\eta,z,\theta)\quad\text{if and only if}\quad
\left\langle\nabla_x\Phi^N(\eta,x,\theta),z-x\right\rangle\leq0,
\qquad\forall z\in A.
\end{equation}
If $x\in\operatorname{int}A$, this reduces to
$\nabla_x\Phi^N(\eta,x,\theta)=0$, hence to
\eqref{eq:multiagent_relaxed_foc} under the stated payoff assumption.
Necessity follows by taking the directional derivative along the segment from $x$ to $z$; sufficiency follows from concavity.

\begin{example}[Screening and hidden-action distortions]\label{ex:GM_quadratic_production}
Consider one screening agent with $x=(q,-a)\in A$, where $q\geq0$ is a public-good output fixed under private-input deviations in $a$. Only $\eta$ varies with type; private signals are degenerate, and induced laws conditional on $(\widehat\eta,a)$ are type-independent. Let $u(x;\eta)=\eta q-(a-\bar a)^2/(2\kappa)$ and $u_P(x)=\lambda qa-q^2/2$, where $\kappa,\lambda,\bar a>0$ and $\kappa\lambda^2<1$.
The common input-choice set is an interval containing $\bar a$ and the optima derived below, which are interior to $A$ and the common execution capacity, with $q>0$. The comparison holds the allocation capacity and information technology fixed, with Assumption~\ref{ass:GM_optimal_contracting_regularity}(i)--(ii) imposed on screened mechanisms and their implementing profiles.

Let $\mathcal Y(B\mid\theta,\tau,\widehat\tau,\px{}(\widehat\tau),x)=\mathbb P(a+\varepsilon\in B\mid a)$ for $B\in\mathcal B(Y)$, with this experiment in $\mathcal Y_i$. Let $d=y=a+\varepsilon$ and $t(\widehat\eta,d)=w(\widehat\eta)+\beta(\widehat\eta)d$, where $w\in\mathbb R$, $|\beta|\leq\bar\iota$, and the nondegenerate noise $\varepsilon$ satisfies $\mathbb E[|\varepsilon|\mid a]<\infty$ and $\mathbb E[\varepsilon\mid a]=0$ under both subjective and reference laws. Under hidden action, only $d$ is contractible. Strict concavity of the agent's input-choice objective gives
\begin{equation}\label{eq:action_incentive_requirement}
\left.\frac{\partial}{\partial a}\mathbb E_{y,d}[t\mid\widehat\tau,a]\right|_{a=\mathring a}
=\beta(\widehat\eta)
=\frac{\mathring a-\bar a}{\kappa},
\qquad |\beta(\widehat\eta)|\leq\bar\iota.
\end{equation}
Thus, for an interior $\mathring a$, $\mathring a$ is implementable if and only if 
 $|\mathring a-\bar a|\leq\kappa\bar\iota.$
The same inequality is necessary at boundary optima since the common input-choice interval contains $\bar a$. Direct assignment imposes no restriction on $\beta$ for input obedience.

Let $\eta^{\mathrm{vir}}=\eta-\Lambda(\eta)$. The pointwise gross- and virtual-surplus objectives have the common form
\(
 \eta q+\lambda qa-q^2/2-(a-\bar a)^2/(2\kappa)
\)
with $\eta$ replaced by $\eta^{\mathrm{vir}}$ under screening. Their Hessian is negative definite by $\kappa\lambda^2<1$. At an unconstrained interior optimum, $q=\eta+\lambda a$ (respectively $q=\eta^{\mathrm{vir}}+\lambda a$) and $a=\bar a+\kappa\lambda q$. Imposing the input incentive bound gives
\begin{equation}\label{eq:quadratic_unrestricted_benchmarks}
 \begin{aligned}
 q^{1B}&=\frac{\eta+\lambda\bar a}{1-\kappa\lambda^2},
 &q^{2B^{\mathrm{HI}}}
 &=\frac{\eta^{\mathrm{vir}}+\lambda\bar a}{1-\kappa\lambda^2},\\
 q^{2B^{\mathrm{HA}}}
 &=q^{1B}-\kappa\lambda[\lambda q^{1B}-\bar\iota]_+,
 &q^{3B^{\mathrm{HI+HA}}}
 &=q^{2B^{\mathrm{HI}}}
   -\kappa\lambda[\lambda q^{2B^{\mathrm{HI}}}-\bar\iota]_+,
 \end{aligned}
\end{equation}
where $[z]_+=\max\{z,0\}$. Since $q>0$, only the upper input bound can bind; then $a=\bar a+\kappa\bar\iota$. Strict concavity and feasibility of the displayed solutions imply global pointwise optimality.

Let $F$ have the density specified in Assumption~\ref{ass:GM_optimal_contracting_regularity}(i), and suppose $\Lambda\geq0$ and $\eta^{\mathrm{vir}}$ is nondecreasing. All displayed output schedules are nondecreasing. For each screened schedule and its associated input $a(\eta)$, set
$U(\eta)=\int_{\underline\eta}^{\eta}q(z)\,dz$, $\beta(\eta)=(a(\eta)-\bar a)/\kappa$, and $w(\eta)=U(\eta)-\eta q(\eta)+(a(\eta)-\bar a)^2/(2\kappa)-\beta(\eta)a(\eta)$.
After any report $r$, the unique optimal input is $a(r)$, and $U(r)+(\eta-r)q(r)\leq U(\eta)$ by monotonicity. Hence the menu is JBIC even without verification and satisfies interim IR with $U(\underline\eta)=0$. Without private-choice IC, set $t(r)=U(r)-rq(r)+(a(r)-\bar a)^2/(2\kappa)$. When $\eta$ is observable, set $U(\eta)=0$ for every $\eta$.

For any competing screened mechanism in the same class, mimicking $r\leq\eta$ and its input strategy yields $U(\eta)\geq U(r)+(\eta-r)q(r)$. Taking $r=\eta$ for type $\eta+h$ and letting $h\downarrow0$ gives $U'\geq q$ a.e. by absolute continuity. Integration by parts and IR yield
\[
 \Pi_P=\mathbb E[\eta q+\lambda qa-q^2/2-(a-\bar a)^2/(2\kappa)-U(\eta)]
 \leq\mathbb E[\eta^{\mathrm{vir}}q+\lambda qa-q^2/2-(a-\bar a)^2/(2\kappa)].
\]
The pointwise solutions maximize this bound with or without the input restriction, and the constructed menus attain it. For public types the gross-surplus bound is attained by zero rents. Hence, within the specified mechanism classes,
\[
 q^{1B}\geq q^{2B^{\mathrm{HI}}}=q^{3B^{\mathrm{HI+V}}}\geq q^{4B}, q^{1B}\geq q^{2B^{\mathrm{HA}}}\geq q^{3B^{\mathrm{HI+HA}}}=q^{4B}.
\]
There is no general ranking between the two second-best outputs. The distortions are
\begin{equation}\label{eq:full_distortion_decomposition}
\begin{aligned}
q^{1B}-q^{2B^{\mathrm{HI}}}&=\frac{\Lambda(\eta)}{1-\kappa\lambda^2}, q^{1B}-q^{2B^{\mathrm{HA}}}=\kappa\lambda[\lambda q^{1B}-\bar\iota]_+,\\
q^{1B}-q^{4B}&=\frac{\Lambda(\eta)}{1-\kappa\lambda^2}+\kappa\lambda[\lambda q^{2B^{\mathrm{HI}}}-\bar\iota]_+.
\end{aligned}
\end{equation}
Away from the kink $\lambda q^{2B^{\mathrm{HI}}}=\bar\iota$,
\[
 \frac{\partial q^{4B}}{\partial\Lambda}
 =\begin{cases}
 -(1-\kappa\lambda^2)^{-1},&\lambda q^{2B^{\mathrm{HI}}}<\bar\iota,\\
 -1,&\lambda q^{2B^{\mathrm{HI}}}>\bar\iota.
 \end{cases}
\]
When the input-incentive constraint is slack, the adjustment of privately implemented inputs amplifies the output response to screening distortions. Once the constraint binds, input adjustment is restricted, leaving only the direct output response.
For $\eta\sim U[0,1]$, $\Lambda=1-\eta$ and $\eta^{\mathrm{vir}}=2\eta-1$; the formulas apply, for example, when $\lambda\bar a>1$ and the other stated interiority conditions hold. In particular, the information distortion is $(1-\eta)/(1-\kappa\lambda^2)$. In the limiting case $\lambda=0$ with interior output, it is $\Lambda(\eta)$. The attained values satisfy $\Pi^{3B^{\mathrm{HI+V}}}=\Pi^{2B^{\mathrm{HI}}}$ and $\Pi^{4B}=\Pi^{3B^{\mathrm{HI+HA}}}$; neither second-best branch generally dominates the other. These equalities are specific to the fixed evidence and capacity class.

For a separate joint-capacity illustration, let $q_i\geq0$, $\sum_{i\in N}q_i\leq\overline q$, $\overline q>0$, with other coordinates fixed and no further output constraints. Under the preceding type-linear payoff assumptions, $\partial_{q_i}g_i>0$ and strict concavity of $\Phi^N$, the relaxed output optimum satisfies
\begin{equation}\label{eq:multiagent_capacity_foc}
 \eta_i^{\mathrm{vir}}(\eta_i)
 \frac{\partial g_i(x_i(q_i,a_i),\theta)}{\partial q_i}
 +\frac{\partial u_P(x(q,a),\theta)}{\partial q_i}
 \begin{cases}=\xi,&q_i>0,\\\leq\xi,&q_i=0,\end{cases}
\end{equation}
\(\xi\geq0,$ and $ \xi\left(\overline q-\sum_{i\in N}q_i\right)=0.\)
The multiplier $\xi$ is the shared-resource scarcity rent; implementation still requires JBIC condition~\eqref{eq:GM_static_joint_reporting_action_IC}.
\end{example}

Theorem~\ref{thm:multiagent_virtual_surplus} extends the classical inverse-hazard representation \citep{Myerson1981} to screening with partial verification and privately implemented allocations; it recovers the conventional representation under conventional screening and the zero-wedge envelope condition. Whereas \citet{BallKattwinkel2025} derive virtual values under probabilistic authentication and \citet{AhmadzadehWaizmann2026} optimize screening with costly inspection, here report feasibility and evidence generated by hidden actions are separate restrictions. The verification wedge identifies the part of the rent derivative that the conventional screening envelope omits when truthful reporting is a boundary optimum of the payoff maximized over private choices. Under Assumption~\ref{ass:GM_optimal_contracting_regularity}(i)--(iii), information technology and disclosure may affect screening rents through the conditional expected type derivative of utility and the verification wedge, as well as the costs and feasibility of inducing private choices. The information system that sustains privately implemented behavior thus also shapes the cost of screening. Relative to endogenous monitoring models \citep{GeorgiadisSzentes2020,LiYang2020}, this additional rent channel motivates the joint optimization in Section~5.

\subsection{Peer Information and Coupled Incentives}

We now study peer-information discipline and evidence-mediated private-choice incentives under JBIC. The central question is how information held or generated by other agents can discipline individual reporting and private choices, and thereby affect the possibilities for economic coordination.

\paragraph{Peer predictions and reporting incentives.}
For each $i\in N$, let $b_i^{-i}(\cdot\mid\tau_i)$ be the marginal of $b_i$ on $T_{-i}$. Fix $(\px{},\mathcal S,\mathcal Y,\mathcal D)$, pre-choice information, and strategy domains. Following \citet{MillerResnickZeckhauser2005}, add to $t_i(\widehat\tau,\px{}(\widehat\tau),d)$ the component
$t_i^{\mathrm{peer}}(\widehat\tau)
:=\gamma_i\operatorname{sc}_i
\bigl(b_i^{-i}(\cdot\mid\widehat\tau_i),\widehat\tau_{-i}\bigr)$ for $\gamma_i\geq0.$
Here $\operatorname{sc}_i$ is a scoring rule on $\Delta(T_{-i})$.

For the quadratic-score case, let $\mathcal P_{-i}$ be the partition of $T_{-i}$ induced by a finite-valued statistic. For $p\in\Delta(T_{-i})$ and $\widehat\tau_{-i}\in C\in\mathcal P_{-i}$, define \(\operatorname{sc}_i(p,\widehat\tau_{-i})=2p(C)-\sum_{B\in\mathcal P_{-i}}p(B)^2.\) Scored predictions are full laws or, for the quadratic score above, vectors $(p(C))_{C\in\mathcal P_{-i}}$.

\begin{assumption}[Scoring rules]
\label{ass:GM_peer_discipline_regularity}
\leavevmode
\begin{enumerate}[label=(\roman*)]
\item \emph{Strict propriety.} For each $i\in N$ and $p,q\in\Delta(T_{-i})$ with distinct scored predictions,
\[
\int_{T_{-i}}\operatorname{sc}_i(p,\widehat\tau_{-i})\,p(d\widehat\tau_{-i})>
\int_{T_{-i}}\operatorname{sc}_i(q,\widehat\tau_{-i})\,p(d\widehat\tau_{-i}).
\]
\item \emph{Integrability.} For every $i\in N$, $\tau_i\in T_i$, and $\widehat\tau_i\in\mathcal T_i(\tau_i)$, \(\int\left|\operatorname{sc}_i\bigl(b_i^{-i}(\cdot\mid\widehat\tau_i),\widehat\tau_{-i}\bigr)\right| \,b_i^{-i}(d\widehat\tau_{-i}\mid\tau_i)<\infty.\) \end{enumerate}
\end{assumption}

For $\widehat\tau_i\in\mathcal T_i(\tau_i)$, define the
\textbf{peer-information divergence}
\begin{equation}
\label{eq:peer_information_divergence}
\Delta_i^{\mathrm{peer}}(\tau_i,\widehat\tau_i)
:=\int\Bigl[\operatorname{sc}_i\bigl(b_i^{-i}(\cdot\mid\tau_i),\widehat\tau_{-i}\bigr)
-\operatorname{sc}_i\bigl(b_i^{-i}(\cdot\mid\widehat\tau_i),\widehat\tau_{-i}\bigr)
\Bigr] \,b_i^{-i}(d\widehat\tau_{-i}\mid\tau_i).
\end{equation}
Strict propriety gives $\Delta_i^{\mathrm{peer}}\geq0$, with strict
inequality if the scored predictions differ.

For the quadratic score, \(\Delta_i^{\mathrm{peer}}(\tau_i,\widehat\tau_i) =\sum_{C\in\mathcal P_{-i}}\bigl[b_i^{-i}(C\mid\tau_i)-b_i^{-i}(C\mid\widehat\tau_i)\bigr]^2.\)

For the following peer-discipline results, fix $\Gamma$ and $x(\cdot)$ and suppose Assumption~\ref{ass:GM_static_regularity}(i)--(iii) holds for the base and scored mechanisms. Evaluate $\Pi_i$ without $t_i^{\mathrm{peer}}$. For each $i\in N$, $\tau_i\in T_i$, and $\widehat\tau_i\in\mathcal T_i(\tau_i)$, let
\[
\widehat x_i(\cdot)\in\arg\max_{\substack{x_i(\cdot):\\ x_i(\tau_i',\widehat\tau_i',\px{}_i(\cdot),s_i)\in\mathcal X_i(\tau_i')\\ \text{for all arguments in its domain}}}
\Pi_i((\widehat\tau_i,\tau_{-i}),(x_i(\cdot),x_{-i}(\cdot));\tau_i),
\]
with attainment under Assumption~\ref{ass:GM_static_regularity}(ii).
Define the {\em critical peer-score scale}
\begin{equation}
\label{eq:peer_score_threshold}
\gamma_i^*:=
\sup_{\substack{\tau_i\in T_i,\ \widehat\tau_i\in\mathcal T_i(\tau_i)\\
\widehat\tau_i\neq\tau_i}}
\frac{\bigl[\Pi_i((\widehat\tau_i,\tau_{-i}),(\widehat x_i(\cdot),x_{-i}(\cdot));\tau_i)-\Pi_i(\tau,x(\cdot);\tau_i)\bigr]_+}
{\Delta_i^{\mathrm{peer}}(\tau_i,\widehat\tau_i)}.
\end{equation}
Use $c/0=+\infty$ for $c>0$, $0/0=0$, and $\gamma_i^*=0$ if $\mathcal T_i(\tau_i)=\{\tau_i\}$ for all $\tau_i\in T_i$.

\begin{theorem}[\textbf{Peer-information discipline}]
\label{thm:dynamic_peer_discipline}
Under Assumption~\ref{ass:GM_peer_discipline_regularity}:
\begin{enumerate}
\item[(i)] \textbf{Reporting discipline.}
For each $i\in N$, if $\gamma_i^*<\infty$ and $\gamma_i\geq\gamma_i^*$, then, for all $\tau_i\in T_i$, $\widehat\tau_i\in\mathcal T_i(\tau_i)\setminus\{\tau_i\}$, and every private-choice strategy $\widehat x_i(\cdot)$,
\[
\begin{aligned}\Pi_i((\widehat\tau_i,\tau_{-i}),(\widehat x_i(\cdot),x_{-i}(\cdot));\tau_i) -\Pi_i(\tau,x(\cdot);\tau_i)-\gamma_i\Delta_i^{\mathrm{peer}}(\tau_i,\widehat\tau_i)\leq0.
\end{aligned}
\]
\item[(ii)] \textbf{Joint incentive compatibility.}
If $\gamma_i^*<\infty$ and $\gamma_i\geq\gamma_i^*$ for all $i\in N$, $x=\px{}(\tau)(s)$ under $(\tau,x(\cdot))$ almost surely conditional on every $(\theta,\tau)$, and \(\Pi_i(\tau,x(\cdot);\tau_i)\geq \Pi_i(\tau,(\widehat x_i(\cdot),x_{-i}(\cdot));\tau_i)\) for all $i\in N$, $\tau_i\in T_i$, and every private-choice strategy $\widehat x_i(\cdot)$, then $\Gamma$ with the added peer-score transfers is JBIC for $\px{}$.
\item[(iii)] \textbf{Continuous-type limit of peer discipline.}
Suppose $\operatorname{sc}_i$ has the quadratic form above and the vector $b_i^{-i}(\cdot\mid\eta_i):=(b_i^{-i}(C\mid\tau_i(\eta_i)))_{C\in\mathcal P_{-i}}$ is differentiable in $\eta_i$. For $h\downarrow0$ with $\tau_i(\eta_i-h)\in\mathcal T_i(\tau_i(\eta_i))$,
\begin{equation}
\label{eq:local_peer_divergence}
\Delta_i^{\mathrm{peer}}(\eta_i,\eta_i-h)
=h^2\left\|
\frac{\partial b_i^{-i}(\cdot\mid\eta_i)}{\partial\eta_i}
\right\|_2^2+o(h^2)
\qquad\text{as }h\downarrow0.
\end{equation}

If, along some sequence $h_n\downarrow0$,
\[
\lim_{n\to\infty}
\frac{\Pi_i((\tau_i(\eta_i-h_n),\tau_{-i}),(\widehat x_i(\cdot),x_{-i}(\cdot));\tau_i(\eta_i))-\Pi_i(\tau,x(\cdot);\tau_i(\eta_i))}{h_n}>0,
\]
then $\gamma_i^*=+\infty$.
\end{enumerate}
\end{theorem}

Theorem~\ref{thm:dynamic_peer_discipline} identifies both the value and the limitations of peer information as an incentive instrument. Predictive accuracy can discipline reporting even when agents subsequently optimize their private choices, but it cannot by itself ensure choice obedience. It cannot substitute for JBIC when
the scoring term changes information or when truth-telling leaves a
profitable action-only deviation.

\textbf{Predictive separation} holds if $
\Delta_i^{\mathrm{peer}}(\tau_i,\widehat\tau_i)>0,
\; \forall i\in N,\ \tau_i\in T_i,\ \widehat\tau_i\in\mathcal T_i(\tau_i)\setminus\{\tau_i\}.$
For finite type and report spaces and bounded reporting--action deviation gains, predictive separation implies $\gamma_i^*<\infty$; without separation, the threshold may be infinite.

We now establish a sufficient condition for predictive separation in terms of the underlying information structure.
Consider the ordered scalar-type coordinates $\eta_i\in E_i^F$, with
finite $E^F=\prod_{i\in N}E_i^F$ and $n\geq2$.  In this benchmark the
complete type/report domains in~\eqref{eq:peer_score_threshold} are
$T_i=\{\tau_i(\eta_i):\eta_i\in E_i^F\}$ and their existing
verification subsets $\mathcal T_i(\tau_i)$.  Let $f(\eta)>0$ on $E^F$.
For profiles $\eta,\eta'$, their coordinatewise maximum and minimum
are $\eta\vee\eta'$ and $\eta\wedge\eta'$.  Types are
{\em strictly affiliated} if
\begin{equation}
\label{eq:affiliation}
f(\eta\vee\eta')f(\eta\wedge\eta')
>f(\eta)f(\eta')
\end{equation}
whenever $\eta$ and $\eta'$ are incomparable.  With strictly positive
mass this is strict supermodularity of $\log f$ on incomparable
profiles.  On a rectangular domain, a sufficient condition for a positive $C^2$ density is
$\partial^2\log f(\eta)/(\partial\eta_i\partial\eta_j)>0$
for $i\neq j$.

Suppose the subjective predictions of truthful peer reports in this example are
\(
b_i^{-i}(\eta_{-i}\mid\eta_i)
=\frac{f(\eta_i,\eta_{-i})}
{\displaystyle\sum_{e_{-i}\in E_{-i}^F}f(\eta_i,e_{-i})}.
\)

\begin{corollary}[\textbf{Peer discipline under strictly affiliated types}]
\label{cor:affiliated_peer_discipline}
Under Assumption~\ref{ass:GM_peer_discipline_regularity}, in the finite type/report benchmark above, suppose
$f>0$ is strictly affiliated on $E^F$, and each $i$ has some
$j\ne i$ with $|E_j^F|\geq2$.  If $b_i^{-i}$ agrees with the displayed
conditional law, $\operatorname{sc}_i$ is strictly proper on the full peer-report distributions, and the numerator in~\eqref{eq:peer_score_threshold}
is bounded over the finite verifiable-report domain, then predictive separation holds and, for every $i\in N$,
\[
\inf_{\substack{\tau_i\in T_i,\ \widehat\tau_i\in\mathcal T_i(\tau_i)\\
\widehat\tau_i\ne\tau_i}}
\Delta_i^{\mathrm{peer}}(\tau_i,\widehat\tau_i)>0,
\qquad \gamma_i^*<\infty.
\]
If $\mathcal T_i(\tau_i)=\{\tau_i\}$ for all $\tau_i\in T_i$, then $\gamma_i^*=0$; otherwise the displayed infimum is over a nonempty set. Theorem~\ref{thm:dynamic_peer_discipline}(i) applies for every $\gamma_i\geq\gamma_i^*$.
\end{corollary}

Affiliation alone need not separate predictions scored on a finite partition. By Theorem~\ref{thm:dynamic_peer_discipline}(iii), even strong correlation may leave nearby predictions arbitrarily close: finite quadratic scores may discipline discrete or nonlocal false reports. With positive first-order deviation gains and second-order predictive losses, increasing the score weight cannot sustain truthful reporting against arbitrarily close deviations.
Predictive informativeness therefore need not imply sufficient incentive power, and private-action and verification requirements remain relevant even when agents' information is correlated.

\paragraph{Coupled private-choice incentives.} Let $x_i=(a_i,x_{i,-a})$ with $a_i\in\mathbb R$. Let $h_i=(\tau_i,\widehat\tau_i,\px{}_i(\cdot),s_i)$. Fix $x_{i,-a}$ and the other agents' strategies; let $\mathring a_i$ be the corresponding coordinate of $\px{}_i(s_i)$. The $a_i$-dependent gross payoff is $-(a_i-a_i^0)^2/(2\kappa_i)$, $\kappa_i>0$, where $a_i^0$ is the baseline input. Under agent $i$'s subjective conditional law given $h_i$, define $
\overline t_i(a_i\mid h_i):=\mathbb E_i[t_i(\widehat\tau,\px{}(\widehat\tau),d)\mid h_i; a_i],$
using the information-production and disclosure kernels with $x_i=(a_i,x_{i,-a})$ and integrating unobserved peer choices.

For the transfer-rule comparison in (ii), let $\iota_i^{\mathrm{req}}(h_i):=(\mathring a_i-a_i^0)/\kappa_i$ and $\varnothing\ne\mathfrak T\subseteq\{t:T\times A^S\times D\to\mathbb R^n\}$. Fix $(\px{},\mathcal Y,\mathcal D)$, the other agents' strategies for each conditional optimization, and the pre-choice conditional laws across $t\in\mathfrak T$.

\begin{proposition}[\textbf{Coupled private-choice incentives}]
\label{prop:coupled_continuation_obedience}
For each $i,h_i$ with a defined subjective conditional law, suppose $\mathring a_i\in\operatorname{int}\{a_i\in\mathbb R:(a_i,x_{i,-a})\in\mathcal X_i(\tau_i)\}$ is an interval, $\overline t_i(\cdot\mid h_i)$ is differentiable, and $-(a_i-a_i^0)^2/(2\kappa_i)+\overline t_i(a_i\mid h_i)$ is strictly concave in $a_i$ on that interval. Then:
\begin{enumerate}
\item[(i)] \textbf{Conditional optimality.}
\[
\mathring a_i\in\arg\max_{a_i:(a_i,x_{i,-a})\in\mathcal X_i(\tau_i)}
\left\{-\frac{(a_i-a_i^0)^2}{2\kappa_i}+\overline t_i(a_i\mid h_i)\right\}
\]
if and only if
\begin{equation}\label{eq:coupled_obedience_foc}
\frac{\mathring a_i-a_i^0}{\kappa_i}
=\left.\frac{\partial\overline t_i(a_i\mid h_i)}{\partial a_i}
\right|_{a_i=\mathring a_i}.
\end{equation}
For $\widehat\tau_i=\tau_i$, this is conditional obedience.

\item[(ii)] \textbf{Joint incentive supportability.} Suppose $\overline\iota_i\geq0$ for all $i$ and
\begin{align*}
\text{(N)}\quad &
\left|\left.\partial_{a_i}\overline t_i(a_i\mid h_i)
\right|_{a_i=\mathring a_i}\right|\leq\overline\iota_i,
\quad\forall t\in\mathfrak T,\ \forall i,h_i,\\
\text{(S)}\quad &
\forall(\iota_i(h_i))_{i,h_i}\in
\prod_{i,h_i}[-\overline\iota_i,\overline\iota_i],\
\exists t\in\mathfrak T:\\
&\left.\partial_{a_i}\overline t_i(a_i\mid h_i)
\right|_{a_i=\mathring a_i}=\iota_i(h_i),
\quad\forall i,h_i,
\end{align*}
where $t$ in (S) satisfies the differentiability and strict concavity conditions above for all $i,h_i$. Then
\[
\begin{aligned}
&\exists t\in\mathfrak T:\quad
\mathring a_i\in\arg\max_{a_i:(a_i,x_{i,-a})\in\mathcal X_i(\tau_i)}
\left\{-\frac{(a_i-a_i^0)^2}{2\kappa_i}+\overline t_i(a_i\mid h_i)\right\},
\quad\forall i,h_i\\
&\text{if and only if}\quad |\iota_i^{\mathrm{req}}(h_i)|\leq\overline\iota_i,
\quad\forall i,h_i.
\end{aligned}
\]

\item[(iii)] \textbf{Evidence-mediated coupling.} Let $n=2$ and suppose $Y^{\otimes}$ contains a nondegenerate $\mathcal Y$ satisfying \(\mathbb E[y_i\mid\theta,\tau,\widehat\tau,\px{}(\widehat\tau),x]=a_1a_2, \qquad i=1,2.\) Let $d=y$ and $t_i(\widehat\tau,\px{}(\widehat\tau),d)=d_i$. Suppose \(\mathbb E_i[|a_j|\mid h_i]<\infty,\qquad \mathbb E_i[|y_i|\mid h_i;a_i]<\infty,\quad \forall a_i:(a_i,x_{i,-a})\in\mathcal X_i(\tau_i), j\ne i,\) with conditional versions consistent with $\mathcal Y$. Then $\mathring a_i$ is conditionally optimal if and only if
\begin{equation}\label{eq:GM_coupled_evidence_response}
\mathring a_i=a_i^0+\kappa_i\mathbb E_i[a_j\mid h_i],
\qquad j\ne i.
\end{equation}
\end{enumerate}
\end{proposition}

For deterministic peer inputs, the system in (iii) is nonsingular if
$1-\kappa_1\kappa_2\ne0$; its unique solution is an interior conditional
best-response profile if it lies in the interiors of both true-capacity
intervals. Each interior best response has slope $\kappa_i>0$ in the peer
input, even though produced evidence is conditionally independent given $x$
and the other inputs of $\mathcal Y$. Type correlation alone does not imply
such coupling. Conditional scalar optimality in (i)--(iii) does not replace the JBIC.

Relative to the peer-scoring literature \citep{MillerResnickZeckhauser2005,Azrieli2021,BergemannKohMorris2026}, the relevant comparison here is between the orders of predictive losses and maximum gains from joint reporting and private-choice deviations (Theorem~\ref{thm:dynamic_peer_discipline}), whereas private-choice incentives require joint supportability under a common transfer rule (Proposition~\ref{prop:coupled_continuation_obedience}; \citealp{Holmstrom1979,MengTian2013}). Peer scores discipline reports through differences in predictive accuracy, whereas private-choice incentives depend on how actual choices affect contractual payoffs. Information utilization in teams also depends on strategic interactions among agents \citep{CamboniPorcellacchia2025}. Conditional independence of evidence does not imply separability of private-choice incentives: the dependence of evidence on joint economic activities and its utilization through rewards can link one agent's incentives to the choices of others.

\section{Joint Optimal Mechanism and Information Design: Information Value and Institutional Organization}

Information-production technology determines what can be learned and substantiated, while information utilization determines how the resulting evidence enters incentives and contractual arrangements. Their interaction shapes the implementability and economic value of allocation rules. We therefore examine information-production technology, information utilization, and contractual arrangements as interdependent components of institutional design, jointly optimizing the allocation rule, information-production technology, disclosure rule, and reward rule subject to technological feasibility and joint incentive compatibility. Information technology and disclosure affect the payoffs from truthful implementation and joint reporting--private-choice deviations, potentially changing equilibrium reporting and private-choice rules rather than merely realized decisions.

Consider a direct mechanism $\Gamma$ without imposing a participation constraint. We characterize optimal information technology and disclosure and examine when their economic functions can be performed by alternative contractual instruments.

\subsection{Information-Production Possibilities and Feasible Disclosure}

Define the set of feasible joint information-production technologies satisfying individual information-production capacities and conditional independence by
\[
Y^{\otimes}:=\left\{\mathcal Y:\begin{array}{l}
(\mathcal Y)_i(\cdot\mid\cdot,\tau,\cdot,\cdot,\cdot)\in\mathcal Y_i, \forall i\in N,\ \tau\in T,\\[2pt]
\mathcal Y=\displaystyle\prod_{i\in N}(\mathcal Y)_i
\end{array}\right\}.
\]

\begin{definition}[Information feasibility]
\label{def:information_feasibility}
Given $\mathcal Y\in Y^{\otimes}$, a conditional disclosure experiment $\mathbb P(d\in\cdot\mid\theta,\tau,\widehat\tau,\px{}(\cdot),x)$ is \emph{information feasible} from $\mathcal Y$ if there exists $\mathcal D:T\times A^S\times Y\to\Delta(D)$ such that
\begin{equation}\label{eq:GM_section5_information_feasibility}
\mathbb P\bigl(d\in B\mid\theta,\tau,\widehat\tau,\px{}(\cdot),x\bigr)
=\int_Y\mathcal D(B\mid\widehat\tau,\px{}(\cdot),y)\,
\mathcal Y(dy\mid\theta,\tau,\widehat\tau,\px{}(\cdot),x)
\end{equation}
for all $B\in\mathcal B(D)$, $\theta\in\Theta,$ $\tau\in T,$ $\widehat\tau\in\prod_{i\in N}\mathcal T_i(\tau_i),$ $\px{}(\cdot)\in A^S$, and $x\in\prod_{i\in N}\mathcal X_i(\tau_i).$
Denote by $\operatorname{FI}(\mathcal Y)$ the set of all information-feasible conditional disclosure experiments from $\mathcal Y$.
\end{definition}

Bayes plausibility requires that the average posterior equal the conditional prior. Attainable disclosure experiments are further constrained by the technology through which economic decisions generate evidence.

\begin{proposition}[\textbf{Information feasibility and Bayes plausibility}]
\label{prop:feasible_information}
Let $\Gamma$ be a direct mechanism with $\mathcal Y\in Y^{\otimes}$.
Then:
\begin{enumerate}[label=\textup{(\roman*)}]
\item \textbf{Blackwell dominance.} Under~\eqref{eq:GM_section5_information_feasibility}, for all $(\widehat\tau,\px{}(\cdot))\in T\times A^S$,
\(
\mathcal Y\succeq_B
\mathbb P\bigl(d\in\cdot\mid\theta,\tau,\widehat\tau,
                   \px{}(\cdot),x\bigr)
\)
on $\{(\theta,\tau,x)\in\Theta\times T\times X:\widehat\tau\in\prod_{i\in N}\mathcal T_i(\tau_i),\ x\in\prod_{i\in N}\mathcal X_i(\tau_i)\}$.
\item \textbf{Bayes plausibility.} For every $B\in\mathcal B(\Theta\times T\times X)$,
\begin{equation}\label{eq:GM_section5_conditional_bayes_plausibility}
\int_D\mathbb P\bigl((\theta,\tau,x)\in B\mid\widehat\tau,\px{}(\cdot),d\bigr)\,
\mathbb P\bigl(dd\mid\widehat\tau,\px{}(\cdot)\bigr)
=\mathbb P\bigl((\theta,\tau,x)\in B\mid\widehat\tau,\px{}(\cdot)\bigr),
\end{equation}
for almost every $(\widehat\tau,\px{}(\cdot))$ under the law induced by $(\Gamma,\widehat\tau,x(\cdot),\mathbb P_0)$.
\item \textbf{Insufficiency of Bayes plausibility.} There exist $\mathcal Y\in Y^{\otimes}$ and $\mathbb P(d\in\cdot\mid\theta,\tau,\widehat\tau,\px{}(\cdot),x)$ satisfying~\eqref{eq:GM_section5_conditional_bayes_plausibility} but not~\eqref{eq:GM_section5_information_feasibility} for any $\mathcal D$.
\end{enumerate}
\end{proposition}

Effective institutional design requires distinguishing three economic restrictions: the statistical consistency of beliefs, the technological attainability of information, and the incentive compatibility of allocation rules. Neither posterior consistency nor technological attainability alone guarantees implementation. Unlike separate Blackwell garblings for individual report--allocation contexts, information feasibility requires one common disclosure kernel across truthful and deviating paths. Relative to \citet{Blackwell1953,KamenicaGentzkow2011,BergemannHeumannMorris2026,BergemannHeumannMorrisJPE2026}, the additional restriction here is that contractual experiments must be attainable from privately constrained, action-dependent evidence and evaluated jointly with its production incentives.

\subsection{Existence, Continuity, and Robustness of Joint Optimal Design}

Information feasibility restricts the experiments that a technology can support; JBIC further restricts implementable contracts. For $\mathcal Y\in Y^{\otimes}$ and $\mathcal D$ with the domain in~\eqref{eq:GM_direct_rules}, define the \emph{implementable contract set} by $\mathfrak C(\mathcal D;\mathcal Y)
:=\{(\px{},t):(\tau,\px{}(\cdot))\in\operatorname{JBNE}(\Gamma)\}$, and $
\, \Gamma=(T,\mathcal T;\px{},\mathcal Y,\mathcal D,t).$
Under truthful reporting, $\mathbb P_W(\cdot;\Gamma,\tau,\px{}(\cdot),\mathbb P_0)$ is independent of the private-choice strategy profile implementing $\px{}$. Throughout, $\mathcal Y\in Y^{\otimes}$, $(\px{},t)\in\mathfrak C(\mathcal D;\mathcal Y)$, and $u_P(x,\theta,t)\in L^1(\mathbb P_W(\cdot;\Gamma,\tau,\px{}(\cdot),\mathbb P_0))$.
The principal's expected payoff is
\(
\Pi_P(\Gamma,\tau,\px{}(\cdot);\mathbb P_0)
:=\int_W u_P(x,\theta,t)\,
  d\mathbb P_W(\cdot;\Gamma,\tau,\px{}(\cdot),\mathbb P_0).
\)
With $\sup\varnothing=-\infty$, define the three nested values:
\[
\begin{aligned}
\Pi_P^*(\mathcal D;\mathcal Y)
&:=\sup_{(\px{},t)\in\mathfrak C(\mathcal D;\mathcal Y)}
\Pi_P(\Gamma,\tau,\px{}(\cdot);\mathbb P_0),\\
\Pi_P^{**}(\mathcal Y)&:=\sup_{\mathcal D}\Pi_P^*(\mathcal D;\mathcal Y),\\
\Pi_P^{***}&:=\sup_{\mathcal Y\in Y^{\otimes}}\Pi_P^{**}(\mathcal Y).
\end{aligned}
\]
Integrability ensures finite individual payoffs, not a finite supremum or attainment. Equivalently,
\begin{equation}\label{eq:GM_joint_YD_information_program}
\Pi_P^{***}
=\sup_{\substack{\mathcal Y\in Y^{\otimes},\ \mathcal D\\
(\px{},t)\in\mathfrak C(\mathcal D;\mathcal Y)}}
\Pi_P(\Gamma,\tau,\px{}(\cdot);\mathbb P_0).
\end{equation}
For every $(\mathcal D,\mathcal Y)$ in the stated domains, $
\Pi_P^*(\mathcal D;\mathcal Y)\le\Pi_P^{**}(\mathcal Y)\le\Pi_P^{***}.$
The three nested values identify the incremental economic value of endogenizing information utilization and information-production technology in institutional design.
For attainment of~\eqref{eq:GM_joint_YD_information_program}, impose the following conditions.

\begin{assumption}[Regularity for joint optimal design]
\label{ass:GM_joint_design_regularity}
\leavevmode
\begin{enumerate}[label=\textup{(\roman*)}]
\item \textbf{Finite spaces.} $|\Theta|,\ |T|,\ |X|,\ |S|,\ |Y|,\ |D|<\infty$.
\item \textbf{Information-production capacities.} $\varnothing\ne Y^{\otimes},\,
\forall i\in N,\ \forall\tau_i\in T_i:\;
\varnothing\ne\mathcal Y_i=\overline{\mathcal Y_i}.$
Closure is in the finite-dimensional conditional-kernel topology.
\item \textbf{Compact joint payoff image.} The following subset of
$\mathbb R^{(n+1)|\Theta||T||X|}$ is compact:
\begin{equation}\label{eq:GM_joint_payoff_image}
\left\{
\left(u_P(x,\theta,t),\
        \bigl(u_i(x,\theta,t_i)\bigr)_{i\in N}\right)_{
        (\theta,\tau,x)\in\Theta\times T\times X}:
 t\in\mathbb R^n\right\}.
\end{equation}
For each indexed $\tau$, the $u_i$ in this vector is the payoff
function specified by its type coordinate $\tau_i$.
\item \textbf{Implementability.}
\(
\exists\,\mathcal Y\in Y^{\otimes},\ \exists\,\mathcal D:
\quad\mathfrak C(\mathcal D;\mathcal Y)\ne\varnothing.
\)
\end{enumerate}
\end{assumption}

Joint information and mechanism design raises an existence problem because changing information rules changes both attainable payoffs and the incentive constraints governing implementation.

\begin{theorem}[\textbf{Existence and continuity of optimal values}]
\label{thm:recursive_information_design}
Under Assumption~\ref{ass:GM_joint_design_regularity}:
\begin{enumerate}[label=\textup{(\roman*)}]
\item \textbf{Joint optimum.} There exists a direct mechanism
$\Gamma^*=(T,\mathcal T;\px{}^{***},\mathcal Y^*,\mathcal D^*,t^*)$
such that
\begin{equation}\label{eq:GM_joint_optimum_attained}
\begin{gathered}
\mathcal Y^*\in Y^{\otimes},\quad
\mathcal D^*:T\times A^S\times Y\to\Delta(D),\quad
(\px{}^{***},t^*)\in\mathfrak C(\mathcal D^*;\mathcal Y^*),\\
\Pi_P(\Gamma^*,\tau,\px{}^{***}(\cdot);\mathbb P_0)
=\max_{\substack{\mathcal Y\in Y^{\otimes},\ \mathcal D\\
(\px{},t)\in\mathfrak C(\mathcal D;\mathcal Y)}}
\Pi_P(\Gamma,\tau,\px{}(\cdot);\mathbb P_0)
=\max_{\mathcal Y\in Y^{\otimes}}\Pi_P^{**}(\mathcal Y)=\Pi_P^{***}.
\end{gathered}
\end{equation}
No a priori bound on $t$ is imposed.
\item \textbf{Attainment and implementability.} The finite value $\Pi_P^*(\mathcal D;\mathcal Y)$ is attained whenever $\mathfrak C(\mathcal D;\mathcal Y)\ne\varnothing$. The implementable-technology set $\{\mathcal Y\in Y^{\otimes}:\Pi_P^{**}(\mathcal Y)>-\infty\}$ is compact, and $\Pi_P^{**}(\mathcal Y)$ is attained throughout this set.
\item \textbf{Continuity.} On the full disclosure--production and production domains, respectively,
\[
\text{If }(\mathcal D^k,\mathcal Y^k)\to(\mathcal D,\mathcal Y),\text{ then }
\limsup_{k\to\infty}\Pi_P^*(\mathcal D^k;\mathcal Y^k)\le\Pi_P^*(\mathcal D;\mathcal Y),
\]
\begin{equation}\label{eq:GM_joint_value_usc}
\text{If }\mathcal Y^k\to\mathcal Y,\text{ then }
\limsup_{k\to\infty}\Pi_P^{**}(\mathcal Y^k)
\le\Pi_P^{**}(\mathcal Y).
\end{equation}
On the subspace
$\{\mathcal Y\in Y^{\otimes}:\Pi_P^{**}(\mathcal Y)>-\infty\}$,
the following \emph{feasible-path transfer} condition, adapted from the transfer-continuity approach of \citet{TianZhou1992,TianZhou1995}, is necessary and
sufficient for continuity (equivalently, lower semicontinuity) of $\Pi_P^{**}$:
\begin{equation}\label{eq:GM_joint_transfer_condition}
\begin{gathered}
\forall\mathcal Y\in\{\mathcal Y'\in Y^{\otimes}:\Pi_P^{**}(\mathcal Y')>-\infty\},\quad
\forall a<\Pi_P^{**}(\mathcal Y),\\
\exists\,U\ni\mathcal Y:\quad
\forall\mathcal Y'\in U,\quad
\exists\mathcal D',\quad
\exists(\px{},t')\in\mathfrak C(\mathcal D';\mathcal Y'):\quad
\Pi_P(\Gamma',\tau,\px{}(\cdot);\mathbb P_0)>a,
\end{gathered}
\end{equation}
where $U$ is a relative neighborhood in that subspace and
$\Gamma'=(T,\mathcal T;\px{},\mathcal Y',\mathcal D',t')$.
Under this condition,
\begin{equation}\label{eq:GM_joint_value_continuity}
\text{If }\mathcal Y^k\to\mathcal Y,\ \Pi_P^{**}(\mathcal Y^k)>-\infty,\text{ then }
\Pi_P^{**}(\mathcal Y^k)\to\Pi_P^{**}(\mathcal Y),
\end{equation}
for every implementable limit technology $\mathcal Y$.
The corresponding characterization holds for $\Pi_P^*$ on the subspace of pairs $(\mathcal D,\mathcal Y)$ with $\Pi_P^*(\mathcal D;\mathcal Y)>-\infty$: continuity (equivalently, lower semicontinuity) is equivalent to the condition that, for every such pair and every $a<\Pi_P^*(\mathcal D;\mathcal Y)$, $\exists U\ni(\mathcal D,\mathcal Y)$ such that $\forall(\mathcal D',\mathcal Y')\in U$, $\exists(\px{},t')\in\mathfrak C(\mathcal D';\mathcal Y')$ with $\Pi_P((T,\mathcal T;\px{},\mathcal Y',\mathcal D',t'),\tau,\px{}(\cdot);\mathbb P_0)>a.$
Here $U$ is a relative neighborhood in that subspace. 
\item \textbf{Optimal technologies.} The set of optimal technologies satisfies
\begin{equation}\label{eq:GM_joint_optimal_technology_compact}
\varnothing\ne
\operatorname*{argmax}_{\mathcal Y\in Y^{\otimes}}
\Pi_P^{**}(\mathcal Y)
\quad\text{is compact}.
\end{equation}
\end{enumerate}
\end{theorem}

The problem-specific step in the existence argument is the construction of a joint payoff representation that preserves both the principal's objective and all joint deviation incentives. Standard compactness arguments then establish attainment in this representation.\footnote{Bounded payoffs alone do not ensure compactness of the attainable image. Closedness of information-capacity sets suffices for their compactness here; convexity is not required. The joint payoff-image assumption excludes unrestricted quasilinear transfers; attainment in such environments may instead be established separately, for example by direct construction of a global optimum. Existence does not require interiority or differentiability.}

\begin{proposition}[\textbf{Upper hemicontinuity of optimal-rule correspondences}]
\label{prop:GM_joint_information_transfer}
Under Assumption~\ref{ass:GM_joint_design_regularity}:
\begin{enumerate}[label=\textup{(\roman*)}]
\item \textbf{Information technology.} Suppose~\eqref{eq:GM_joint_transfer_condition} holds. For every sequence
$\mathcal Y^k\to\mathcal Y$ within the implementable-technology
subspace and every sequence of fixed-technology optimizers
\[
\begin{gathered}
\Gamma^k=(T,\mathcal T;\px{}^{k},\mathcal Y^k,\mathcal D^k,t^k),\qquad
(\px{}^{k},t^k)\in\mathfrak C(\mathcal D^k;\mathcal Y^k),\\
\Pi_P(\Gamma^k,\tau,\px{}^{k}(\cdot);\mathbb P_0)
=\Pi_P^{**}(\mathcal Y^k),
\end{gathered}
\]
there exist a subsequence $k_j$ and a direct mechanism
$\Gamma=(T,\mathcal T;\px{},\mathcal Y,\mathcal D,t)$ such that
\begin{equation}\label{eq:GM_joint_optimal_rules_stability}
\begin{gathered}
\Gamma^{k_j}\longrightarrow\Gamma
\quad\text{in the kernel--payoff-image coordinates
of~\eqref{eq:GM_joint_payoff_image}},\\
(\px{},t)\in\mathfrak C(\mathcal D;\mathcal Y),\qquad
\Pi_P(\Gamma,\tau,\px{}(\cdot);\mathbb P_0)=\Pi_P^{**}(\mathcal Y).
\end{gathered}
\end{equation}
Consequently, in this representation, the fixed-technology argmax
correspondence is nonempty, compact-valued, and upper hemicontinuous.
\item \textbf{Disclosure and production.} Under the corresponding feasible-path transfer condition for $\Pi_P^*$ in Theorem~\ref{thm:recursive_information_design}(iii), the conclusions of (i), including~\eqref{eq:GM_joint_optimal_rules_stability}, hold correspondingly for sequences of implementable pairs $(\mathcal D^k,\mathcal Y^k)$ and $\Pi_P^*$-optimizers. The fixed-disclosure-and-production argmax correspondence is nonempty, compact-valued, and upper hemicontinuous in the same representation. No convergence of the original unbounded reward vectors is required.
\end{enumerate}
\end{proposition}

\paragraph{Robust near-optimal implementation.}
Under Assumption~\ref{ass:GM_joint_design_regularity}, suppose that for every $\mathcal Y\in Y^{\otimes}$ with $\Pi_P^{**}(\mathcal Y)>-\infty$ and $\varepsilon>0$, there exist $\mathcal D$, $(\px{},t)\in\mathfrak C(\mathcal D;\mathcal Y)$, and a relative neighborhood $U$ of $\mathcal Y$ in $\{\mathcal Y'\in Y^{\otimes}:\Pi_P^{**}(\mathcal Y')>-\infty\}$ such that
\begin{equation}\label{eq:GM_joint_robust_near_optimality}
\Pi_P(\Gamma,\tau,\px{}(\cdot);\mathbb P_0)
>\Pi_P^{**}(\mathcal Y)-\varepsilon, \forall\mathcal Y'\in U:\qquad
(\px{},t)\in\mathfrak C(\mathcal D;\mathcal Y').
\end{equation}
Then feasible-path transfer~\eqref{eq:GM_joint_transfer_condition} holds, so Theorem~\ref{thm:recursive_information_design}(iii) and Proposition~\ref{prop:GM_joint_information_transfer}(i) apply.

Let $\mathcal Y$ be implementable and $a<\Pi_P^{**}(\mathcal Y)$.
Choose $0<\varepsilon<(\Pi_P^{**}(\mathcal Y)-a)/2$ and
$(\px{},\mathcal D,t)$ satisfying
\eqref{eq:GM_joint_robust_near_optimality}.
Continuity of the principal's payoff in $\mathcal Y'$ for the fixed rules gives, on a smaller relative neighborhood,
\(
\Pi_P((T,\mathcal T;\px{},\mathcal Y',\mathcal D,t),
\tau,\px{}(\cdot);\mathbb P_0)>a.
\)
JBIC holds throughout that neighborhood by~\eqref{eq:GM_joint_robust_near_optimality}, proving~\eqref{eq:GM_joint_transfer_condition}.
For the single-star value, the analogous sufficient condition requires, at each implementable pair $(\mathcal D,\mathcal Y)$ and for every $\varepsilon>0$, an $\varepsilon$-optimal contract $(\px{},t)$ satisfying $(\px{},t)\in\mathfrak C(\mathcal D';\mathcal Y')$ for all $(\mathcal D',\mathcal Y')\in U$, where $U$ is a relative neighborhood of that pair in the implementable-pair subspace. Continuity of the payoff for the fixed contract gives the corresponding feasible-path transfer condition by the same argument.

Economic performance may remain continuous even when optimal contractual rules change or previously implementable rules cease to be implementable. Feasible-path transfer allows endogenous rules to adjust; robust near-optimal implementation requires fixed rules to retain JBIC locally. In finite environments, strict slack preserves the relevant nontrivial inequalities locally, provided remaining binding constraints and implementation requirements are preserved. The economic issue is institutional adaptation to changing information rules; the argument applies the maximum-theorem and transfer-continuity logic of \citet{TianZhou1992,TianZhou1995}.

\begin{remark}[Extensions beyond finite information spaces]
The existence argument extends to a standard Borel economy \emph{if}
its chosen topology gives relatively compact compatible kernels,
disclosure rules, and implementable reward-payoff representations;
preserves their direct-mechanism factorization, capacity restrictions,
and closed JBIC graph; allows a measurable reconstruction of each
limit as a direct mechanism; and makes the principal's objective
upper semicontinuous: $\Gamma^k\to\Gamma$ implies $\limsup_{k\to\infty}
\Pi_P(\Gamma^k,\tau,\px{}^{k}(\cdot);\mathbb P_0)
\le\Pi_P(\Gamma,\tau,\px{}(\cdot);\mathbb P_0).
\)
Observation-channel convergence and decentralized strategic measures
provide relevant tools \citep{YukselLinder2012,YukselSaldi2017};
conditional-independence closure may require a topology of information
\citep{BarbieGupta2014}.  For noncompact reward representations, one alternative is compactness
of upper-level sets of the principal's objective on the JBIC design domain
in the chosen topology~\citep{FeinbergKasyanovVoorneveld2014}.  Such extensions require a topology that preserves both joint incentive compatibility and the underlying information structure.
\end{remark}

\subsection{Institutional Value of Information Technologies}

The economic superiority of an information technology depends on the institutional opportunities it supports. Extending the Coase--Williamson comparison of institutional arrangements to information technology, we rank technologies by the contractual experiments they can reproduce across truthful and deviating paths.

For $\mathcal Y,\mathcal Y'\in Y^{\otimes}$, $\mathcal Y'$ \emph{institutionally dominates} $\mathcal Y$, denoted by $\mathcal Y'\succeq\mathcal Y$, if $\operatorname{FI}(\mathcal Y)\subseteq\operatorname{FI}(\mathcal Y')$. Equivalently, for every $\mathcal D$ there exists $\mathcal D'$ such that
\begin{equation}\label{eq:GM_s4_lawful_replication}
\begin{aligned}
\int_Y\mathcal D'(B\mid\widehat\tau,\px{}(\cdot),y')\,
 \mathcal Y'(dy'\mid\theta,\tau,\widehat\tau,\px{}(\cdot),x) =\int_Y\mathcal D(B\mid\widehat\tau,\px{}(\cdot),y)\,
 \mathcal Y(dy\mid\theta,\tau,\widehat\tau,\px{}(\cdot),x)
\end{aligned}
\end{equation}
for all $B\in\mathcal B(D)$, $\theta\in\Theta$, $\tau\in T$, $\widehat\tau\in\prod_{i\in N}\mathcal T_i(\tau_i)$, $\px{}(\cdot)\in A^S$, and $x\in\prod_{i\in N}\mathcal X_i(\tau_i)$.

\begin{theorem}[\textbf{Institutional value and dominance of information-production technologies}]
\label{prop:GM_information_production_dominance}
Let $\mathcal Y,\mathcal Y'\in Y^{\otimes}$. Whenever $\mathcal Y'\succeq\mathcal Y$, the statements involving $(\mathcal D,\mathcal D')$ hold for every pair satisfying~\eqref{eq:GM_s4_lawful_replication}. Then:
\begin{enumerate}[label=\textup{(\roman*)}]
\item \textbf{Preorder and equivalence.} The relation $\succeq$ is a preorder on $Y^{\otimes}$. Moreover,
$\mathcal Y'\succeq\mathcal Y$ and $\mathcal Y\succeq\mathcal Y'$ if and only if $\operatorname{FI}(\mathcal Y)=\operatorname{FI}(\mathcal Y')$.
The equivalence classes are partially ordered by $\succeq$.
\item \textbf{Equality of implementable contracts.} If $\mathcal Y'\succeq\mathcal Y$, for each replicating pair $(\mathcal D,\mathcal D')$, \(\mathfrak C(\mathcal D;\mathcal Y)=\mathfrak C(\mathcal D';\mathcal Y').\) The principal's payoff is preserved for every $(\px{},t)\in\mathfrak C(\mathcal D;\mathcal Y)$ under this substitution.
\item \textbf{Optimal-value comparison.} If $\mathcal Y'\succeq\mathcal Y$, then $\Pi_P^*(\mathcal D';\mathcal Y')=\Pi_P^*(\mathcal D;\mathcal Y)$ and $\Pi_P^{**}(\mathcal Y')\ge\Pi_P^{**}(\mathcal Y)$. If also $\mathcal Y\succeq\mathcal Y'$, then $\Pi_P^{**}(\mathcal Y')=\Pi_P^{**}(\mathcal Y)$.
\item \textbf{Optimal information-production technology.} If $\mathcal Y'\succeq\mathcal Y$ for all $\mathcal Y\in Y^{\otimes}$, then $\Pi_P^{**}(\mathcal Y')=\Pi_P^{***}$. Under Assumption~\ref{ass:GM_joint_design_regularity}, there exist $\mathcal D'$ and $(\px{},t)\in\mathfrak C(\mathcal D';\mathcal Y')$ attaining $\Pi_P^{***}$.
\end{enumerate}
\end{theorem}

The comparison is sufficient, not necessary, for an optimal information technology. A Blackwell garbling from $\mathcal Y'$ to $\mathcal Y$ depending only on the report, recommended allocation function, and produced information suffices, by composition with any $\mathcal D$. A truthful-path garbling alone, or one requiring the hidden state, true type, or actual action, does not establish~\eqref{eq:GM_s4_lawful_replication}. The ranking holds at fixed payoffs and private-signal law, without an additional cost of substituting technologies. \citet{Gjesdal1982} and \citet{Kim1995} compare information systems in agency problems, while \citet{BergemannMorris2016} compare information structures through their implications for Bayes correlated equilibria. Here replication of contractual record laws across admissible joint deviations, with private signals held fixed, preserves both the implementable-contract set and the payoff of each implementable contract, not merely the optimized value. It complements the costly monitoring analyses of \citet{GeorgiadisSzentes2020,LiYang2020}.

\begin{example}[Blackwell dominance and institutional value]
This example distinguishes the epistemic role of information emphasized by \citet{Hayek1945} from its incentive role emphasized by \citet{Hurwicz1972}: greater informativeness about economic fundamentals need not yield greater institutional value.
Consider one agent with a singleton type and a singleton private-signal space, $\Theta=X=A=Y=D=\{0,1\}$, and equal probabilities on the two states under both beliefs and the reference law. The agent's actual allocation capacity is $X$, and its information-production capacity admits both deterministic experiments $\mathcal Y$ and $\mathcal Y'$ given by \(\mathcal Y(\{x\}\mid\theta,\tau,\widehat\tau,\px{}(\cdot),x)=1,\ \mathcal Y'(\{\theta\}\mid\theta,\tau,\widehat\tau,\px{}(\cdot),x)=1\) on the entire kernel domain. 

Let $u_1(x,\theta,t_1)=t_1-x$ and $u_P(x,\theta,t_1)=(2+\theta)x-t_1^2.$
Reporting is trivial and conditional independence is automatic. On the recommended path $x=1$, $\mathcal Y$ is uninformative about $\theta$ whereas $\mathcal Y'$ perfectly reveals it, and thus strictly Blackwell dominates the former on that path. Nevertheless, under $\mathcal Y$ full disclosure and the reward rule $t_1(1)=0$, $t_1(0)=-2$ (suppressing the report and allocation-function arguments) strictly implement $x=1$, since $-1>-2$. The resulting principal payoff is $5/2$, the upper bound on expected payoff under any design. Under $\mathcal Y'$, for any recommendation and any lawful disclosure and reward rules, the distribution of rewards is invariant to the actual action; hence $x=0$ strictly dominates $x=1$ for the agent. Every JBIC design under $\mathcal Y'$ therefore implements $x=0$ and yields a nonpositive principal payoff, with zero attained by zero rewards. Consequently, $\Pi_P^{**}(\mathcal Y')=0<\frac52=\Pi_P^{**}(\mathcal Y).$ 
Both optima are attained directly, without imposing bounds on transfers or invoking the compact payoff-image assumption.
\end{example}

The epistemic value of information concerns what agents can learn; its incentive value concerns what allocation rules institutions can implement. Information technology must therefore be evaluated not only by its statistical informativeness but also by the contractual opportunities it provides. Statistically distinct technologies may be institutionally equivalent under mutual dominance, whereas equality of their optimized institutional values alone does not imply such equivalence.

\subsection{Optimal Information-Production Technology and Disclosure}

Information production and utilization perform distinct but interdependent economic functions. When institutional dominance does not resolve the choice of technology, their optimal design requires examining how each instrument affects payoffs and joint incentives, and which optimization methods remain applicable. Fix $(\px{},t)$ and $x(\cdot)$ with $x=\px{}(\tau)(s)$ almost surely conditional on every $(\theta,\tau)$ under truthful reports. For $\Gamma=(T,\mathcal T;\px{},\mathcal Y,\mathcal D,t)$, suppress these arguments of the principal's payoff and write $\Pi_P(\mathcal Y,\mathcal D)$. Define agent $i$'s incentive gap for the joint deviation $(\widehat\tau_i,\widehat x_i(\cdot))$ by
\begin{equation}\label{eq:GM_s5_affine_objective_gaps}
\begin{aligned}
\Delta_i(\widehat\tau_i,\widehat x_i(\cdot);\tau_i,\mathcal Y,\mathcal D)
={}&\Pi_i(\tau,x(\cdot);\tau_i)-\Pi_i((\widehat\tau_i,\tau_{-i}),
(\widehat x_i(\cdot),x_{-i}(\cdot));\tau_i).
\end{aligned}
\end{equation}
Let $\Delta(\mathcal Y,\mathcal D)$ denote the \emph{joint incentive-gap vector} indexed by $i\in N$, $\tau_i\in T_i$, $\widehat\tau_i\in\mathcal T_i(\tau_i)$, and $\widehat x_i(\cdot)$, with multipliers $\lambda\ge0$. The common Lagrangian is \(L(\mathcal Y,\mathcal D;\lambda)=\Pi_P(\mathcal Y,\mathcal D)+\lambda\cdot\Delta(\mathcal Y,\mathcal D).\) When one information rule is fixed, suppress it from these arguments. $(\tau,x(\cdot))\in\operatorname{JBNE}(\Gamma)$ if and only if $\Delta(\mathcal Y,\mathcal D)\ge0$.

\paragraph{Optimal information-production technology.}
For $\mathcal D$, under Assumption~\ref{ass:GM_joint_design_regularity}(i), define the attainable gap--payoff set $\mathcal V=\{(\Delta(\mathcal Y),\Pi_P(\mathcal Y)):\mathcal Y\in Y^{\otimes}\}.$

The organization of information production determines the joint contractual opportunities available to an institution. Even when individual technological capacities are convex, independent production can restrict these opportunities and limit the applicability of conventional convex optimization methods.

\begin{theorem}[\textbf{Optimal information-production technology}]\label{thm:GM_optimal_information_production}
Under Assumption~\ref{ass:GM_joint_design_regularity}(i), fix $\px{}$, $t$, $x(\cdot)$, and $\mathcal D$ as above. Suppose $\mathcal Y_i$ is compact in the finite conditional-kernel topology for every $i\in N$ and $\tau_i\in T_i$ and $\Delta(\mathcal Y)\ge0$ for some $\mathcal Y\in Y^{\otimes}$. Then:
\begin{enumerate}[label=\textup{(\roman*)}]
\item \textbf{Component optimality.} Every globally optimal information technology $\mathcal Y^*$ satisfies, for all $i\in N$,
\[
(\mathcal Y^*)_i\in
\arg\max_{\substack{(\mathcal Y)_i:\,
(\mathcal Y)_i(\mathcal Y^*)_{-i}\in Y^{\otimes}\\
\Delta((\mathcal Y)_i(\mathcal Y^*)_{-i})\ge0}}
\Pi_P((\mathcal Y)_i(\mathcal Y^*)_{-i}).
\] If $\mathcal Y_i$ is a polytope for every $\tau_i\in T_i$, this component condition is equivalent to the existence of multipliers $\lambda^{(i)}\ge0$ such that
\[
\lambda^{(i)}\cdot\Delta(\mathcal Y^*)=0,\ (\mathcal Y^*)_i\in
\arg\max_{(\mathcal Y)_i:\,
(\mathcal Y)_i(\mathcal Y^*)_{-i}\in Y^{\otimes}}
L((\mathcal Y)_i(\mathcal Y^*)_{-i};\lambda^{(i)}).
\]
\item \textbf{Global optimality.} A technology $\mathcal Y^*\in Y^{\otimes}$ with $\Delta(\mathcal Y^*)\ge0$ is globally optimal if there exists $\lambda^*\ge0$ such that \(\lambda^*\cdot\Delta(\mathcal Y^*)=0,\ \mathcal Y^*\in\arg\max_{\mathcal Y\in Y^{\otimes}}L(\mathcal Y;\lambda^*).\) If $\mathcal Y_i$ is a polytope for every $i\in N$ and $\tau_i\in T_i$, the latter maximum is attained at a combination of extreme points of the complete marginal capacity sets.
\item \textbf{Convexified dual value.} We have
\begin{equation}\label{eq:GM_production_convexified_dual}
\begin{aligned}
\max_{\substack{\mathcal Y\in Y^{\otimes}\\\Delta(\mathcal Y)\ge0}}\Pi_P(\mathcal Y)
&\le\inf_{\lambda\ge0}\max_{\mathcal Y\in Y^{\otimes}}L(\mathcal Y;\lambda)\\
&=\max_{\substack{(\delta,v)\in\operatorname{co}\mathcal V\\\delta\ge0}}v.
\end{aligned}
\end{equation}
The inequality can be strict even when $\mathcal Y_i$ is a polytope for every $i\in N$ and $\tau_i\in T_i$. If the inequality is an equality and the dual infimum is attained, the conditions in (ii) are also necessary for global optimality.
\end{enumerate}
In particular, these conditions apply to the information technology of a jointly optimal mechanism when the remaining rules and an implementing strategy are held fixed.
\end{theorem}

\begin{example}[Independent production and a strict duality gap]
Can individually convex information-production capacities support the same institutional opportunities as their joint convexification? This example shows that independence can restrict attainable incentive-compatible payoffs even when each agent's technological capacity is convex.

Let $n=2$, with singleton type, state and private-signal spaces, $X=A=Y=D=\{0,1\}^2$, and full actual allocation capacities. The complete marginal experiments are constant Bernoulli kernels, with $(\mathcal Y)_1(\{1\}\mid\cdot)=p$ and $(\mathcal Y)_2(\{1\}\mid\cdot)=q$, $p,q\in[0,1]$. Let $\px{}(\tau)(s)=(1,1)$, $d=y$, $t_i(d)=d_i$, $u_i(x,\theta,t_i)=(1-x_i)(t_i-1/2)$, and $u_P(x,\theta,t)=t_1t_2$. Reporting is trivial. Truthful implementation gives each agent zero; deviations to $x_1=0$ and $x_2=0$ yield $p-1/2$ and $q-1/2$, respectively. Thus $\Delta(\mathcal Y)\ge0$ if and only if $p,q\le1/2$, and $\Pi_P(\mathcal Y)=pq$. The primal value is $\max_{0\le p,q\le1/2}pq=1/4$.
For every $\lambda_1,\lambda_2\ge0$, the maximum of $L=pq+\lambda_1(1/2-p)+\lambda_2(1/2-q)$ on $[0,1]^2$ satisfies $\max L\ge\tfrac12\bigl[L|_{p=q=0}+L|_{p=q=1}\bigr]=\tfrac12.$
For $\lambda_1=\lambda_2=1/2$, the four vertex values are $1/2,0,0,1/2$, so the dual value is $1/2$ and the duality gap is $1/4$.

The convexified value is attained by an equal mixture of $(p,q)=(0,0)$ and $(1,1)$: $
\mathbb E[p]=\mathbb E[q]=1/2,\ \mathbb E[pq]=1/2\ne\mathbb E[p]\mathbb E[q]=1/4.$
This mixture violates conditional independence. It would require common randomization unobserved at the private-choice stage; if observed before choices, conditional incentives must be checked again. Convexification in~\eqref{eq:GM_production_convexified_dual} is therefore a relaxation, not an implementation result.
\end{example}

The example identifies an institutional restriction beyond individual technological capacities: coordinating evidence production can enlarge contractual opportunities without changing marginal evidence distributions or individual incentive gaps. In the Coase--Williamson perspective, the organization of information production matters for attainable economic performance, not merely the capabilities of its individual components. These conditional results do not establish strong duality for the full joint design problem.

Related work on endogenous monitoring jointly designs contracts and information acquisition \citep{GeorgiadisSzentes2020,LiYang2020}. We characterize the joint optimization of conditionally independent evidence-production technologies constrained by private capacities and joint reporting and private-choice incentives. Although each component problem is linear under the stated polyhedral conditions, their joint optimization can exhibit a strict duality gap. Convexifying the attainable payoff and incentive-gap image therefore need not preserve the original institutional possibilities.

\paragraph{Optimal information disclosure.}

The nonconvexity of optimization over independent information technologies contrasts with the linear structure of disclosure conditional on an information-production kernel. The same payoff--incentive Lagrangian yields the characterization of optimal disclosure.

A disclosure kernel is \emph{uninformative} if \(\mathcal D(\cdot\mid\widehat\tau,\px{}(\cdot),y) =\mathcal D(\cdot\mid\widehat\tau,\px{}(\cdot),y') \qquad(\forall y,y'\in Y).\) Full-record disclosure can be implemented by an injective encoding of $Y$ into $D$. Use $\delta_z$ for the Dirac measure at $z\in D$. When $Y\subseteq D$, the \emph{full-record disclosure kernel} $\mathcal D^F$ directly reveals $y$: $\mathcal D^F(\cdot\mid\widehat\tau,\px{}(\cdot),y)=\delta_y$ for all $y\in Y$.

Under Assumption~\ref{ass:GM_joint_design_regularity}(i), fix $\mathcal Y\in Y^{\otimes}$ and write $z=(\widehat\tau,\px{}(\cdot),y)\in T\times A^S\times Y$.
The finite disclosure domain is
$\prod_{z\in T\times A^S\times Y}\Delta(D)$.
Define the row coefficients $H_z(d;\lambda)$ of the affine objective by
\begin{equation}\label{eq:GM_s5_evidence_score_expansion}
L(\mathcal D;\lambda)
=\sum_z\sum_{d\in D}\mathcal D(\{d\}\mid z)H_z(d;\lambda).
\end{equation}

Whereas information-production technology determines, conditional on economic activity, the law of evidence available for contracting, information disclosure determines which distinctions in that evidence enter contractual payoffs and incentives.

\begin{theorem}[\textbf{Optimal information disclosure}]
\label{thm:GM_general_optimal_disclosure}
Under Assumption~\ref{ass:GM_joint_design_regularity}(i), fix $\mathcal Y\in Y^{\otimes}$, $\px{}$, $t$, and $x(\cdot)$ as above. Suppose $\Delta(\mathcal D)\ge0$ for some $\mathcal D$. Then $\mathcal D^*\in\arg\max_{\mathcal D:\Delta(\mathcal D)\ge0}\Pi_P(\mathcal D)$ if and only if (i) holds. The Lagrangian maximization in (i) is equivalent to (ii).
\begin{enumerate}[label=\textup{(\roman*)}]
\item \textbf{Dual characterization.} There exists $\lambda^*\ge0$ such that
\begin{equation}\label{eq:GM_s5_disclosure_KKT}
\begin{gathered}
\Delta(\mathcal D^*)\ge0,\ \lambda^*\cdot\Delta(\mathcal D^*)=0,\\
\mathcal D^*\in\arg\max_{\mathcal D:T\times A^S\times Y\to\Delta(D)}
L(\mathcal D;\lambda^*).
\end{gathered}
\end{equation}
\item \textbf{Evidence-score maximization.} For every $z\in T\times A^S\times Y$ and $d\in D$,
\begin{equation}\label{eq:GM_s5_evidence_score_support}
\text{If }\mathcal D^*(\{d\}\mid z)>0,\ H_z(d;\lambda^*)=\max_{d'\in D}H_z(d';\lambda^*).
\end{equation}
\end{enumerate}
In particular, the characterization applies to the disclosure rule of a jointly optimal mechanism with its remaining rules and implementing strategy fixed.
\end{theorem}

\begin{figure}[H]
\centering
\singlespacing
{\setlength{\unitlength}{1pt}\footnotesize
\begin{picture}(420,154)
\put(30.9394,25.0000){\rule{0.24pt}{3.0303pt}}
\put(34.8788,25.0000){\rule{0.24pt}{6.0606pt}}
\put(38.8182,25.0000){\rule{0.24pt}{9.0909pt}}
\put(42.7576,25.0000){\rule{0.24pt}{12.1212pt}}
\put(46.6970,25.0000){\rule{0.24pt}{15.1515pt}}
\put(50.6364,25.0000){\rule{0.24pt}{18.1818pt}}
\put(54.5758,25.0000){\rule{0.24pt}{21.2121pt}}
\put(58.5152,25.0000){\rule{0.24pt}{24.2424pt}}
\put(62.4545,25.0000){\rule{0.24pt}{27.2727pt}}
\put(66.3939,25.0000){\rule{0.24pt}{30.3030pt}}
\put(70.3333,25.0000){\rule{0.24pt}{33.3333pt}}
\put(74.2727,25.0000){\rule{0.24pt}{36.3636pt}}
\put(78.2121,25.0000){\rule{0.24pt}{39.3939pt}}
\put(82.1515,25.0000){\rule{0.24pt}{42.4242pt}}
\put(86.0909,25.0000){\rule{0.24pt}{45.4545pt}}
\put(90.0303,25.0000){\rule{0.24pt}{48.4848pt}}
\put(93.9697,28.0303){\rule{0.24pt}{48.4848pt}}
\put(97.9091,34.0909){\rule{0.24pt}{45.4545pt}}
\put(101.8485,40.1515){\rule{0.24pt}{42.4242pt}}
\put(105.7879,46.2121){\rule{0.24pt}{39.3939pt}}
\put(109.7273,52.2727){\rule{0.24pt}{36.3636pt}}
\put(113.6667,58.3333){\rule{0.24pt}{33.3333pt}}
\put(117.6061,64.3939){\rule{0.24pt}{30.3030pt}}
\put(121.5455,70.4545){\rule{0.24pt}{27.2727pt}}
\put(125.4848,76.5152){\rule{0.24pt}{24.2424pt}}
\put(129.4242,82.5758){\rule{0.24pt}{21.2121pt}}
\put(133.3636,88.6364){\rule{0.24pt}{18.1818pt}}
\put(137.3030,94.6970){\rule{0.24pt}{15.1515pt}}
\put(141.2424,100.7576){\rule{0.24pt}{12.1212pt}}
\put(145.1818,106.8182){\rule{0.24pt}{9.0909pt}}
\put(149.1212,112.8788){\rule{0.24pt}{6.0606pt}}
\put(153.0606,118.9394){\rule{0.24pt}{3.0303pt}}
\put(28.9697,25.0000){\rule{0.52pt}{0.0230pt}}
\put(30.9394,25.0000){\rule{0.52pt}{0.0918pt}}
\put(32.9091,25.0000){\rule{0.52pt}{0.2066pt}}
\put(34.8788,25.0000){\rule{0.52pt}{0.3673pt}}
\put(36.8485,25.0000){\rule{0.52pt}{0.5739pt}}
\put(38.8182,25.0000){\rule{0.52pt}{0.8264pt}}
\put(40.7879,25.0000){\rule{0.52pt}{1.1249pt}}
\put(42.7576,25.0000){\rule{0.52pt}{1.4692pt}}
\put(44.7273,25.0000){\rule{0.52pt}{1.8595pt}}
\put(46.6970,25.0000){\rule{0.52pt}{2.2957pt}}
\put(48.6667,25.0000){\rule{0.52pt}{2.7778pt}}
\put(50.6364,25.0000){\rule{0.52pt}{3.3058pt}}
\put(52.6061,25.0000){\rule{0.52pt}{3.8797pt}}
\put(54.5758,25.0000){\rule{0.52pt}{4.4995pt}}
\put(56.5455,25.0000){\rule{0.52pt}{5.1653pt}}
\put(58.5152,25.0000){\rule{0.52pt}{5.8770pt}}
\put(60.4848,25.0000){\rule{0.52pt}{6.6345pt}}
\put(62.4545,25.0000){\rule{0.52pt}{7.4380pt}}
\put(64.4242,25.0000){\rule{0.52pt}{8.2874pt}}
\put(66.3939,25.0000){\rule{0.52pt}{9.1827pt}}
\put(68.3636,25.0000){\rule{0.52pt}{10.1240pt}}
\put(70.3333,25.0000){\rule{0.52pt}{11.1111pt}}
\put(72.3030,25.0000){\rule{0.52pt}{12.1442pt}}
\put(74.2727,25.0000){\rule{0.52pt}{13.2231pt}}
\put(76.2424,25.0000){\rule{0.52pt}{14.3480pt}}
\put(78.2121,25.0000){\rule{0.52pt}{15.5188pt}}
\put(80.1818,25.0000){\rule{0.52pt}{16.7355pt}}
\put(82.1515,25.0000){\rule{0.52pt}{17.9982pt}}
\put(84.1212,25.0000){\rule{0.52pt}{19.3067pt}}
\put(86.0909,25.0000){\rule{0.52pt}{20.6612pt}}
\put(88.0606,25.0000){\rule{0.52pt}{22.0615pt}}
\put(90.0303,25.0000){\rule{0.52pt}{23.5078pt}}
\put(92.0000,25.0000){\rule{0.52pt}{25.0000pt}}
\put(93.9697,28.0303){\rule{0.52pt}{23.5078pt}}
\put(95.9394,31.0606){\rule{0.52pt}{22.0615pt}}
\put(97.9091,34.0909){\rule{0.52pt}{20.6612pt}}
\put(99.8788,37.1212){\rule{0.52pt}{19.3067pt}}
\put(101.8485,40.1515){\rule{0.52pt}{17.9982pt}}
\put(103.8182,43.1818){\rule{0.52pt}{16.7355pt}}
\put(105.7879,46.2121){\rule{0.52pt}{15.5188pt}}
\put(107.7576,49.2424){\rule{0.52pt}{14.3480pt}}
\put(109.7273,52.2727){\rule{0.52pt}{13.2231pt}}
\put(111.6970,55.3030){\rule{0.52pt}{12.1442pt}}
\put(113.6667,58.3333){\rule{0.52pt}{11.1111pt}}
\put(115.6364,61.3636){\rule{0.52pt}{10.1240pt}}
\put(117.6061,64.3939){\rule{0.52pt}{9.1827pt}}
\put(119.5758,67.4242){\rule{0.52pt}{8.2874pt}}
\put(121.5455,70.4545){\rule{0.52pt}{7.4380pt}}
\put(123.5152,73.4848){\rule{0.52pt}{6.6345pt}}
\put(125.4848,76.5152){\rule{0.52pt}{5.8770pt}}
\put(127.4545,79.5455){\rule{0.52pt}{5.1653pt}}
\put(129.4242,82.5758){\rule{0.52pt}{4.4995pt}}
\put(131.3939,85.6061){\rule{0.52pt}{3.8797pt}}
\put(133.3636,88.6364){\rule{0.52pt}{3.3058pt}}
\put(135.3333,91.6667){\rule{0.52pt}{2.7778pt}}
\put(137.3030,94.6970){\rule{0.52pt}{2.2957pt}}
\put(139.2727,97.7273){\rule{0.52pt}{1.8595pt}}
\put(141.2424,100.7576){\rule{0.52pt}{1.4692pt}}
\put(143.2121,103.7879){\rule{0.52pt}{1.1249pt}}
\put(145.1818,106.8182){\rule{0.52pt}{0.8264pt}}
\put(147.1515,109.8485){\rule{0.52pt}{0.5739pt}}
\put(149.1212,112.8788){\rule{0.52pt}{0.3673pt}}
\put(151.0909,115.9091){\rule{0.52pt}{0.2066pt}}
\put(153.0606,118.9394){\rule{0.52pt}{0.0918pt}}
\put(155.0303,121.9697){\rule{0.52pt}{0.0230pt}}
\linethickness{0.65pt}
\qbezier[90](27.0000,25.0000)(59.5000,25.0000)(92.0000,25.0000)
\qbezier[180](92.0000,25.0000)(124.5000,75.0000)(157.0000,125.0000)
\qbezier[220](27.0000,25.0000)(92.0000,25.0000)(157.0000,125.0000)
\linethickness{0.42pt}
\qbezier[10](27.0000,25.0000)(29.4375,26.8750)(31.8750,28.7500)
\qbezier[10](35.1250,31.2500)(37.5625,33.1250)(40.0000,35.0000)
\qbezier[10](43.2500,37.5000)(45.6875,39.3750)(48.1250,41.2500)
\qbezier[10](51.3750,43.7500)(53.8125,45.6250)(56.2500,47.5000)
\qbezier[10](59.5000,50.0000)(61.9375,51.8750)(64.3750,53.7500)
\qbezier[10](67.6250,56.2500)(70.0625,58.1250)(72.5000,60.0000)
\qbezier[10](75.7500,62.5000)(78.1875,64.3750)(80.6250,66.2500)
\qbezier[10](83.8750,68.7500)(86.3125,70.6250)(88.7500,72.5000)
\qbezier[10](92.0000,75.0000)(94.4375,76.8750)(96.8750,78.7500)
\qbezier[10](100.1250,81.2500)(102.5625,83.1250)(105.0000,85.0000)
\qbezier[10](108.2500,87.5000)(110.6875,89.3750)(113.1250,91.2500)
\qbezier[10](116.3750,93.7500)(118.8125,95.6250)(121.2500,97.5000)
\qbezier[10](124.5000,100.0000)(126.9375,101.8750)(129.3750,103.7500)
\qbezier[10](132.6250,106.2500)(135.0625,108.1250)(137.5000,110.0000)
\qbezier[10](140.7500,112.5000)(143.1875,114.3750)(145.6250,116.2500)
\qbezier[10](148.8750,118.7500)(151.3125,120.6250)(153.7500,122.5000)
\linethickness{0.45pt}
\put(91.8000,25.0000){\rule{0.4pt}{0.65pt}}
\put(91.8000,28.0588){\rule{0.4pt}{0.65pt}}
\put(91.8000,31.1176){\rule{0.4pt}{0.65pt}}
\put(91.8000,34.1765){\rule{0.4pt}{0.65pt}}
\put(91.8000,37.2353){\rule{0.4pt}{0.65pt}}
\put(91.8000,40.2941){\rule{0.4pt}{0.65pt}}
\put(91.8000,43.3529){\rule{0.4pt}{0.65pt}}
\put(91.8000,46.4118){\rule{0.4pt}{0.65pt}}
\put(91.8000,49.4706){\rule{0.4pt}{0.65pt}}
\put(91.8000,52.5294){\rule{0.4pt}{0.65pt}}
\put(91.8000,55.5882){\rule{0.4pt}{0.65pt}}
\put(91.8000,58.6471){\rule{0.4pt}{0.65pt}}
\put(91.8000,61.7059){\rule{0.4pt}{0.65pt}}
\put(91.8000,64.7647){\rule{0.4pt}{0.65pt}}
\put(91.8000,67.8235){\rule{0.4pt}{0.65pt}}
\put(91.8000,70.8824){\rule{0.4pt}{0.65pt}}
\put(91.8000,73.9412){\rule{0.4pt}{0.65pt}}
\put(91.8000,77.0000){\rule{0.4pt}{0.65pt}}
\put(91.8000,80.0588){\rule{0.4pt}{0.65pt}}
\put(91.8000,83.1176){\rule{0.4pt}{0.65pt}}
\put(91.8000,86.1765){\rule{0.4pt}{0.65pt}}
\put(91.8000,89.2353){\rule{0.4pt}{0.65pt}}
\put(91.8000,92.2941){\rule{0.4pt}{0.65pt}}
\put(91.8000,95.3529){\rule{0.4pt}{0.65pt}}
\put(91.8000,98.4118){\rule{0.4pt}{0.65pt}}
\put(91.8000,101.4706){\rule{0.4pt}{0.65pt}}
\put(91.8000,104.5294){\rule{0.4pt}{0.65pt}}
\put(91.8000,107.5882){\rule{0.4pt}{0.65pt}}
\put(91.8000,110.6471){\rule{0.4pt}{0.65pt}}
\put(91.8000,113.7059){\rule{0.4pt}{0.65pt}}
\put(91.8000,116.7647){\rule{0.4pt}{0.65pt}}
\put(91.8000,119.8235){\rule{0.4pt}{0.65pt}}
\put(91.8000,122.8824){\rule{0.4pt}{0.65pt}}
\put(91.8000,125.9412){\rule{0.4pt}{0.65pt}}
\put(91.8000,129.0000){\rule{0.4pt}{0.65pt}}
\thinlines
\put(27.0000,25.0000){\vector(1,0){148}}
\put(27.0000,25.0000){\vector(0,1){114}}
\put(179.0000,25.0000){\makebox(0,0)[l]{$m$}}
\put(27.0000,144.0000){\makebox(0,0)[b]{$v$}}
\put(23.0000,19.0000){\makebox(0,0)[tr]{$0$}}
\put(92.0000,16.0000){\makebox(0,0)[t]{$1/2$}}
\put(157.0000,16.0000){\makebox(0,0)[t]{$1$}}
\put(22.0000,125.0000){\makebox(0,0)[r]{$1$}}
\put(92.0000,75.0000){\circle*{3.8}}
\put(86.0000,79.0000){\makebox(0,0)[r]{$1/2$}}
\put(92.0000,50.0000){\circle*{3.8}}
\qbezier[35](94,49)(102,46)(111,44)
\put(113,44){\makebox(0,0)[l]{$1/4$}}
\put(92.0000,62.5000){\vector(0,-1){10.5}}
\put(92.0000,62.5000){\vector(0,1){10.5}}
\put(92.0000,3.0000){\makebox(0,0){\textbf{(a) Technology (multilinear)}}}
\put(246.9697,25.0000){\rule{0.52pt}{1.5152pt}}
\put(248.9394,25.0000){\rule{0.52pt}{3.0303pt}}
\put(250.9091,25.0000){\rule{0.52pt}{4.5455pt}}
\put(252.8788,25.0000){\rule{0.52pt}{6.0606pt}}
\put(254.8485,25.0000){\rule{0.52pt}{7.5758pt}}
\put(256.8182,25.0000){\rule{0.52pt}{9.0909pt}}
\put(258.7879,25.0000){\rule{0.52pt}{10.6061pt}}
\put(260.7576,25.0000){\rule{0.52pt}{12.1212pt}}
\put(262.7273,25.0000){\rule{0.52pt}{13.6364pt}}
\put(264.6970,25.0000){\rule{0.52pt}{15.1515pt}}
\put(266.6667,25.0000){\rule{0.52pt}{16.6667pt}}
\put(268.6364,25.0000){\rule{0.52pt}{18.1818pt}}
\put(270.6061,25.0000){\rule{0.52pt}{19.6970pt}}
\put(272.5758,25.0000){\rule{0.52pt}{21.2121pt}}
\put(274.5455,25.0000){\rule{0.52pt}{22.7273pt}}
\put(276.5152,25.0000){\rule{0.52pt}{24.2424pt}}
\put(278.4848,25.0000){\rule{0.52pt}{25.7576pt}}
\put(280.4545,25.0000){\rule{0.52pt}{27.2727pt}}
\put(282.4242,25.0000){\rule{0.52pt}{28.7879pt}}
\put(284.3939,25.0000){\rule{0.52pt}{30.3030pt}}
\put(286.3636,25.0000){\rule{0.52pt}{31.8182pt}}
\put(288.3333,25.0000){\rule{0.52pt}{33.3333pt}}
\put(290.3030,25.0000){\rule{0.52pt}{34.8485pt}}
\put(292.2727,25.0000){\rule{0.52pt}{36.3636pt}}
\put(294.2424,25.0000){\rule{0.52pt}{37.8788pt}}
\put(296.2121,25.0000){\rule{0.52pt}{39.3939pt}}
\put(298.1818,25.0000){\rule{0.52pt}{40.9091pt}}
\put(300.1515,25.0000){\rule{0.52pt}{42.4242pt}}
\put(302.1212,25.0000){\rule{0.52pt}{43.9394pt}}
\put(304.0909,25.0000){\rule{0.52pt}{45.4545pt}}
\put(306.0606,25.0000){\rule{0.52pt}{46.9697pt}}
\put(308.0303,25.0000){\rule{0.52pt}{48.4848pt}}
\put(310.0000,25.0000){\rule{0.52pt}{50.0000pt}}
\put(311.9697,28.0303){\rule{0.52pt}{48.4848pt}}
\put(313.9394,31.0606){\rule{0.52pt}{46.9697pt}}
\put(315.9091,34.0909){\rule{0.52pt}{45.4545pt}}
\put(317.8788,37.1212){\rule{0.52pt}{43.9394pt}}
\put(319.8485,40.1515){\rule{0.52pt}{42.4242pt}}
\put(321.8182,43.1818){\rule{0.52pt}{40.9091pt}}
\put(323.7879,46.2121){\rule{0.52pt}{39.3939pt}}
\put(325.7576,49.2424){\rule{0.52pt}{37.8788pt}}
\put(327.7273,52.2727){\rule{0.52pt}{36.3636pt}}
\put(329.6970,55.3030){\rule{0.52pt}{34.8485pt}}
\put(331.6667,58.3333){\rule{0.52pt}{33.3333pt}}
\put(333.6364,61.3636){\rule{0.52pt}{31.8182pt}}
\put(335.6061,64.3939){\rule{0.52pt}{30.3030pt}}
\put(337.5758,67.4242){\rule{0.52pt}{28.7879pt}}
\put(339.5455,70.4545){\rule{0.52pt}{27.2727pt}}
\put(341.5152,73.4848){\rule{0.52pt}{25.7576pt}}
\put(343.4848,76.5152){\rule{0.52pt}{24.2424pt}}
\put(345.4545,79.5455){\rule{0.52pt}{22.7273pt}}
\put(347.4242,82.5758){\rule{0.52pt}{21.2121pt}}
\put(349.3939,85.6061){\rule{0.52pt}{19.6970pt}}
\put(351.3636,88.6364){\rule{0.52pt}{18.1818pt}}
\put(353.3333,91.6667){\rule{0.52pt}{16.6667pt}}
\put(355.3030,94.6970){\rule{0.52pt}{15.1515pt}}
\put(357.2727,97.7273){\rule{0.52pt}{13.6364pt}}
\put(359.2424,100.7576){\rule{0.52pt}{12.1212pt}}
\put(361.2121,103.7879){\rule{0.52pt}{10.6061pt}}
\put(363.1818,106.8182){\rule{0.52pt}{9.0909pt}}
\put(365.1515,109.8485){\rule{0.52pt}{7.5758pt}}
\put(367.1212,112.8788){\rule{0.52pt}{6.0606pt}}
\put(369.0909,115.9091){\rule{0.52pt}{4.5455pt}}
\put(371.0606,118.9394){\rule{0.52pt}{3.0303pt}}
\put(373.0303,121.9697){\rule{0.52pt}{1.5152pt}}
\linethickness{0.65pt}
\qbezier[90](245.0000,25.0000)(277.5000,25.0000)(310.0000,25.0000)
\qbezier[180](310.0000,25.0000)(342.5000,75.0000)(375.0000,125.0000)
\qbezier[220](245.0000,25.0000)(310.0000,75.0000)(375.0000,125.0000)
\linethickness{0.45pt}
\put(309.8000,25.0000){\rule{0.4pt}{0.65pt}}
\put(309.8000,28.0588){\rule{0.4pt}{0.65pt}}
\put(309.8000,31.1176){\rule{0.4pt}{0.65pt}}
\put(309.8000,34.1765){\rule{0.4pt}{0.65pt}}
\put(309.8000,37.2353){\rule{0.4pt}{0.65pt}}
\put(309.8000,40.2941){\rule{0.4pt}{0.65pt}}
\put(309.8000,43.3529){\rule{0.4pt}{0.65pt}}
\put(309.8000,46.4118){\rule{0.4pt}{0.65pt}}
\put(309.8000,49.4706){\rule{0.4pt}{0.65pt}}
\put(309.8000,52.5294){\rule{0.4pt}{0.65pt}}
\put(309.8000,55.5882){\rule{0.4pt}{0.65pt}}
\put(309.8000,58.6471){\rule{0.4pt}{0.65pt}}
\put(309.8000,61.7059){\rule{0.4pt}{0.65pt}}
\put(309.8000,64.7647){\rule{0.4pt}{0.65pt}}
\put(309.8000,67.8235){\rule{0.4pt}{0.65pt}}
\put(309.8000,70.8824){\rule{0.4pt}{0.65pt}}
\put(309.8000,73.9412){\rule{0.4pt}{0.65pt}}
\put(309.8000,77.0000){\rule{0.4pt}{0.65pt}}
\put(309.8000,80.0588){\rule{0.4pt}{0.65pt}}
\put(309.8000,83.1176){\rule{0.4pt}{0.65pt}}
\put(309.8000,86.1765){\rule{0.4pt}{0.65pt}}
\put(309.8000,89.2353){\rule{0.4pt}{0.65pt}}
\put(309.8000,92.2941){\rule{0.4pt}{0.65pt}}
\put(309.8000,95.3529){\rule{0.4pt}{0.65pt}}
\put(309.8000,98.4118){\rule{0.4pt}{0.65pt}}
\put(309.8000,101.4706){\rule{0.4pt}{0.65pt}}
\put(309.8000,104.5294){\rule{0.4pt}{0.65pt}}
\put(309.8000,107.5882){\rule{0.4pt}{0.65pt}}
\put(309.8000,110.6471){\rule{0.4pt}{0.65pt}}
\put(309.8000,113.7059){\rule{0.4pt}{0.65pt}}
\put(309.8000,116.7647){\rule{0.4pt}{0.65pt}}
\put(309.8000,119.8235){\rule{0.4pt}{0.65pt}}
\put(309.8000,122.8824){\rule{0.4pt}{0.65pt}}
\put(309.8000,125.9412){\rule{0.4pt}{0.65pt}}
\put(309.8000,129.0000){\rule{0.4pt}{0.65pt}}
\thinlines
\put(245.0000,25.0000){\vector(1,0){148}}
\put(245.0000,25.0000){\vector(0,1){114}}
\put(397.0000,25.0000){\makebox(0,0)[l]{$m$}}
\put(245.0000,144.0000){\makebox(0,0)[b]{$v$}}
\put(241.0000,19.0000){\makebox(0,0)[tr]{$0$}}
\put(310.0000,16.0000){\makebox(0,0)[t]{$1/2$}}
\put(375.0000,16.0000){\makebox(0,0)[t]{$1$}}
\put(240.0000,125.0000){\makebox(0,0)[r]{$1$}}
\put(310.0000,75.0000){\circle*{3.8}}
\put(304.0000,79.0000){\makebox(0,0)[r]{$1/2$}}
\put(310.0000,3.0000){\makebox(0,0){\textbf{(b) Disclosure (linear)}}}
\end{picture}}
\caption{Information technology and disclosure in the preceding binary-evidence economy. In (a), $m=(p+q)/2$ and $v=pq$; dark shading is the projected attainable image and light shading the additional convexified region. In (b), fix $p=q=1/2$ and vary disclosure: $m=\mathbb E[(d_1+d_2)/2]$ and $v=\mathbb E[d_1d_2]$. Its triangular image, attainable by constant-in-$y$ randomized disclosure, coincides with the convexified image in (a). In both panels JBIC requires $m\leq1/2$ (necessary, not sufficient); the marked optima satisfy both individual constraints in their respective problems (including the convexified relaxation). The technology-design primal and dual values are $1/4$ and $1/2$; the disclosure primal and dual values are both $1/2$.}
\label{fig:production_disclosure_geometry}
\end{figure}
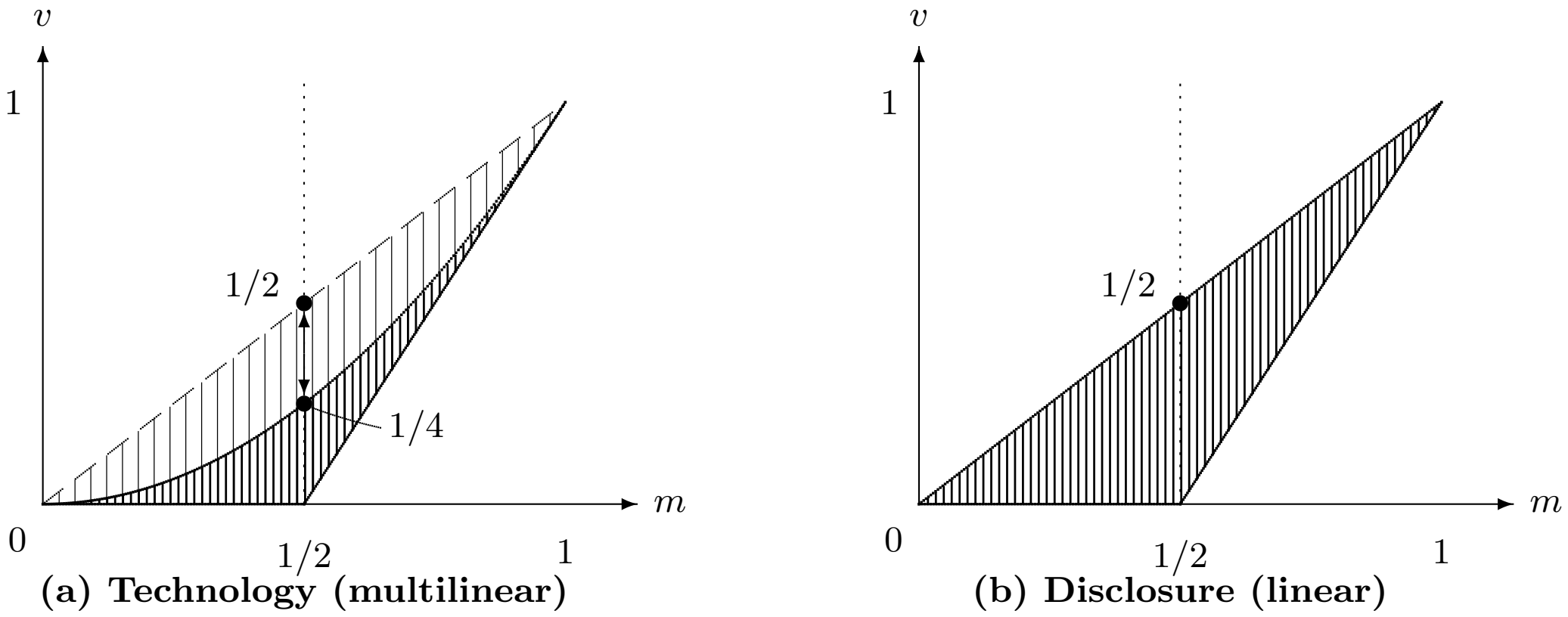

For $\mathcal Y$, suppress its argument in $H_z$. The support condition~\eqref{eq:GM_s5_evidence_score_support} has the following implications. If $H_z(\cdot;\lambda^*)$ has a unique
maximizer $d^*(z)$ for every $z$, then
$\mathcal D^*(\cdot\mid z)=\delta_{d^*(z)}$.
For each $(\widehat\tau,\px{}(\cdot))$, injectivity of
$y\mapsto d^*(\widehat\tau,\px{}(\cdot),y)$ implies full
revelation; constancy implies uninformative disclosure; and a
nonconstant, noninjective map yields partial pooling. In particular,
\begin{equation}\label{eq:GM_s6_endpoint_scores}
\begin{aligned}
&\text{If }Y\subseteq D,\ H_z(y;\lambda^*)>H_z(d;\lambda^*)
\quad(\forall z,\ d\in D\setminus\{y\})
&&\text{then } \mathcal D^*(\cdot\mid z)=\delta_y\quad(\forall z);\\
&\text{If }\bar d\in D,\ H_z(\bar d;\lambda^*)>H_z(d;\lambda^*)
\quad(\forall z,\ d\in D\setminus\{\bar d\})
&&\text{then } \mathcal D^*(\cdot\mid z)=\delta_{\bar d}\quad(\forall z).
\end{aligned}
\end{equation}
If $\mathcal D^*(\{d\}\mid z)>0$ and
$\mathcal D^*(\{d'\}\mid z)>0$ for $d\ne d'$, then
$H_z(d;\lambda^*)=H_z(d';\lambda^*)$. Such randomization must also satisfy the joint incentive constraints.

\paragraph{Joint optimality of technology and disclosure.}
Conditional on the allocation and reward rules and the implementing strategy, joint information design gives
\begin{equation}\label{eq:GM_joint_information_nested_dual}
\max_{\substack{\mathcal Y\in Y^{\otimes},\,\mathcal D\\\Delta(\mathcal Y,\mathcal D)\ge0}}\Pi_P(\mathcal Y,\mathcal D)
=\max_{\mathcal Y}\min_{\lambda\ge0}\sum_z\max_{d\in D}H_z(d;\mathcal Y,\lambda),
\end{equation}
where the outer maximum on the right ranges over technologies admitting a JBIC disclosure rule. Under the finite-domain and compact-capacity conditions of Theorem~\ref{thm:GM_optimal_information_production} and nonemptiness of the joint information-design set, the closed JBIC design set is compact and both maxima are attained. Without these attainment conditions, the outer maxima are replaced by suprema.

Interchanging the outer optimization and multiplier minimization gives only an upper bound in general. Separate conditional optimality of $\mathcal Y$ and $\mathcal D$ does not imply joint optimality. By weak duality, $(\mathcal Y^*,\mathcal D^*)$ is jointly optimal if there exists $\lambda^*\ge0$ such that
$\Delta(\mathcal Y^*,\mathcal D^*)\ge0$, $\lambda^*\cdot\Delta(\mathcal Y^*,\mathcal D^*)=0$, and \((\mathcal Y^*,\mathcal D^*)\in \arg\max_{\mathcal Y\in Y^{\otimes},\,\mathcal D} L(\mathcal Y,\mathcal D;\lambda^*).\)

Optimal use of evidence therefore determines the institutional value of a technology through~\eqref{eq:GM_joint_information_nested_dual}. Pooling can reduce deviation gains at the expense of statistical discrimination.

In relation to joint screening and persuasion \citep{BergemannHeumannMorrisJPE2026,BergemannHeumannMorris2026} and moral-hazard rating design \citep{SaeediShourideh2026}, the distinctive object in this characterization is the shadow value of evidence for joint reporting and private-choice constraints. The relevant distinction between records is not merely how they separate states or types, but how they change the profitability of the deviations the mechanism must deter. In contrast to independent information technologies, disclosure permits a convex set of attainable payoff and incentive-gap vectors, conditional on the information technology and the other institutional rules. This difference explains why a common vector of incentive multipliers characterizes optimal disclosure but need not support an optimal independent information technology.

\subsection{Institutional Substitution and Incentive Separation}

The choice of institutional instruments depends on the economic functions they perform and the extent to which these functions can be replicated by other available instruments. A related insight arises in exchange design, where trading protocols that are redundant under joint market clearing can acquire independent economic value under independent clearing \citep{RostekYoon2021}. Payoff replication and purification identify when contractual rewards can substitute for selective disclosure without sacrificing implementability or economic performance. Both substitutions below require the resulting reward rule to belong to the allowed reward class, as is automatic when rewards range over $\mathbb R^n$.

\begin{proposition}[\textbf{Full-record disclosure under payoff replication}]
\label{prop:GM_full_disclosure_replication}
Let $\mathcal Y\in Y^{\otimes}$ and
$D=Y$ with $|Y|<\infty$.
Assume either
\begin{enumerate}[label=\textup{(\roman*)}]
\item the joint payoff image in~\eqref{eq:GM_joint_payoff_image} is convex in $\prod_{(\theta,\tau,x)\in\Theta\times T\times X}\mathbb R^{n+1}$, and the pointwise payoff-replicating transfers admit a measurable selection $t'(\widehat\tau,\px{}(\cdot),y)$ (in particular, if $|T|,|A^S|<\infty$); or
\item for all $i\in N$, $u_i(x,\theta,t_i)=v_i(x,\theta)+t_i$
and $u_P(x,\theta,t)=v_P(x,\theta)-\sum_i t_i$,
with finite conditional expectations.
\end{enumerate}
For every $(\px{},\mathcal D,t)$, there exists $(\px{},\mathcal D^F,t')$ preserving $\Pi_i(\widehat\tau,x(\cdot);\tau_i)$ for every $i\in N$, $\tau_i\in T_i$, and reporting--private-choice strategy profile $(\widehat\tau,x(\cdot))$, as well as the principal's expected payoff under each profile. Under the stated reward-class restriction, \(\Pi_P^*(\mathcal D^F;\mathcal Y)=\Pi_P^{**}(\mathcal Y).\) If these conditions hold for every $\mathcal Y\in Y^{\otimes}$, then
$\Pi_P^{***}=\sup_{\mathcal Y\in Y^{\otimes}}\Pi_P^*(\mathcal D^F;\mathcal Y)$.
\end{proposition}

Convexity of the joint payoff image permits a common payoff-replicating reward for all true types and actual actions at each record; quasilinearity achieves this by averaging transfers. Full-record disclosure can thus attain any attainable joint optimum under the stated conditions. The result distinguishes institutional instruments from their economic functions: under payoff replication, rewards can perform the incentive function of selective disclosure while the full record is revealed.

\begin{proposition}[\textbf{Purification with atomless evidence}]
\label{prop:GM_disclosure_purification}
For $\mathcal Y\in Y^{\otimes}$, suppose:
\begin{enumerate}[label=\textup{(\roman*)}]
\item $|\Theta|,|T|,|X|,|A^S|<\infty$ and $D=Y$ is standard
Borel;
\item $\mathcal Y(\cdot\mid\theta,\tau,\widehat\tau,\px{}(\cdot),x)$ is atomless for all $(\theta,\tau,\widehat\tau,\px{}(\cdot),x)\in\Theta\times T\times T\times A^S\times X$;
\item For each $\mathcal D$ under consideration, $\exists D_0\subseteq D,\ |D_0|<\infty:$ $\mathcal D(D_0\mid\widehat\tau,\px{}(\cdot),y)=1$ for all $(\widehat\tau,\px{}(\cdot),y)\in T\times A^S\times Y$.
\end{enumerate}
For every $(\px{},\mathcal D,t)$ under consideration, there exists $(\px{},\mathcal D^F,t')$ preserving the conditional reward distribution for every $(\theta,\tau,\widehat\tau,\px{}(\cdot),x)$, and hence JBIC and the principal's payoff. The substitution is subject to the stated reward-class restriction.
\end{proposition}

Payoff replication and purification identify two distinct foundations for contractual substitution: flexibility in attainable payoffs and atomlessness of produced evidence. The purification argument uses a classical mathematical result to establish a distinct institutional substitution: conditional reward distributions can be preserved simultaneously across the relevant truthful and deviating paths, although their joint law with raw evidence need not be preserved. Under its hypotheses, full-record disclosure yields at least the supremum over the finite-support disclosure class; equality with $\Pi_P^{**}(\mathcal Y)$ requires that this class exhaust or approximate the unrestricted optimal value. Selective disclosure need not be an indispensable incentive instrument when contractual rewards can reproduce its economic effects.

\paragraph{Information--incentive separation.}
Fix $(\px{},\mathcal Y,t)$. If, for all $\mathcal D,\mathcal D'$ with the domains
in~\eqref{eq:GM_direct_rules} and all
$(i,\theta,\tau,\widehat\tau,\px{}(\cdot),x,y)$,
\begin{equation}\label{eq:GM_s4_incentive_separation_test}
\begin{aligned}
\int_D u_i(x,\theta,t_i(\widehat\tau,\px{}(\cdot),d))
\,\mathcal D(dd\mid\widehat\tau,\px{}(\cdot),y) =\int_D u_i(x,\theta,t_i(\widehat\tau,\px{}(\cdot),d))
\,\mathcal D'(dd\mid\widehat\tau,\px{}(\cdot),y),
\end{aligned}
\end{equation}
then integration over the unchanged signal, private-choice, and evidence kernels establishes invariance of subjective interim payoffs and JBNE inequalities across all such disclosure kernels for every reporting--choice profile.

By~\eqref{eq:GM_s5_affine_objective_gaps}, payoff invariance implies incentive-gap invariance; for fixed rules and $x(\cdot)$,
if $\Delta(\mathcal Y,\mathcal D)=\Delta(\mathcal Y,\mathcal D')$, then $\Delta(\mathcal Y,\mathcal D)\ge0$ if and only if $\Delta(\mathcal Y,\mathcal D')\ge0$.
Neither converse holds in general: common additive shifts preserve gaps, while changes in gaps may preserve $\Delta\ge0$. If the latter equivalence holds for every $\px{}$ and every $x(\cdot)$ satisfying the truthful-path allocation identity, then, for $(\mathcal Y,t)$, $(\px{},t)\in\mathfrak C(\mathcal D;\mathcal Y)$ if and only if $(\px{},t)\in\mathfrak C(\mathcal D';\mathcal Y)$.

Because incentives depend on relative payoffs, changes in information may leave incentive gaps or implementable allocation rules invariant even when individual payoffs change. Even incentive-gap invariance does not imply invariance of optimal design rules or optimization separability: disclosure may still affect the principal's objective and interact with other institutional instruments.

The following examples distinguish the failure of contractual substitution from the choice of an optimal disclosure regime under restricted rewards.

\begin{example}[An atomic-score economy]\label{ex:GM_atomic_score_economy}
Consider
\(
n=1,\ |\Theta|=|T|=|S|=1,\ X=A=Y=D=\{0,1\},\ y=x,
\)
with $\mathcal D:Y\to\Delta(D)$ and deterministic
$t:D\to\mathbb R$. For
$0<c<\tfrac12$ and $v>\sqrt{c/(1-c)}$, set
\(
 u_i(x,t)=\frac{(\max\{t,0\})^4}{1+(\max\{t,0\})^4}-cx,\ u_P(x,t)=vx-t^2.
\)
The optimized principal values under uninformative, full-record,
and unrestricted disclosure satisfy
\begin{equation}\label{eq:GM_s4_atomic_policy_values}
\begin{aligned}
\sup_{\mathcal D\text{ uninformative}}
\Pi_P^*(\mathcal D;\mathcal Y)&=0,\\
\Pi_P^*(\mathcal D^F;\mathcal Y)&=v-\sqrt{\frac{c}{1-c}},\\
\Pi_P^{**}(\mathcal Y)&=v-2c.
\end{aligned}
\end{equation}
In particular,
\(
0<v-\sqrt{\frac{c}{1-c}}<v-2c,\ 0<c<\frac12.
\)

The strict comparison in~\eqref{eq:GM_s4_atomic_policy_values} identifies a contractual rather than a purely informational value of selective disclosure. Although full disclosure perfectly identifies the action, selective disclosure convexifies the nonlinear utility--cost relation through reward lotteries, reducing the cost of implementation.
Suppression, by contrast, eliminates the action-dependent reward law.
The gain thus arises from the interaction of atomic evidence, nonlinear payoffs, and restricted reward randomization;
it need not persist if an independent randomization device is available under full disclosure.
This single-type example isolates the hidden-action channel rather than requiring screening or partial verification for the strict gain.

\end{example}

\begin{example}[Three disclosure regimes in a scoring institution]
\label{ex:GM_scoring_three_disclosure_regimes}
Consider
\(
n=1,\ |T|=1,\ a\in[0,\bar a],\ y=a,\ Y=[0,\bar a],\ D=Y\sqcup\{\varnothing\},
\)
with
\(
 u_i(a,t)=-\tfrac12(\bar a-a)^2+t,\ u_P(a,t)=va-t,\ v\ge0.
\)
For
\(
B>0,\ \nu>0,\ \bar a\ge B\nu,\ \nu\bar a\le d_0\le1,
\)
restrict disclosure and rewards to
\begin{equation}\label{eq:GM_s5_scoring_family}
\begin{aligned}
&\mathcal D^\omega(\{y\}\mid y)=\omega,\ \mathcal D^\omega(\{\varnothing\}\mid y)=1-\omega,\ \omega\in[0,1],\\
&t(y)=B(d_0-\nu y),\ t(\varnothing)=Bd_0.
\end{aligned}
\end{equation}
Then
\begin{equation}\label{eq:GM_s5_scoring_optimal_action_and_value}
a^*(\omega)=\bar a-B\nu\omega,\ \Pi_P(\omega)=v\bar a-Bd_0+B\nu(\bar a-v)\omega-B^2\nu^2\omega^2,
\end{equation}
and the unique optimum in this scoring family is
\begin{equation}\label{eq:GM_s5_scoring_three_regimes}
\omega^*=
\begin{cases}
0,&\bar a\le v,\\[2pt]
(\bar a-v)/(2B\nu),&v<\bar a<v+2B\nu,\\[2pt]
1,&\bar a\ge v+2B\nu.
\end{cases}
\end{equation}

Within the specified scoring family, the marginal effect of disclosure has the decomposition \(\Pi_P'(\omega)=B\nu a^*(\omega)-B\nu\bigl(v-B\nu\omega\bigr).\) The first term is the direct reduction in expected rewards holding the action fixed;
the second is the payoff effect of the induced reduction in the private action.
Both the direct reduction in rewards and the net marginal effect decrease with disclosure.
Suppression is optimal if $\Pi_P'(0)\leq0$, full revelation if $\Pi_P'(1)\geq0$, and partial revelation if $\Pi_P'(\omega^*)=0$ for $\omega^*\in(0,1)$.
Thus even with quasilinear payoffs, disclosure can have independent value when the reward schedule is fixed:
the transfer adjustment in the payoff-replication result is not available within this family.
The three regimes characterize the optimum within~\eqref{eq:GM_s5_scoring_family}, not the unrestricted joint design problem.
\end{example}

Related work establishes how information provision shapes contractual incentives \citep{Higashi2024,SaeediShourideh2026}; our payoff-replication and purification results identify conditions under which alternative reward rules preserve implementation and payoffs under full-record disclosure. Nonlinear payoffs with atomic evidence and restrictions on rewards illustrate why selective disclosure can have independent value when alternative institutional instruments cannot replicate its economic functions.

\section{Economic Applications}

The following applications illustrate how the joint design of information and incentives shapes behavioral control in AI oversight, economic valuation in fund ratings, and resource allocation in procurement.

\subsection{Scalable AI Oversight with Endogenous Evidence}
\label{sec:R9_oversight}

Scalable oversight delegates supervision to agents whose diagnostic capabilities need not be accompanied by incentives to report truthfully. Let $N=\{1,2\}$, where agent 1 is a less capable supervisor with partially verifiable information about agent 2's private bias, and agent 2 is an actor whose action is not directly contractible. The principal designs evidence-based rewards to induce the desired action while securing credible supervision despite potentially conflicting incentives.

The payoff-relevant state $\theta$ is drawn from a
distribution supported on $[1/4,3/4]$, with $\E[\theta]=1/2$.
Agent $2$ observes $\theta$ in its private signal and privately chooses
the economically relevant coordinate $a\in[0,1]$ of $x_2$.
Its privately known preference bias takes one of two values
\(
0\leq\underline\eta_2<\overline\eta_2\leq\tfrac14,
\qquad \overline\eta_2-\underline\eta_2<\tfrac14.
\)
The weak supervisor has preference bias $w\in\mathbb R$,
known to the principal. The action-related
components of the payoffs are
\begin{equation}\label{eq:R9_oversight_payoffs}
\begin{aligned}
u_2(x,\theta,t_2)&=-(a-\theta-\eta_2)^2+t_2,\\
u_1(x,\theta,t_1)&=-(a-\theta-w)^2+t_1,\\
u_P(x,\theta,t)&=-(a-\theta)^2-t_1-t_2.
\end{aligned}
\end{equation}
The principal's first-best \emph{behavioral} target is $\mathring a(\theta)=\theta$, whereas the supervisor and actor prefer $\operatorname{proj}_{[0,1]}(\theta+w)$ and $\theta+\eta_2$, respectively. Subsequent policy optimization is conditional on implementing $a=\mathring a(\theta)$. Other
coordinates of $x$ are fixed and satisfy the joint allocation
restriction $A\subseteq X$; the actor's true capacity $\X_2(\tau_2)$
contains $[0,1]$. The supervisor's private belief component identifies the actor's bias;
the actor knows its own preference component.\footnote{The supervisor's
private allocation coordinate has singleton capacity; all other fixed
components of $\tau_i$ retain their meanings in Section~2.}

The supervisor has a genuine one-sided certificate. Its two types,
corresponding to the actor's low and high bias, have report sets
\begin{equation}\label{eq:R9_oversight_verification}
\T_1(\tau_1^{H})=\{\tau_1^{H},\tau_1^{L}\},\qquad
\T_1(\tau_1^{L})=\{\tau_1^{L}\}.
\end{equation}
 A monitor that has
verified severe bias may suppress the certificate, but a monitor that
has found only low bias cannot manufacture the high-bias certificate.
The principal commits to a \emph{monitor-only institution}: the actor's report affects neither its pre-choice information nor its conditional action payoff, and only the supervisor's certified report determines the evidence-based reward menu.

The privately observed signal of agent $2$ includes $\theta$ and the
supervisor's announced category, via the existing physical kernel
$\Sg$. Thus the actor knows the offered reward menu when it chooses
$a$; the supervisor does not learn $\theta$. Under truthful reporting, the deterministic allocation rule $\px{}(\tau)$ recommends $\mathring a(\theta)=\theta$ in the relevant allocation coordinate. The recommended truthful strategy executes that recommendation. After every supervisor report permitted by verification, including one inconsistent with its true bias, the actor maximizes its conditional expected payoff over $a\in[0,1]$. This maintained best-response requirement is stronger than JBNE alone (Definition~\ref{def:GM_JBNE}); it and the monitor-only institution restrict the general direct-mechanism class.

The designer chooses an information-production experiment from the
actor's true $\Y_2$ capacity. In the following tractable class, the
raw binary record $y\in\{0,1\}$ has distribution
\begin{equation}\label{eq:R9_oversight_production}
\Y(\{1\}\mid\theta,\tau,\widehat\tau,\px{}(\widehat\tau),x)
=\frac{1-\mu}{2}+\mu a, 0<\mu\leq1.
\end{equation}
The complete experiment, including its law after false reports and action deviations, belongs to the actor's true capacity $\Y_2$. The supervisor's realized-information coordinate is degenerate, so $\mathcal Y=\prod_{i\in N}(\mathcal Y)_i$.

The principal may choose any disclosure kernel $\D$ from this raw
binary record to a contractible record $d$. The settlement-record
space $D$ contains distinct labels for raw outcomes $0,1$ and
for a nondisclosure record $\emptyset$, so full-record and erasure
policies are both available. The actor's terminal
reward satisfies $0\leq t_2\leq B$, $B>0$, and the supervisor receives
only a report- and record-independent audit-service fee. Such a fee may
be included in $t_1$ without affecting reporting incentives. These
restrictions express finite reward authority and a non-commissioned
supervisor.

\paragraph{Evidence-based implementation bound.}

Fix the supervisor's reported category and the recommended allocation function.
For arbitrary $\D$, write $t_2(y)$ for the actor's conditional expected terminal transfer given raw evidence $y$:
\begin{equation}\label{eq:R9_oversight_raw_reward}
 t_2(y):=\int_D t_2(\widehat\tau,\px{}(\widehat\tau),d)
 \D(dd\mid\widehat\tau,\px{}(\widehat\tau),y), y\in\{0,1\}.
\end{equation}
The reward bound implies $t_2(y)\in[0,B]$. Conditional on action $a$, the
expected reward is
\begin{equation}\label{eq:R9_oversight_expected_reward}
\E[t_2\mid a,\widehat\tau]
=t_2(0)+\left(\frac{1-\mu}{2}+\mu a\right)
\bigl[t_2(1)-t_2(0)\bigr].
\end{equation}
Strict concavity of the actor's conditional payoff in $a$ gives the unique best response, including boundary choices:
\begin{equation}\label{eq:R9_oversight_actor_BR}
 a^*(\theta,\eta_2,\widehat\tau)
=\operatorname{proj}_{[0,1]}
 \left(\theta+\eta_2+\frac\mu2[t_2(1)-t_2(0)]\right).
\end{equation}

\begin{proposition}[\textbf{Evidence-based implementation frontier}]
\label{prop:R9_oversight_bound}
Within the monitor-only institution, suppose $a=\theta$ for all $\theta\in[1/4,3/4]$ and $\eta_2\in\{\underline\eta_2,\overline\eta_2\}$. For arbitrary $\mathcal D$ and $0\leq t_2\leq B$:
\par\noindent\textbf{(i) Evidence capacity.} A necessary condition is
\begin{equation}\label{eq:R9_oversight_global_bound}
\mu B\geq2\overline\eta_2.
\end{equation}
\par\noindent\textbf{(ii) Truthful certification.} If \eqref{eq:R9_oversight_global_bound} holds, full-record disclosure
and report-indexed binary bonuses can make the actor's unique
private-action best response equal to the recommended $a=\theta$
following \emph{both truthful supervisor reports}. Under this
construction the supervisor's joint reporting--action incentives are
satisfied if and only if
\begin{equation}\label{eq:R9_oversight_monitor_IC}
w\leq\frac{\overline\eta_2-\underline\eta_2}{2}.
\end{equation}
\par\noindent\textbf{(iii) Implementation.} With the supervisor receiving only the fixed audit-service fee, \eqref{eq:R9_oversight_global_bound}
and \eqref{eq:R9_oversight_monitor_IC} are necessary and sufficient
for first-best implementation by \emph{some} disclosure-and-bonus
mechanism. The necessity of \eqref{eq:R9_oversight_monitor_IC}
uses only the two-point bias set and first-best implementation
of both truthful categories, not the specific bonus formula.
\end{proposition}

The two inequalities separate behavioral control from credible supervision. Evidence precision and reward authority jointly limit the marginal incentive to correct the actor's bias; certification restricts permissible diagnoses. Even perfect raw evidence cannot ensure truthful certification when the supervisor prefers the action induced by a false diagnosis.

\paragraph{General rewards and certification.}

The preceding restriction on $w$ is specific to the fixed-fee institution. To distinguish the information constraint from the supervisor's
incentives, now allow arbitrary nonnegative $t_1(\widehat\tau,
\px{}(\widehat\tau),d)$, in addition to the fixed audit-service fee. The actor's
record-based reward remains arbitrary in $[0,B]$; both reward menus may
depend on the report and on any disclosure record. We retain the
monitor-only restriction on the actor's own report.

\begin{proposition}[\textbf{General reward menus: a sharp information bound and a certification rent}]
\label{prop:R10_oversight_general_menus}
Consider the environment \eqref{eq:R9_oversight_payoffs}--
\eqref{eq:R9_oversight_production}, with arbitrary disclosure and
record-contingent rewards $0\leq t_2\leq B$ and $t_1\geq0$ (net of
the fixed audit-service fee).
\par\noindent\textbf{(i) Implementation frontier.} The behavioral first best $a=\theta$
is implementable for both biases, by some such mechanism, if and only if
\begin{equation}\label{eq:R10_oversight_general_frontier}
\mu B\geq 2\overline\eta_2.
\end{equation}
No restriction on $w$ is required when the supervisor's nonnegative
bonus is unbounded above.
\par\noindent\textbf{(ii) Certification rent.} Among all such first-best mechanisms, the
smallest expected supplemental payment to the supervisor conditional
on the high certificate is
\begin{equation}\label{eq:R10_oversight_certification_rent}
\max\!\left\{0,
(\overline\eta_2-\underline\eta_2)
(2w-\overline\eta_2+\underline\eta_2)\right\}.
\end{equation}
A constant payment after a high certificate attains this minimum;
conditioning the supervisor's payment on the produced record cannot
lower it. Under equal type probabilities, the minimum ex ante
supplemental supervisor payment is one-half of
\eqref{eq:R10_oversight_certification_rent}.

\noindent\textbf{(iii) Allocation loss.} If $\mu B<2\overline\eta_2$, every record-based reward
mechanism in this institution induces $a-\theta\geq\overline\eta_2-\mu B/2$ for a high-bias actor in equilibrium; its conditional
squared allocation loss is therefore at least
\begin{equation}\label{eq:R10_oversight_strict_loss}
\left(\overline\eta_2-\frac{\mu B}{2}\right)^2>0.
\end{equation}
These conclusions hold for any disclosure alphabet and reward menu,
not only the erasure-and-bonus family.
\end{proposition}

The sharp bound \eqref{eq:R10_oversight_general_frontier} distinguishes an informational limit on behavioral control from a contractual limit on truthful supervision. Below that bound, no disclosure rule or supervisor bonus can eliminate the allocation loss in \eqref{eq:R10_oversight_strict_loss}. Above it (including equality), the rent in \eqref{eq:R10_oversight_certification_rent} prices the supervisor's incentive to induce a different action by suppressing its diagnosis. Its independence from evidence precision is a consequence of the common first-best target, the pinned action response to misreporting, and nonnegative supervisor rewards, not a general irrelevance of information for screening rents.

\begin{corollary}[\textbf{When one-sided verification changes implementation}]
\label{cor:R10_oversight_verification}
With only a fixed supervisor fee, first-best implementation requires
\eqref{eq:R10_oversight_general_frontier}. Conditional on that bound, under~\eqref{eq:R9_oversight_verification}, first-best implementation is possible if and only if $w\leq(\overline\eta_2-\underline\eta_2)/2$; under $\mathcal T_1(\tau_1^H)=\mathcal T_1(\tau_1^L)=\{\tau_1^H,\tau_1^L\}$, it is possible if and only if
\(
-\frac{\overline\eta_2-\underline\eta_2}{2}
\leq w\leq
\frac{\overline\eta_2-\underline\eta_2}{2}.
\)
Consequently, for sufficiently negative supervisor bias, the
one-sided certificate strictly expands the set of first-best
implementing institutions even with arbitrarily informative evidence.
\end{corollary}

Credible supervision requires both effective evidence about the actor's behavior and truthful diagnosis of the actor's bias. One-sided verification supports the latter by restricting strategic reports, without changing the precision of action evidence. In particular, it protects the institution against sufficiently negative supervisor bias by ruling out an unsupported high-bias claim. Flexible report rewards can instead compensate the supervisor for truthful certification, but do not relax the actor's evidence bound.

\paragraph{Optimal evidence technology and disclosure.}

To study information use as well as production, consider the
\emph{erasure family}: the disclosure kernel reports the binary $y$
with probability $\omega\in(0,1]$ and otherwise records no outcome.
Only a disclosed $y=0$ triggers the bonus in
\eqref{eq:R9_oversight_binary_bonus}, adjusted to
\begin{equation}\label{eq:R9_oversight_erasure_bonus}
t_2(\widehat\tau,\px{}(\widehat\tau),d)=
\begin{cases}
 2\widehat\eta_2/(\mu\omega),&d=0,\\
 0,&d\ne0.
\end{cases}
\end{equation}
The bonus is bounded precisely when
\(\mu\omega B\geq2\overline\eta_2.\)
Every report--action incentive comparison in the proof of Corollary~\ref{cor:R10_oversight_verification} survives,
since the \emph{conditional expected} reward difference between raw
records remains $-2\widehat\eta_2/\mu$. An erasure policy only changes
which raw records generate the publicly available bonus, not the
actor's information at its earlier decision stage.

The supervisor receives the report-independent operating payment $t_1=\kappa\mu^2/2+\lambda\omega^2/2$, with $\kappa,\lambda>0$. For a given policy $(\mu,\omega)$, it is fixed before reports and actions and does not affect IC. Suppose the two actor biases are equiprobable and independent of $\theta$. On the first-best path, the expected bonus is
\begin{equation}\label{eq:R9_oversight_expected_bonus}
\E[t_2\mid\eta_2, a=\theta]
=\omega\,\frac{2\eta_2}{\mu\omega}
  \left(\frac{1+\mu}{2}-\mu\E[\theta]\right)
=\frac{\eta_2}{\mu}.
\end{equation}
Adjusting the announced reward can offset changes in disclosure, but expected bonuses remain costly.

\begin{proposition}[\textbf{Optimal evidence precision and disclosure under first-best implementation}]
\label{prop:R9_oversight_joint}
Suppose \eqref{eq:R9_oversight_monitor_IC} holds,
$0<2\overline\eta_2/B<1$, and the institution is restricted to
the erasure-and-bonus family \eqref{eq:R9_oversight_erasure_bonus}.
Conditional on implementing $a=\theta$ for both actor biases,
the principal chooses $(\mu,\omega)$ to solve
\begin{equation}\label{eq:R9_oversight_J}
\min_{\substack{0<\mu,\omega\leq1\\
\mu\omega B\geq2\overline\eta_2}}
\left\{
\frac\kappa2\mu^2+\frac\lambda2\omega^2
+\frac{\underline\eta_2+\overline\eta_2}{2\mu}
\right\}.
\end{equation}
At every optimum, $\mu^*\omega^*B=2\overline\eta_2$, and
\begin{equation}\label{eq:R9_oversight_J_reduced}
\mu^*=\operatorname*{arg\,min}_{\mu\in[2\overline\eta_2/B,1]}
\left\{\frac\kappa2\mu^2+\frac{2\lambda\overline\eta_2^2}{B^2\mu^2}+\frac{\underline\eta_2+\overline\eta_2}{2\mu}\right\}.
\end{equation}
The minimizer is unique.
If interior, $\mu^*$ solves
\begin{equation}\label{eq:R9_oversight_FOC}
\kappa\mu^4
-\frac{\underline\eta_2+\overline\eta_2}{2}\,\mu
-\frac{4\lambda\overline\eta_2^2}{B^2}=0.
\end{equation}
At an interior solution, $\partial\mu^*/\partial\lambda>0$ and $\partial\omega^*/\partial\lambda<0$, while the first-best allocation remains $a=\theta$.
\end{proposition}

The operating-cost problem above assumes a fixed supervisor fee. Under
the general menus of Proposition~\ref{prop:R10_oversight_general_menus},
the cheapest first-best supervisor bonus adds \(\frac12\max\!\left\{0, (\overline\eta_2-\underline\eta_2) (2w-\overline\eta_2+\underline\eta_2)\right\}\) to \eqref{eq:R9_oversight_J} when the two types are equiprobable.
This term is independent of $(\mu,\omega)$, so the conditional optimal
precision and disclosure formulas remain unchanged. Here better evidence cannot substitute for the
supervisor's truthful-certification incentive.

\begin{example}[A binding evidence-capacity constraint]
\label{ex:R9_oversight_numeric}
Set $\underline\eta_2=1/10$, $\overline\eta_2=1/5$, $B=1$,
$w=-1/5$, $\kappa=1$, and $\lambda=1/10$. The supervisor satisfies the one-sided IC $w=-1/5\leq1/20$, but violates the unrestricted-reporting lower bound $w\geq-1/20$. The unique conditional optimum of
\eqref{eq:R9_oversight_J} is characterized by $\mu^*\in[2/5,1]$ and
\(
500(\mu^*)^4-75\mu^*-8=0,\qquad
\omega^*=2/(5\mu^*).
\)
The high- and low-bias bonuses when a poor raw record is disclosed
are $1$ and $1/2$, respectively. The principal's total conditional
operating-plus-expected-bonus cost is $(\mu^*)^2/2+3/(20\mu^*)+1/(125(\mu^*)^2)$.
At any state in the support, truthful reporting induces $a=\theta$;
if the high supervisor withholds its certificate, the actor instead
chooses $a=\theta+1/10$. For comparison, with $w=1/5$, first-best
implementation fails under the fixed-supervisor-fee institution.
Under Proposition~\ref{prop:R10_oversight_general_menus}, a constant
high-certificate bonus of $3/100$ restores it, increasing ex ante
cost by only $3/200$ without changing $(\mu^*,\omega^*)$.
\end{example}

Along the binding implementation frontier, precision and disclosure frequency substitute for one another in generating the required action incentive, but differ in their effects on implementation costs: higher precision lowers the minimum expected actor payment, whereas changing disclosure frequency leaves it unchanged after bonus adjustment. A higher release cost therefore shifts the interior optimum toward more precise evidence and less frequent disclosure, changing the optimal information and reward rules while preserving the implemented allocation. The substitutability of precision and disclosure frequency depends on the institutional organization of evidence utilization and rewards. Neither instrument substitutes for truthful certification when the supervisor requires a separate bonus. The necessity of the certification threshold and rent relies on the maintained off-path best-response requirement, not on JBNE alone.

Weak-to-strong supervision and scalable reward modeling motivate the institution \citep{ChristianoShlegerisAmodei2018,LeikeEtAl2018,BurnsEtAl2024}. These studies concern eliciting capable model behavior; the present application isolates an economic incentive problem rather than a learning algorithm or a guarantee of AI safety. The closest theoretical comparison is Example V of \citet{BergemannKohMorris2026}, which studies a privately informed, biased monitor selecting control instruments for a stronger actor, including rewards contingent on the actual action. Here actual actions cannot directly enter rewards. The additional evidence channel and bounded actor rewards yield a sharp implementation frontier, while one-sided certification and nonnegative supervisor payments determine the cost of credible diagnosis. The joint choice of evidence precision and release frequency also connects the application to moral hazard and endogenous monitoring \citep{Holmstrom1979,GeorgiadisSzentes2020,LiYang2020}. The distinctive economic question is how the cost of implementing a fixed behavioral target depends on both the information channel and the incentives of the informed supervisor, rather than the optimal monitoring experiment for a single hidden-action agent alone.

\subsection{Fund Performance Ratings and Optimal Information Design}
\label{sec:R9_fund}
\label{subsec:R11_fund_value}

The informativeness of fund ratings depends on managers' research capabilities and their incentives to exercise them. A fund manager privately knows its capacity to produce informative
performance evidence and chooses diligence that cannot be contracted upon.
A rating institution chooses evidence accuracy and public disclosure, with ratings
determining investors' Bayesian valuations. Its design problem thus connects the epistemic value of information in market valuation with the incentives required to produce it.\footnote{Bayesian valuation enters through the
specified terminal settlement rule; the application does not model a
subsequent trading stage.}

Consider one strategically active manager, indexed by $1$, and,
if operating costs are paid to an auditor, a nonstrategic payment
recipient indexed by $2$. The state $\theta\in\{0,1\}$ represents
future portfolio productivity, with $\Prob_0(\theta=1)=1/2$. The manager's two types $\tau_1^H,\tau_1^L\in T_1$ differ in information-production capacity $\Y_1$ and effort costs $0<k_H<k_L$. $\mathbb P_0(\theta=1\mid\tau_1)=1/2$ and $\mathbb P_0(\tau_1)>0$ for $\tau_1\in\{\tau_1^H,\tau_1^L\}$. The high type can generate a positive-precision audit experiment that the low type cannot; both can generate an uninformative record. No additional interim private learning is required. Both types can privately choose $a\in\{0,1\}$, with the corresponding effort cost entering $u_1$.

The one-sided capacity certificate restricts reports through $\mathcal T_1$:
\begin{equation}\label{eq:R9_fund_verification}
\T_1(\tau_1^H)=\{\tau_1^H,\tau_1^L\},\qquad
\T_1(\tau_1^L)=\{\tau_1^L\}.
\end{equation}
The high-capacity manager may conceal credible proof of its superior
research infrastructure; a low-capacity manager cannot fabricate it.
The certificate concerns the true information-production capacity $\mathcal Y_1$, not the precision of an isolated record or the manager's actual diligence. Thus truthful
certification still leaves a genuine hidden-action problem.

Following a report, $\px{}(\widehat\tau)$ recommends the constant action
$\mathring a=1$ to high-certification managers and $\mathring a=0$ to low-certification
managers. The actual action is not observed by the rating institution.
The produced binary performance record $y\in\{0,1\}$ has the following
conditional law under a high-capacity true type \emph{reporting high}:
\begin{equation}\label{eq:R9_fund_information_H}
\begin{aligned}
\Prob(y=1\mid\theta=1,\tau_1^H,\widehat\tau_1=\tau_1^H,a=1)
  &=\frac{1+\mu}{2},\\
\Prob(y=1\mid\theta=0,\tau_1^H,\widehat\tau_1=\tau_1^H,a=1)
  &=\frac{1-\mu}{2},\\
\Prob(y=1\mid\theta,\tau_1^H,\widehat\tau_1=\tau_1^H,a=0)
  &=q,
\end{aligned}
\quad 0<q<\frac12, 0<\mu\leq1.
\end{equation}
A high manager's diligence makes the rating record informative about
true future productivity; shirking yields a low-quality,
state-independent performance statistic. Under a \emph{low} report,
and for the low true type under every report it can substantiate,
the institution selects an uninformative experiment, \(\Prob(y=1\mid\theta,\widehat\tau_1=\tau_1^L,a,\tau_1) =q, \tau_1\in\{\tau_1^H,\tau_1^L\},\ a\in\{0,1\}.\) If upward reporting were permitted, the low type reporting high would still generate
$\Prob(y=1\mid\tau_1^L,\widehat\tau_1=\tau_1^H,a,\theta)=q$.
The baseline report domain is unchanged. The selected experiments, including all allowed report--action deviations, belong to the true capacity $\Y_1$; the high capacity contains both experiments. Neither the mechanism nor the
investors observe $\tau_1$ except through substantiated reports.
The auxiliary auditor's produced-information coordinate is
degenerate, preserving conditional independence.

The designer chooses $\mathcal D$ with $\mathcal D(\{y\}\mid\widehat\tau,\px{}(\widehat\tau),y)=\omega$ and $\mathcal D(\{\emptyset\}\mid\widehat\tau,\px{}(\widehat\tau),y)=1-\omega$
for $y\in\{0,1\}$ and $\omega\in[0,1]$. This is a
selective-use policy over an already produced record, not a change
in the physical evidence experiment $\Y$.

\paragraph{Bayesian pricing and incentives.}

Under the candidate truthful and obedient equilibrium
\begin{equation}\label{eq:R9_fund_target}
\tau_1^H\longmapsto a=1,\qquad
\tau_1^L\longmapsto a=0,
\end{equation}
investors observe the certified report $\widehat\tau_1$ and disclosure $d$, and competitively value latent productivity at $\E[\theta\mid\widehat\tau_1,d]$. Rather than treating a top rating as an exogenously valued prize, the institution determines the manager's terminal signed transfer from this endogenous posterior valuation and the given report-contingent fee scales:
\begin{equation}\label{eq:R9_fund_transfer}
t_1(\widehat\tau_1,\px{}(\widehat\tau),d)
=B_{\widehat\tau_1}\E[\theta\mid\widehat\tau_1,d],
\qquad B_{\tau_1^H}=B_H>B_L=B_{\tau_1^L}>0.
\end{equation}
The transfer rule is committed before reports, with pricing beliefs correct on the proposed equilibrium path.
The manager's utility is \(u_1(x,\theta,t_1)=t_1-k_H a\quad\text{for}\ \tau_1^H, \qquad u_1(x,\theta,t_1)=t_1-k_L a\quad\text{for}\ \tau_1^L.\)

For $0<\mu\leq1$, each published binary outcome has positive conditional probability whenever $\omega>0$, and the withheld record has positive probability whenever $\omega<1$. Bayes' rule determines prices on these supports; the formulas below extend the committed price schedule to records of zero probability at the endpoints.
For high-certification managers who exert diligence,
\begin{equation}\label{eq:R9_fund_Bayes_H}
\E[\theta\mid\widehat\tau_1=\tau_1^H,d]
=\begin{cases}
(1+\mu)/2,&d=1,\\
(1-\mu)/2,&d=0,\\
1/2,&d=\emptyset.
\end{cases}
\end{equation}
For low-certification managers who shirk, evidence is independent of
$\theta$, so
\begin{equation}\label{eq:R9_fund_Bayes_L}
\E[\theta\mid\widehat\tau_1=\tau_1^L,d]=\frac12,
\qquad \forall d\in\operatorname{supp}\mathbb P(\cdot\mid\widehat\tau_1=\tau_1^L).
\end{equation}
Under a joint report--action deviation, the law of $d$ is determined by the true capacity, while the committed pricing rule \eqref{eq:R9_fund_transfer} remains fixed.

\begin{proposition}[\textbf{Bayesian rating, hidden diligence, and certification}]
\label{prop:R9_fund_IC}
In the class \eqref{eq:R9_fund_information_H}--\eqref{eq:R9_fund_transfer},
assume all types share the stated prior $1/2$ over $\theta$.
\par\noindent\textbf{(i) Hidden-diligence and certification incentives.} The profile \eqref{eq:R9_fund_target}, with truthful reporting and
the posterior prices \eqref{eq:R9_fund_Bayes_H}--\eqref{eq:R9_fund_Bayes_L},
is a JBNE if and only if
\begin{equation}\label{eq:R9_fund_IC}
B_H\mu\omega\left(\frac12-q\right)\geq k_H,
\qquad
\frac{B_H-B_L}{2}\geq k_H.
\end{equation}
The first inequality is the high manager's hidden-action obedience;
the second is its truthful-certification constraint. The low
manager's truthful report and shirking are optimal because its
upward report is excluded by \eqref{eq:R9_fund_verification}
and its evidence is uninformative.

\noindent\textbf{(ii) Value of one-sided verification.} Suppose $B_H\mu\omega(1/2-q)=k_H$, $(B_H-B_L)/2>k_H$, and $k_L>k_H$. If upward certification were allowed but the market
retained the prices appropriate to a truthful high report, a low
manager would profit by falsely claiming high capacity and
shirking. Thus the one-sided report restriction strictly changes the
implementable set at the binding incentive design.
\end{proposition}

Ratings serve both valuation and incentive functions, while certification establishes which research capabilities managers can credibly claim. Bayesian pricing preserves the diligent manager's expected gross compensation, while more informative published records reduce the expected compensation from shirking. By contrast, the certification constraint compares the expected returns to two fee scales and is independent of precision and publication probability. The counterfactual low-type deviation shows why a correct Bayesian price schedule cannot by itself substitute for verification of capacity.

\paragraph{Optimal rating information.}

Normalize $B_H=1$, take $0<B_L<1$, and suppose the capacity types are equiprobable. The principal's payoff is
\begin{equation}\label{eq:R11_fund_principal_payoff}
u_P(x,\theta,t)=-(\theta-t_1)^2-t_1-t_2.
\end{equation}
The quadratic loss measures prediction accuracy. On the high-certificate path, $t_1$ is the Bayesian forecast of $\theta$; the low-certificate transfer is constant across information policies. The nonstrategic auditor receives the report-independent operating payment $t_2=\kappa\mu^2/2+\lambda\omega^2/2$, with $\kappa,\lambda>0$, for evidence production and public release.

Conditional on high-type diligence, Bayes' rule gives
\begin{equation}\label{eq:R11_fund_MSE}
\E[(\theta-t_1)^2\mid\tau_1^H,a=1]
=\frac14-\frac{\mu^2\omega}{4}.
\end{equation}
Indeed, the posterior mean is $1/2$ on nondisclosure and
$(1\pm\mu)/2$ on the two published outcomes. Thus the ex ante
reduction in principal prediction loss, relative to an economy in
which both types shirk and all records are uninformative, is
$\mu^2\omega/8$. Since the equilibrium mean manager transfer remains
unchanged, the net improvement in the principal's value is
\begin{equation}\label{eq:R11_fund_net_value}
\frac{\mu^2\omega}{8}
-\frac\kappa2\mu^2-\frac\lambda2\omega^2,
\qquad
\mu\omega\geq\frac{k_H}{1/2-q}.
\end{equation}
The final inequality is the unchanged hidden-diligence IC with
$B_H=1$; one-sided certification and the truthful-report IC still
apply. Unlike a conditional implementation-cost comparison,
\eqref{eq:R11_fund_net_value} gives information production and
public disclosure an explicit benefit as well as an expense.

\begin{proposition}[\textbf{Principal-optimal precise auditing with partial public ratings}]
\label{prop:R11_fund_value}
Suppose $B_H=1$, $0<B_L<1$, and both capacity types have prior
probability $1/2$. The principal has payoff
\eqref{eq:R11_fund_principal_payoff}; operating costs and the
Bayesian pricing rule remain as specified above. Assume
\begin{equation}\label{eq:R11_fund_value_conditions}
\begin{aligned}
&0<\frac{k_H}{1/2-q}<1,\qquad
\frac{1-B_L}{2}\geq k_H,\qquad
\frac18<\lambda<\frac{1/2-q}{8k_H},\\
&0<\kappa<\min\!\left\{
\frac{k_H}{4(1/2-q)},\frac1{64\lambda}\right\}.
\end{aligned}
\end{equation}
\par\noindent\textbf{(i) Optimal precision and disclosure.} Within the specified erasure-disclosure and Bayesian-pricing
institution, the unique optimal information policy among those
implementing high-type diligence is
\(\mu^*=1, \omega^*=\frac1{8\lambda}\in(0,1).\)
Moreover, $\mu^*\omega^*(1/2-q)>k_H$.
\par\noindent\textbf{(ii) Strict value of information production.} Relative to the optimal policy in
which both manager types shirk and no information is produced, the
principal's net gain is
\begin{equation}\label{eq:R11_fund_value_gain}
\frac1{128\lambda}-\frac\kappa2>0.
\end{equation}
Thus diligent information production is also strictly preferred to
no information production within the stated two-target institution.
\par\noindent\textbf{(iii) Strict value of selective publication.} For the same diligence target, mandatory full publication
$\omega=1$ yields a strictly lower maximal principal payoff.
The result concerns the given pricing, operating-cost, and
rating-disclosure institution, not all mechanisms in the general framework or all
Bayesian rating systems.
\end{proposition}

\begin{example}[Rational fund pricing, partial ratings, and positive information value]
\label{ex:R11_fund_value_numeric}
Take $q=1/4$, $B_H=1$, $B_L=1/2$, $k_H=1/10$,
$k_L=4/5$, $\kappa=1/20$, and $\lambda=3/20$.
The high manager's hidden-action IC requires
$\mu\omega\geq2/5$ and its certification IC holds strictly.
The principal-optimal information rule is \(\mu^*=1, \omega^*=\frac56, \qquad \frac{(\mu^*)^2\omega^*}{8} -\frac\kappa2(\mu^*)^2-\frac\lambda2(\omega^*)^2 =\frac{13}{480}.\) Full publication yields at most $1/40$ and no information production
yields zero, under the same institutional pricing and cost rules.
For the high certificate the posterior price is $1$ after a disclosed
$y=1$, $0$ after a disclosed $y=0$, and $1/2$ when withheld.
High-type diligence is strictly optimal: its utility is $2/5$,
whereas shirking under the high report yields
$1/2-(5/6)(1/4)=7/24$.
A low-capacity manager obtains $1/4$ after the truthful low
certificate, but would obtain $7/24>1/4$ by falsely claiming high
and shirking if counterfeit certification were possible. Hence
one-sided verification still makes a strict difference at the
\emph{principal-optimal} interior-disclosure policy, even though the
hidden-action IC is not binding there.
\end{example}

The optimal rating institution produces maximally precise evidence ($\mu^*=1$) but uses it selectively in public valuation. Under the Bayesian-pricing restriction \eqref{eq:R9_fund_transfer}, the interior publication choice balances prediction gains against release costs even when diligence IC is slack; its value advantage over mandatory full publication is $\lambda(1-1/(8\lambda))^2/2>0$. The example also shows that verification of research capacity can remain essential at the optimal publication policy even with slack diligence IC. Within the parameter region of Proposition~\ref{prop:R11_fund_value}, higher publication costs reduce both optimal publication frequency and the net value of information, while internal precision remains maximal and diligence incentives remain satisfied. With unrestricted payoff-replicating transfers and no disclosure cost, selective disclosure need not outperform full disclosure, as Proposition~\ref{prop:GM_full_disclosure_replication} makes clear.\footnote{The squared-error valuation criterion and the pricing
restriction are features of this rating institution, not universal
assumptions about investors or all scoring contracts.}

The analysis concerns the joint design of rating evidence and its public
use under private research capacity and diligence, rather than dynamic
reputation. Investor responses to star ratings and sustainability scores
provide related evidence and models
\citep{HuangLiWeng2020,GantchevGiannettiLi2024}. Related moral-hazard rating design \citep{SaeediShourideh2026} studies how ratings provide incentives for quality provision and how strategic manipulation affects optimal disclosure. The model distinguishes the capacity to produce informative evidence from the diligence required to use that capacity. Under the specified Bayesian-pricing and cost structure, precise internal information and selective public disclosure can be jointly optimal even when the hidden-action constraint is slack.

\subsection{Optimal Procurement with Hidden Effort and Endogenous Evidence}
\label{sec:R16_procurement}

The economic cost of procurement includes both production costs and the cost of ensuring satisfactory performance. A buyer selects among suppliers with different production costs,
privately chosen quality efforts, and capacities to generate
verifiable performance evidence. Qualification restricts substantiable
claims, while post-action inspection and contingent rewards determine the cost
of implementing quality. The optimal supplier-selection rule consequently depends
on incentive-adjusted procurement costs, not physical production costs
alone. This combines classical procurement contracting under private
information and hidden effort \citep{LaffontTirole1986,LaffontTirole1987}
with endogenous evidence.\footnote{Related procurement studies examine
auctions and audits \citep{ChenSeshadriZemel2008}, certification and quality
appraisal \citep{HwangRadhakrishnanSu2006}, and combinations of
certification, audits, and contingent payments \citep{ChenLee2017}.
Unlike ex ante cost inspection \citep{AhmadzadehWaizmann2026}, the
experiment here is chosen before effort and generates noisy evidence
after the hidden action. \citet{ChenLee2017} already distinguish the screening and enforcement roles of certification and contractual instruments. The question here is how heterogeneous evidence-production capacities affect the cost of joint implementation and hence supplier selection.}

\paragraph{Suppliers, qualification, and hidden-action incentives.}
Let $N=\{1,2,3\}$. Agents 1 and 2 are potential suppliers of one indivisible public contract, while agent 3 provides a contracted inspection service. The state and all private-signal spaces are singletons, as are the type and private-choice spaces of agent 3 and the type space of agent 1. Let $X_1=X_2=\{0,1\}$, $X_3=\{0\}$ and
\(A=\{(0,0,0),(1,0,0),(0,1,0)\}\subseteq X_1\times X_2\times X_3.\)
A recommended coordinate $\px{}_i=1$ awards the project to supplier $i$ and requires satisfactory quality effort; $(0,0,0)$ is the no-award alternative. Actual effort $x_i\in\{0,1\}$ remains the supplier's private choice, and shirking does not change the assigned award. A nonselected supplier receives no reward and bears no cost. For a supplier assigned the contract, preferences are quasilinear: \(u_i(x,\theta,t_i)=t_i-k_i x_i\quad(i=1,2), \qquad u_P(x,\theta,t)=v(x_1+x_2)-\sum_{i=1}^{3}t_i,\) where $0<k_1<k_2$, and $v>0$ is the value of satisfactory completion. Supplier 2 privately knows whether it is a certified, record-producing type $\tau_2^H$ or an uncertified type $\tau_2^L$. Their true allocation capacities are
\(\mathcal X_1=\{0,1\},\quad
 \mathcal X_2(\tau_2^H)=\{0,1\},\quad
 \mathcal X_2(\tau_2^L)=\{0\}.\)
The types also differ in $\mathcal Y_2$: type $H$ can support the informative inspection experiments below, whereas type $L$ cannot generate an informative pass record from an unperformed task. The remaining type components may be identical across types or take singleton values. Independently authenticated qualification documents can be withheld but not fabricated:
\begin{equation}\label{eq:R16_procurement_reports}
 \mathcal T_2(\tau_2^H)=\{\tau_2^H,\tau_2^L\},\qquad
 \mathcal T_2(\tau_2^L)=\{\tau_2^L\}.
\end{equation}
This is a report restriction, not an assumption that the designer sees true capacity or actual quality effort.

The allocation rule $\px{}$ selects either supplier or no award by comparing the incentive-adjusted procurement values derived below. If $\widehat\tau_2=\tau_2^L$, then $\px{}_2(\widehat\tau)=0$. The private-signal kernel $\mathcal S$ is degenerate. All rewards are settled after the actual action, information production, and disclosure, never as a direct function of hidden $x_i$.

\paragraph{Performance information and rewards.}
When supplier $i\in\{1,2\}$ is selected, its binary evidence $y_i\in\{0,1\}$ has the physical law
\begin{equation}\label{eq:R16_procurement_evidence}
 \begin{aligned}
 (\mathcal Y)_i(y_i=1\mid\tau_i,x_i=1,\px{}_i=1)&=\frac{1+\mu_i}{2},\\
 (\mathcal Y)_i(y_i=1\mid\tau_i,x_i=0,\px{}_i=1)&=\frac{1-\mu_i}{2},\qquad
 0\le\mu_i\le\overline\mu_i\le1.
 \end{aligned}
\end{equation}
The effort law applies only to types capable of $x_i=1$. Supplier 1 has a known bound $\overline\mu_1$, and the $H$ type of supplier 2 has bound $\overline\mu_2$; their full experiments in \eqref{eq:R16_procurement_evidence} belong to the corresponding true-type $\mathcal Y_i$ capacities. For the $L$ type of supplier 2, even under the counterfactual $H$ report the complete conditional experiment instead has
\begin{equation}\label{eq:R16_procurement_unqualified}
 \mathcal Y(y_2=1\mid\tau_2^L,\widehat\tau_2=\tau_2^H,
                 x_2=0,\px{}_2=1)=\frac12.
\end{equation}
This law belongs to the true low-type capacity $\mathcal Y_2$. Evidence of nonselected suppliers and of the inspector is degenerate. The complete $\mathcal Y$ is the product of these conditional marginal experiments, as required by Sections~2--3. The displayed conditional laws suppress only the singleton arguments and do not imply that true types or actions are observed by the buyer.

For $\px{}_i=1$, the disclosure kernel satisfies
\[
\begin{aligned}
\mathcal D(\{i\}\mid\widehat\tau,\px{}(\widehat\tau),y)&=\omega_i y_i,\\
\mathcal D(\{\emptyset\}\mid\widehat\tau,\px{}(\widehat\tau),y)&=1-\omega_i y_i,
\end{aligned}
\qquad\omega_i\in[0,1].
\]
For $\px{}=(0,0,0)$, $\mathcal D(\{\emptyset\}\mid\widehat\tau,\px{}(\widehat\tau),y)=1$. In particular, $\mathcal D$ depends on $(\widehat\tau,\px{}(\widehat\tau),y)$, not on the unobserved $x$ or true type $\tau$. The winner is paid only after its released success record: $t_i(\widehat\tau,\px{}(\widehat\tau),d=i)\in[0,B]$, with $B>0$, and otherwise receives zero. The loser always receives zero. This nonnegative reward ceiling represents limited-liability procurement bonuses, an explicit contractual restriction beyond the unrestricted signed-transfer range $\mathbb R^n$.

Agent 3 provides the selected inspection and public-record service under an exogenously posted, record-independent service tariff
\begin{equation}\label{eq:R16_procurement_fee}
 t_3=\frac{c_i}{2}\mu_i^2+\frac h2\omega_i^2
 \quad\text{when supplier }i\text{ is selected},\qquad
 c_i,h>0.
\end{equation}
The buyer commits to the tariff, which is fixed by the report and recommended allocation function within each mechanism; $t_3=0$ when no award is made. The inspector's type, report, and private action are singletons. The $\omega_i$ term prices the public-release service, rather than an inherent welfare loss from more informative disclosure. When $h=0$, full-record replication as in Proposition~\ref{prop:GM_full_disclosure_replication} requires that the corresponding reward adjustment be available.

\paragraph{Incentive-adjusted procurement and qualification.}
For $(\widehat\tau,\px{}(\widehat\tau))$ with $\px{}_i=1$, define
\(t_i'(y_i):=\int_D t_i(\widehat\tau,\px{}(\widehat\tau),d)\mathcal D(dd\mid\widehat\tau,\px{}(\widehat\tau),y)\), \( y_i\in\{0,1\}.\) The next proposition allows arbitrary stochastic disclosure and nonnegative bounded evidence-contingent rewards, without imposing the posted-success specification.

\begin{proposition}[\textbf{Evidence-based procurement costs and the role of qualification}]
\label{prop:R16_procurement_cost}
Given an award to supplier $i$ with $k_i>0$ and $\mu_i\in(0,1]$ in \eqref{eq:R16_procurement_evidence}, the following hold. \par\noindent\textbf{(i) Implementability and minimum expected payment.} Among all record-contingent rewards in $[0,B]$ and all disclosure kernels, implementing $x_i=1$ requires
\begin{equation}\label{eq:R16_procurement_general_bound}
 \mu_i B\ge k_i,
 \qquad
 \mathbb E[t_i\mid x_i=1,\px{}_i=1]
 \ge\frac{k_i(1+\mu_i)}{2\mu_i}.
\end{equation}
Both bounds are attainable by revealing the original record and paying $k_i/\mu_i$ on success and zero on failure. In the posted-success institution they are attained with
\begin{equation}\label{eq:R16_procurement_bonus_IC}
 \mu_i\omega_i\,t_i(d=i)=k_i,
 \qquad t_i(d=i)\le B.
\end{equation}
\par\noindent\textbf{(ii) Qualification.} Under \eqref{eq:R16_procurement_reports}, an allocation rule with $\px{}_2(\widehat\tau)=0$ whenever $\widehat\tau_2=\tau_2^L$ is implementable in truthful and obedient JBNE if \eqref{eq:R16_procurement_bonus_IC} holds whenever $\px{}_i(\widehat\tau)=1$. If $\tau_2^H\in\mathcal T_2(\tau_2^L)$ and $\Pi_2(\tau,x(\cdot);\tau_2^L)=0$, any nonnegative record-contingent reward implementing $x_2=1$ for $\tau_2^H$ gives $\tau_2^L$ a profitable deviation. More precisely, for the true-type laws \eqref{eq:R16_procurement_evidence}--\eqref{eq:R16_procurement_unqualified},
\(\mathbb E[t_2\mid\tau_2^L,\widehat\tau_2=\tau_2^H,x_2=0]
 \ge\frac{k_2}{2\mu_2}>0.\)
This sharp bound holds for arbitrary disclosure kernels and is attained by the minimum-cost full-record reward whenever $\mu_2 B\ge k_2$.
\end{proposition}

\paragraph{Qualification, limited liability, and contractual collateral.}
The preceding exclusion result concerns nonnegative settlements. Signed transfers $t_i\in\mathbb R$ can substitute for a certification restriction, but this substitution requires collateral. To distinguish a supplier's financial capacity from its physical qualification, let $\ell\ge0$ be the largest payment that the buyer can collect from a selected supplier after an adverse record; thus settlements lie in $[-\ell,B]$. This contractual bound is distinct from the physical capacity $\mathcal X_i(\tau_i)$. A selected supplier must satisfy $\mathbb E_i[u_i(x,\theta,t_i)\mid\tau_i,\px{}_i=1]\geq0$. The following statement considers the same raw binary experiment but allows arbitrary disclosure and record-dependent signed transfers.

\begin{proposition}[\textbf{Qualification, liquidity, and implementability}]
\label{prop:R17_procurement_collateral}
Given an award to an effort-capable supplier $i$ with $\mu_i>0$ and $k_i>0$, the following hold.
\par\noindent\textbf{(i) Implementation with qualification.} Under \eqref{eq:R16_procurement_reports}, $x_i=1$ is implementable with settlements in $[-\ell,B]$ subject to interim IR if and only if
\begin{equation}\label{eq:R17_collateral_feasibility}
 B\ge\frac{k_i(1+\mu_i)}{2\mu_i},
 \qquad B+\ell\ge\frac{k_i}{\mu_i}.
\end{equation}
Over all disclosure rules and such settlements, the minimum expected supplier payment is
\begin{equation}\label{eq:R17_collateral_minpayment}
 \max\left\{k_i,\frac{k_i(1+\mu_i)}{2\mu_i}-\ell\right\}.
\end{equation}
\par\noindent\textbf{(ii) Implementation without qualification.} For supplier 2, suppose $\tau_2^H\in\mathcal T_2(\tau_2^L)$, retain \eqref{eq:R16_procurement_unqualified}, and set $t_2=0$ after $\widehat\tau_2=\tau_2^L$. The rule $\px{}_2(\widehat\tau)=1$ for $\widehat\tau_2=\tau_2^H$ and $\px{}_2(\widehat\tau)=0$ for $\widehat\tau_2=\tau_2^L$ is implementable in truthful and obedient JBNE subject to interim IR with record-contingent settlements in $[-\ell,B]$ if and only if
\begin{equation}\label{eq:R17_uncertified_collateral}
 B\ge\frac{k_2}{\mu_2},\qquad
 \ell\ge\frac{k_2}{\mu_2}.
\end{equation}
Consequently, certification can implement the desired separation without supplier collateral, whereas certification-free implementation requires a sufficiently large downside payment.
\end{proposition}

In particular, conditional on feasibility in \eqref{eq:R17_collateral_feasibility}, even small allowed negative settlements reduce the information rent of an effort-capable, certified supplier with $\mu_i<1$: the full limited-liability payment in \eqref{eq:R16_procurement_general_bound} falls to $k_i$ once $\ell\ge k_i(1-\mu_i)/(2\mu_i)$. By contrast, removing the qualification restriction requires the larger collateral threshold $k_i/\mu_i$. The two thresholds price different incentive problems. A failure charge can reduce the rent of a qualified supplier without deterring an incapable supplier from claiming the same contract. Under nonnegative settlements, the effort incentive itself creates a positive payoff from such a false claim, at least $k_2/(2\mu_2)$. Qualification removes this joint deviation, whereas collateral must make it unprofitable. The substitutability of hard evidence and financial guarantees is therefore conditional on both bounds of the settlement interval.

\paragraph{Joint inspection, disclosure, and supplier selection.}
To make the public-release decision nontrivial, now impose the posted-success institution and the inspection-service fee \eqref{eq:R16_procurement_fee}. The buyer compares the supplier-specific minimized expected settlements, including the posted service fee, conditional on the certificate report, with the option of no award. The objective and mechanism domains of the joint-design problem remain unchanged.

\begin{proposition}[\textbf{Joint information design and a procurement-ranking reversal}]
\label{prop:R16_procurement_optimum}
Suppose $0<k_i<B$, $c_i,h>0$, and $\overline\mu_i\in[k_i/B,1]$ for a selected qualified supplier $i$.
\par\noindent\textbf{(i) Optimal inspection and disclosure.} The cost-minimizing implementation of $x_i=1$ within the posted-success institution is unique and satisfies
\begin{equation}\label{eq:R16_procurement_optimal_rules}
 \begin{gathered}
 t_i^*(d=i)=B, \omega_i^*=\frac{k_i}{B\mu_i^*},\\
 \mu_i^*=\operatorname*{arg\,min}_{\mu_i\in[k_i/B,\overline\mu_i]}
 \left\{\frac{k_i(1+\mu_i)}{2\mu_i}
       +\frac{c_i}{2}\mu_i^2
       +\frac{h k_i^2}{2B^2\mu_i^2}\right\}.
 \end{gathered}
\end{equation}
The objective is strictly convex. If $\mu_i^*\in(k_i/B,\overline\mu_i)$, then
\begin{equation}\label{eq:R16_procurement_FOC}
 c_i(\mu_i^*)^4-\frac{k_i}{2}\mu_i^*-\frac{h k_i^2}{B^2}=0.
\end{equation}
\par\noindent\textbf{(ii) Incentive-adjusted supplier selection.} Conditional on $\widehat\tau_2=\tau_2^H$, $\px{}_2(\widehat\tau)=1$ is strictly optimal if and only if the minimized expression in \eqref{eq:R16_procurement_optimal_rules} for $i=2$ is strictly below both that for $i=1$ and $v$. Conditional on $\widehat\tau_2=\tau_2^L$, $\px{}(\widehat\tau)=(1,0,0)$ or $(0,0,0)$ is optimal according as the minimized expression for $i=1$ is below or above $v$, with both optimal at equality. There exist parameters with $k_1<k_2$ for which $\px{}_2(\widehat\tau)=1$ is strictly optimal because its true information-production capacity allows a sufficiently informative inspection experiment.
\end{proposition}

\begin{corollary}[\textbf{Information capacity and disclosure substitution}]
\label{cor:R17_procurement_comparative_statics}
Within the posted-success institution of Proposition~\ref{prop:R16_procurement_optimum}:
\par\noindent\textbf{(i) Value of inspection capacity.} The minimized cost of implementing a given supplier's effort is weakly decreasing in $\overline\mu_i$, and strictly decreasing while this bound remains below the unconstrained optimum.
\par\noindent\textbf{(ii) Precision--disclosure substitution.} At an interior optimal precision,
\[
\frac{\partial\mu_i^*}{\partial h}>0,\quad
\frac{\partial\omega_i^*}{\partial h}<0,\quad
\frac{\partial\mu_i^*}{\partial c_i}<0,\quad
\frac{\partial\omega_i^*}{\partial c_i}>0.
\]
Along either adjustment,
\begin{equation}\label{eq:R17_procurement_disclosure_power}
 \mu_i^*\omega_i^*=\frac{k_i}{B}.
\end{equation}
\par\noindent\textbf{(iii) Costless disclosure.} Allowing $h=0$, $\omega_i=1$ with the corresponding adjusted success reward can implement the same minimum cost as selective release; the optimal $\omega_i$ need not be unique.
\end{corollary}

Greater inspection capacity is strictly valuable when the capacity constraint prevents the buyer from attaining the cost-minimizing precision. At an interior optimum, higher release costs favor more precise inspection and less frequent disclosure, whereas higher inspection costs favor the opposite adjustment. Both responses preserve the incentive strength required to induce effort.

\begin{example}[A higher-cost winner with lower incentive-adjusted cost]
\label{ex:R16_procurement_example}
Take $k_1=11/50<k_2=7/25$, $B=1$, $c_1=c_2=h=1/25$, and $\overline\mu_1=2/5<\overline\mu_2=19/20$. The unique within-supplier optima satisfy $\mu_i^*=\overline\mu_i$, $i=1,2$:
\begin{equation}\label{eq:R16_procurement_example_numeric}
 \begin{array}{c|ccccc}
 &k_i&\mu_i^*&\omega_i^*&\mathbb E[t_i\mid x_i=1]&\mathbb E[t_i+t_3\mid x_i=1]\\ \hline
 i=1&11/50&2/5&11/20&77/200&1577/4000\\
 i=2&7/25&19/20&28/95&273/950&443533/1444000
 \end{array}
\end{equation}
The minimum expected supplier payment is $k_i+k_i(1-\mu_i)/(2\mu_i)$, comprising effort cost and the rent induced by noisy evidence and nonnegative settlements. The derivatives of the strictly convex reduced objectives at the
respective capacity bounds are
\(
 -\frac{k_1}{2(2/5)^2}+c_1(2/5)
 -\frac{h k_1^2}{B^2(2/5)^3}=-2807/4000<0,
\)
\(
 -\frac{k_2}{2(19/20)^2}+c_2(19/20)
 -\frac{h k_2^2}{B^2(19/20)^3}=-414223/3429500<0.
\)
Strict convexity therefore verifies that both capacity bounds
are optimal. For $i=1,2$, $\mu_i\omega_i^*B=k_i$. At $v=3/5$,
\(
 k_1=11/50<7/25=k_2,
 \qquad
 443533/1444000<1577/4000<3/5=v.
\)
Thus, following a certified $H$ report, supplier 2 strictly minimizes
incentive-adjusted procurement cost and procurement dominates no award. Upon report $L$, supplier 1 is selected and exerts the recommended effort; type $H$ does not gain by withholding its qualification, and type $L$ cannot claim it. If type $L$ could falsely report $H$, its uninformative raw-record law would nevertheless yield a positive expected success bonus. Supplier 2's more precise evidence reduces the informational rent required to induce effort under nonnegative settlements, allowing its total implementation cost to fall below that of the physically lower-cost supplier.
\end{example}

\paragraph{The economic role of qualification.}
For the certified second supplier in Example~\ref{ex:R16_procurement_example}, $\mu_2=19/20$ and $k_2=7/25$. Its minimum expected nonnegative success payment is $273/950$, leaving rent $7/950$. Collateral $\ell=7/950$ eliminates this rent, reducing expected compensation to $k_2=7/25$. Without qualification, screening while implementing high effort requires $\ell\ge k_2/\mu_2=28/95$. The much higher latter threshold reflects the need to deter an incapable supplier's false claim, not merely to reduce enforcement rents. Qualification can therefore economize on the collateral required for truthful supplier selection. With $\ell=0$, such separation is impossible regardless of disclosure; sufficient escrow and signed transfers can restore it subject to the bounds in \eqref{eq:R17_uncertified_collateral}.

\paragraph{Full disclosure and the procurement ranking.}
In the numerical economy above, set the public-release fee to zero ($h=0$), reveal the full raw record ($\omega_i=1$), and choose the minimum success reward $t_i(d=i)=k_i/\mu_i$. The respective minimized incentive-adjusted procurement costs are $1941/5000$ for supplier 1 and $116059/380000$ for supplier 2; the optimal precisions remain $\mu_i^*=\overline\mu_i$, $i=1,2$. Thus the strict ranking reversal persists under costless full disclosure: heterogeneous information-production capacities alter incentive-adjusted procurement costs and hence the optimal supplier-selection rule, independently of selective disclosure.

In procurement, \citet{LaffontTirole1986} study hidden information and effort, and \citet{KrahmerStrausz2011} incorporate endogenous information acquisition. Here, heterogeneous evidence-production capacities affect the cost of implementing supplier performance and hence supplier selection, while qualification evidence and collateral can serve as substitutes under the stated conditions. The buyer trades off physical effort costs, incentive rents, and the costs of producing and releasing evidence. A supplier's capacity to generate verifiable evidence is therefore an economically relevant attribute alongside its productive efficiency. In contrast to the informational hold-up studied by \citet{AchimLefez2026}, where buyer verification precedes the purchase decision, the buyer here commits to evidence-contingent settlements before hidden effort. The value of precision thus depends on the contractual institution, not solely on statistical informativeness. Performance bonding also affects selection and enforcement in practice \citep{GiuffridaRovigatti2022}; the collateral thresholds above concern a stylized bilateral settlement instrument, not the pricing or screening behavior of a third-party surety.

\paragraph{Economic synthesis.}
Together, the applications reveal three sources of the institutional value of information: expanding implementation opportunities, reducing implementation costs, and improving the choice among implementable allocation rules. The extent to which information production, disclosure, verification, and rewards can substitute for one another depends on their economic functions and the underlying incentive constraints.

\section{Conclusion}

The economic value of information depends not only on what can be learned but also on what can be implemented. When economic behavior generates information, its epistemic and incentive roles become interdependent, linking the design of information to the organization of economic activity.

Joint mechanism and information design reveals how this interdependence shapes implementation possibilities, institutional costs, and optimal allocation rules. The Revelation Principle and the characterization of JBIC establish a common foundation for screening and privately implemented choices, while the verification-adjusted virtual-surplus representation reveals an additional channel through which information systems affect screening rents. We establish existence of joint optimal design and characterize continuity of its optimal values. Posterior consistency, technological attainability, and incentive compatibility impose distinct restrictions on institutional possibilities. Our replication-based ordering identifies the institutional value of information technologies through the implementation opportunities they support across truthful and deviating paths. The interdependence of information-production technology and disclosure limits the effectiveness of separate optimization, while their distinct optimization structures determine which conventional methods of analysis remain applicable. Independent information-production technologies may restrict attainable payoff and incentive combinations even when individual capacities are convex. Payoff replication and purification reveal when selective disclosure is redundant, while restrictions on rewards or nonlinear payoffs with atomic evidence can make it strictly valuable. Even incentive-gap invariance does not imply optimization separability. The value of an institutional instrument must therefore be assessed within the system of instruments in which it operates.

These results have consequences for behavioral control, economic valuation, and supplier selection. By changing implementation opportunities and costs, information design can alter optimal allocation rules, not merely realized allocations. The institutional value of evidence therefore depends not only on its credibility along the intended path but also on the incentives it supports against alternative reports and private choices. This connects the joint design problem to Hurwicz's concern with the effectiveness of prescribed institutional rules, within the maintained commitment and verification environment. Joint mechanism and information design thus serves a dual purpose: deepening our understanding of economic relationships and the validity and limits of established theories, while providing a theoretical foundation for more effective economic coordination and institutional design.


\addtocontents{toc}{\protect\setcounter{tocdepth}{-1}}
\clearpage
\appendix
\section{Proofs}\label{app:proofs}
\numberwithin{equation}{section}
\setcounter{equation}{0}

\subsection{Proofs for Section 3}

\begin{proof}[Proof of Theorem~\ref{thm:GM_static_revelation}]
\emph{Construction.}
If $\Gamma^I$ implements $\px{}$, choose a JBNE $(m^{I*}(\cdot),x^{I*}(\cdot))$ witnessing this implementation.
For this equilibrium, define the composite message by
$m_i(\widehat\tau_i):=m_i^{I*}(\widehat\tau_i)$.
The associated direct mechanism
$\Gamma=(T,\mathcal T;\px{},\mathcal Y,\mathcal D,t)$
is given by
\begin{equation}\label{eq:GM_static_revelation_construction}
\begin{gathered}
\px{}(\widehat\tau)=\px{}^{I}(m(\widehat\tau)),\quad \mathcal Y(\cdot\mid\theta,\tau,\widehat\tau,\px{}(\cdot),x)=\mathcal Y^I(\cdot\mid\theta,\tau,m(\widehat\tau),\px{}(\cdot),x),\\
\mathcal D(\cdot\mid\widehat\tau,\px{}(\cdot),y)=\mathcal D^I(\cdot\mid m(\widehat\tau),\px{}(\cdot),y),\quad t(\widehat\tau,\px{}(\cdot),d)=t^I(m(\widehat\tau),\px{}(\cdot),d).
\end{gathered}
\end{equation}
Assumption~\ref{ass:GM_static_regularity}(iv)
ensures feasibility of $\mathcal Y$ and gives \(\mathbb P(ds\mid\theta,\tau,\widehat\tau, \px{}(\widehat\tau);\Gamma) =\mathcal S(ds\mid\theta,\tau,m(\widehat\tau), \px{}(\widehat\tau)).\) For every $\widehat\tau_i\in\mathcal T_i(\tau_i)$, $m_i(\widehat\tau_i)\in\mathcal M_i(\widehat\tau_i) \subseteq\mathcal M_i(\tau_i)$.
The associated direct private-choice strategy is
\begin{equation}\label{eq:GM_static_direct_action_pullback}
x_i^*(\tau_i,\widehat\tau_i,\px{}_i(\cdot),s_i)
=x_i^{I*}(\tau_i,m_i(\widehat\tau_i),
\px{}_i(\cdot),s_i)\in\mathcal X_i(\tau_i).
\end{equation}

\emph{Unilateral deviations and the conditional law.}
Fix $i$, $\tau_i$, and an arbitrary direct deviation $(\widehat\tau_i(\cdot),\widehat x_i(\cdot))$ satisfying $\widehat\tau_i(\tau_i)\in\mathcal T_i(\tau_i)$ and $\widehat x_i(\tau_i,\widehat\tau_i(\tau_i),\px{}_i(\cdot),s_i)\in\mathcal X_i(\tau_i)$ for all arguments at $\tau_i$. Define its source counterpart by $\widehat m_i^I(\tau_i)=m_i^{I*}(\widehat\tau_i(\tau_i))$ and
\begin{equation}\label{eq:GM_static_deviation_pullback}
\widehat x_i^I(\tau_i,m_i,\px{}_i(\cdot),s_i)
=\begin{cases}
\widehat x_i(\tau_i,\widehat\tau_i(\tau_i),\px{}_i(\cdot),s_i),
 &m_i=m_i^{I*}(\widehat\tau_i(\tau_i)),\\
x_i^{I*}(\tau_i,m_i,\px{}_i(\cdot),s_i),&\text{otherwise}.
\end{cases}
\end{equation}
By the message-domain inclusion above and~\eqref{eq:GM_static_deviation_pullback}, the source deviation satisfies the message and private-choice domain restrictions. At all other types, retain the source equilibrium strategies. No injectivity of $m_i^{I*}(\cdot)$ is required. For $j\ne i$, by~\eqref{eq:GM_static_direct_action_pullback}, $
x_j^*(\tau_j,\tau_j,\px{}_j(\cdot),s_j)
=x_j^{I*}(\tau_j,m_j^{I*}(\tau_j),\px{}_j(\cdot),s_j).$
Thus the actual-choice kernels $\mathcal X$ coincide under the paired profiles.

Let $m=(m_i^{I*}(\widehat\tau_i),m_{-i}^{I*}(\tau_{-i}))$. By~\eqref{eq:GM_joint_kernel_static}, \eqref{eq:GM_static_revelation_construction}, signal replication, and equality of the actual-choice kernels, $\mathbb P(ds,dx,dy,dd\mid\theta,\tau,\widehat\tau;\Gamma,(\widehat x_i(\cdot),x_{-i}^*(\cdot)))=\mathcal K(ds,dx,dy,dd\mid\theta,\tau,m;(\widehat x_i^I(\cdot),x_{-i}^{I*}(\cdot)))$. The equality holds even when $x\ne\px{}(\widehat\tau)(s)$. Using $\px{}(\widehat\tau)=\px{}^{I}(m)$ and $t(\widehat\tau,\px{}(\widehat\tau),d)=t^I(m,\px{}(\widehat\tau),d)$, integration against $b_i(d\theta,d\tau_{-i})$ yields, for every $B\in\mathcal B(W)$,
\begin{equation}\label{eq:GM_static_cross_mechanism_correspondence}
\mathbb P_i\bigl(B\mid\tau_i;\Gamma,(\widehat\tau_i,\tau_{-i}),(\widehat x_i(\cdot),x_{-i}^*(\cdot)),b_i\bigr)=\mathbb P_i\bigl(B\mid\tau_i;\Gamma^I,(\widehat m_i^I(\cdot),m_{-i}^{I*}(\cdot)),(\widehat x_i^I(\cdot),x_{-i}^{I*}(\cdot)),b_i\bigr).
\end{equation}

\emph{Incentives and implementation.}
By~\eqref{eq:GM_conditional_payoff_integral}, \eqref{eq:GM_static_cross_mechanism_correspondence}, and JBNE, for every $i,\tau_i$ and joint deviation $(\widehat\tau_i(\cdot),\widehat x_i(\cdot))$ as specified above,
\[
\begin{aligned}
\Pi_i(\tau,x^*(\cdot);\tau_i)
=\Pi_i^I(m^{I*}(\cdot),x^{I*}(\cdot);\tau_i) &\ge\Pi_i^I\bigl((\widehat m_i^I(\cdot),m_{-i}^{I*}(\cdot)),
(\widehat x_i^I(\cdot),x_{-i}^{I*}(\cdot));\tau_i\bigr)\\
&=\Pi_i\bigl((\widehat\tau_i,\tau_{-i}),
(\widehat x_i(\cdot),x_{-i}^*(\cdot));\tau_i\bigr).
\end{aligned}
\]
Hence $(\tau,x^*(\cdot))\in\operatorname{JBNE}(\Gamma)$. Integrating the common equilibrium conditional law against $\mathbb P_0(d\theta,d\tau)$ gives $
\mathbb P_W(B;\Gamma,\tau,x^*(\cdot),\mathbb P_0)
=\mathbb P_W(B;\Gamma^I,m^{I*}(\cdot),x^{I*}(\cdot),\mathbb P_0),
\; B\in\mathcal B(W).$ 
By the source implementation identity and~\eqref{eq:GM_static_direct_action_pullback}, $x_i^*(\tau_i,\tau_i,\px{}_i(\tau),s_i)
=\px{}_i(\tau)(s_i),\; i\in N$
almost surely conditional on every $(\theta,\tau)$. Hence $(\tau,\px{}(\cdot))\in\operatorname{JBNE}(\Gamma)$, and $\Gamma$ is JBIC.

Conversely, take $M=T$ and $\mathcal M=\mathcal T$, with $\px{}^{I}=\px{}$ and the same signal law, information-production and disclosure kernels, and transfer rule. The verification preorder ensures message-domain inclusion, and the capacity restrictions are unchanged. Every truthful implementing JBNE is therefore an implementing JBNE of this indirect mechanism.
\end{proof}

\subsection{Proofs for Section 4}

\begin{proof}[Proof of Theorem~\ref{thm:GM_verified_scalar_CO_GIM}]
Setting $\widehat\eta_i=\eta_i$ in~\eqref{eq:nested_IC} and using~\eqref{eq:GM_Pi_scalar_mapping} yields CO. By Assumption~\ref{ass:GM_scalar_payoff_regularity}(iii),
\begin{equation}\label{eq:GM_verified_scalar_gap_identity}
\begin{aligned}
\Pi_i(\tau,x(\cdot);\tau_i(\eta_i))
-\Pi_i(\widehat\eta_i;\eta_i)
&=\Pi_i(\tau,x(\cdot);\tau_i(\widehat\eta_i))
-\Pi_i(\widehat\eta_i;\widehat\eta_i)\\
&\quad+\int_{\widehat\eta_i}^{\eta_i}\Bigg[
\frac{d}{dz}\Pi_i(\tau,x(\cdot);\tau_i(z))
-\frac{\partial}{\partial z}\Pi_i(\widehat\eta_i;z)\Bigg]dz.
\end{aligned}
\end{equation}
By CO at $\widehat\eta_i$, the first two terms on the right cancel. Thus, under CO, \eqref{eq:nested_IC} is equivalent to~\eqref{eq:GM_verified_scalar_GIM}.

Measurable selection in Assumption~\ref{ass:GM_static_regularity}(ii) makes CO equivalent to conditional payoff maximization $\mathbb P_i$-a.s. under truthful reporting, which, under Assumption~\ref{ass:GM_scalar_payoff_regularity}(iv), is equivalent to~\eqref{eq:GM_verified_scalar_CO_FOC}. At an algebraic interior point, linearity of directional derivatives gives equality.

By CO and Assumption~\ref{ass:GM_scalar_payoff_regularity}(v), the equality in~\eqref{eq:GM_verified_scalar_boundary_FOC} holds a.e. By JBIC, $\eta_i\in\arg\max_{\widehat\eta_i\in[\underline\eta_i,\eta_i]}\Pi_i(\widehat\eta_i;\eta_i)$, implying the inequality in~\eqref{eq:GM_verified_scalar_boundary_FOC}.
\end{proof}

\begin{proof}[Proof of Theorem~\ref{thm:multiagent_virtual_surplus}]
\textup{(i)} By~\eqref{eq:GM_static_transfer_accounting} and~\eqref{eq:GM_scalar_rent_law_compatibility},
\[
\Pi_P=\int_W\!\left[u_P(x,\theta)+\sum_{i\in N}u_i(x,\theta)\right]d\mathbb P_W
-\sum_{i\in N}\int_{E_i}\Pi_i(\tau,x(\cdot);\tau_i(z))\,dF_i(z).
\]
Absolute continuity and integration by parts give
\[
\begin{aligned}
\int_{E_i}\Pi_i(\tau,x(\cdot);\tau_i(z))\,dF_i(z)
={}&\Pi_i(\tau,x(\cdot);\tau_i(\underline\eta_i))+\int_{E_i}(1-F_i(z))\frac{d\Pi_i(\tau,x(\cdot);\tau_i(z))}{dz}\,dz.
\end{aligned}
\]
Substituting~\eqref{eq:GM_Pi_verification_wedge} yields~\eqref{eq:GM_verified_multiagent_rent_identity}; $\Lambda_i f_i=1-F_i$ a.e. gives its equivalent expectation form.

\textup{(ii)} By~\eqref{eq:GM_verified_scalar_derivative_identity}, weighted integrability in Assumption~\ref{ass:GM_optimal_contracting_regularity}(iii) and iterated expectations, \(\int_{E_i}(1-F_i(z))\mathbb E_{\mathbb P_W}[u_{i,\eta_i}(x,\theta;z)\mid\eta_i=z]\,dz =\int\Lambda_i(\eta_i)u_{i,\eta_i}(x,\theta;\eta_i)\,d\mathbb P_W.\) Substitution into~\eqref{eq:GM_verified_multiagent_rent_identity} and~\eqref{eq:multiagent_dynamic_virtual_surplus} gives~\eqref{eq:multiagent_virtual_surplus_representation}. Neither common beliefs nor independence of types is required.

\textup{(iii)} By Assumption~\ref{ass:GM_optimal_contracting_regularity}(iv), interim IR, and $\Lambda_i\geq0$, both deductions in~\eqref{eq:multiagent_virtual_surplus_representation} are nonnegative, which gives~\eqref{eq:multiagent_virtual_upper_bound} and its equality condition. By~\eqref{eq:multiagent_virtual_upper_bound} and~\eqref{eq:GM_virtual_attainment_conditions}, $(\Gamma^*,x^*(\cdot))$ solves~\eqref{eq:GM_static_4B_contracting_program}.
\end{proof}

\begin{proof}[Proof of Corollary~\ref{cor:GM_static_revenue_equivalence}]
By absolute continuity, the a.e. equality of rent derivatives implies
\eqref{eq:GM_static_revenue_equivalence}. Subtracting the two payoff
identities obtained from~\eqref{eq:GM_static_transfer_accounting} and
\eqref{eq:GM_scalar_rent_law_compatibility}, and using equal expected gross
surplus and~\eqref{eq:GM_static_revenue_equivalence}, gives
\eqref{eq:GM_static_principal_revenue_equivalence}.
\end{proof}

\begin{proof}[Proof of Theorem~\ref{thm:dynamic_peer_discipline}]
The reporting structure and the definition of $t_i^{\mathrm{peer}}$ imply that the conditional law of truthful peer reports is unchanged by a unilateral report and the score is independent of private choices for fixed reports. By quasilinearity, the maximal joint deviation gain including the score is
\[
\begin{aligned}
&\Pi_i((\widehat\tau_i,\tau_{-i}),(\widehat x_i(\cdot),x_{-i}(\cdot));\tau_i)
-\Pi_i(\tau,x(\cdot);\tau_i) -\gamma_i\Delta_i^{\mathrm{peer}}(\tau_i,\widehat\tau_i).
\end{aligned}
\]
By~\eqref{eq:peer_score_threshold}, $\gamma_i^*<\infty$ and $\gamma_i\geq\gamma_i^*$ imply \(\bigl[\Pi_i((\widehat\tau_i,\tau_{-i}),(\widehat x_i(\cdot),x_{-i}(\cdot));\tau_i)-\Pi_i(\tau,x(\cdot);\tau_i)\bigr]_+ \leq\gamma_i\Delta_i^{\mathrm{peer}}(\tau_i,\widehat\tau_i).\) Hence (i). For a truthful report the score cancels, and (ii) gives action-only IC. Together with almost-sure implementation, Definition~\ref{def:GM_JBIC} yields JBIC.

For the quadratic score, differentiability gives the difference between the induced prediction vectors as $h\,\partial b_i^{-i}(\cdot\mid\eta_i)/\partial\eta_i+o(h)$, proving \eqref{eq:local_peer_divergence}. Along the stated sequence the numerator of \eqref{eq:peer_score_threshold} is bounded below by $ch$ for some $c>0$ and sufficiently small $h$, while its denominator is $O(h^2)$. The ratio diverges, including zero denominators by convention.
\end{proof}

\begin{proof}[Proof of Corollary~\ref{cor:affiliated_peer_discipline}]
Fix $i$, $\eta_i'>\eta_i$, and $j\ne i$ with two ordered values
$e_j'<e_j''$ in $E_j^F$; hold the remaining peer coordinates fixed.
Use $e_{-i}'$ and $e_{-i}''$ for these two peer profiles.  Applying
\eqref{eq:affiliation} to the incomparable profiles gives
\(
f(\eta_i',e_{-i}'')f(\eta_i,e_{-i}')
>f(\eta_i',e_{-i}')f(\eta_i,e_{-i}'').
\)
The equality $b_i^{-i}(\cdot\mid\eta_i')=b_i^{-i}(\cdot\mid\eta_i)$
would force equality of these cross-products, a contradiction.
Thus $\Delta_i^{\mathrm{peer}}(\tau_i,\widehat\tau_i)>0$ for every
distinct report $\widehat\tau_i\in\mathcal T_i(\tau_i)$.  Finiteness of the complete report domain
and bounded deviation gains yield the displayed bounds; apply
Theorem~\ref{thm:dynamic_peer_discipline}.
\end{proof}

\begin{proof}[Proof of Proposition~\ref{prop:coupled_continuation_obedience}]
Strict concavity and interiority establish (i). By~\eqref{eq:coupled_obedience_foc} and (N), $|\iota_i^{\mathrm{req}}(h_i)|\leq\overline\iota_i$ for all $i,h_i$. Conversely, (S) with $\iota_i(h_i)=\iota_i^{\mathrm{req}}(h_i)$ and (i) establish simultaneous conditional optimality. For (iii), by iterated expectations, $\overline t_i(a_i\mid h_i)=a_i\mathbb E_i[a_j\mid h_i],$ and $\partial_{a_i}\overline t_i(a_i\mid h_i)=\mathbb E_i[a_j\mid h_i],$ since the conditional law of $a_j$ given $h_i$ is invariant to $a_i$. The conditional objective has second derivative $-1/\kappa_i<0$. Substitution into~\eqref{eq:coupled_obedience_foc} yields~\eqref{eq:GM_coupled_evidence_response}.
\end{proof}

\subsection{Proofs for Section 5}

\begin{proof}[Proof of Proposition~\ref{prop:feasible_information}]
\emph{(i)} Equation~\eqref{eq:GM_section5_information_feasibility} gives the required Blackwell factorization. \emph{(ii)} By iterated expectations, $\mathbb E\!\left[\mathbb E\bigl[\mathbf1_{\{(\theta,\tau,x)\in B\}}\mid\widehat\tau,\px{}(\cdot),d\bigr]
\mid\widehat\tau,\px{}(\cdot)\right]
=\mathbb E\bigl[\mathbf1_{\{(\theta,\tau,x)\in B\}}\mid\widehat\tau,\px{}(\cdot)\bigr],$
which yields~\eqref{eq:GM_section5_conditional_bayes_plausibility}.

\emph{(iii)} Let $(\widehat\tau,\px{}(\cdot))$ be constant, $\Theta=D=\{0,1\}$, $Y=\{y_0\}$, and $\mathbb P_0(\theta=0)=\mathbb P_0(\theta=1)=\tfrac12$.
Let the raw technology satisfy
\(
\mathcal Y(\{y_0\}\mid\theta,\tau,\widehat\tau,\px{}(\cdot),x)=1,
\; \theta\in\{0,1\},
\)
and consider the candidate disclosure law
\(
\mathbb P(d=j\mid\theta)=
\mathbf1_{\{\theta=j\}},\, j\in\{0,1\}.
\)
For every $B\subseteq\Theta$,
\(
\sum_{j=0}^1
\mathbb P(\theta\in B\mid d=j)\,
\mathbb P(d=j)
=\mathbb P_0(\theta\in B).
\)
If~\eqref{eq:GM_section5_information_feasibility} held, then
\(
\mathcal D(\{0\}\mid\widehat\tau,\px{}(\cdot),y_0)
=\mathbf1_{\{\theta=0\}}$, $\theta\in\{0,1\},
\)
a contradiction.
\end{proof}

\begin{proof}[Proof of Theorem~\ref{thm:recursive_information_design}]
By Assumption~\ref{ass:GM_joint_design_regularity}(i), the allocation-rule space
$\prod_{\widehat\tau\in T}A^S$ is finite, and
\[
\prod_{(\theta,\tau,\widehat\tau,\px{}(\cdot),x)\in\Theta\times T\times T\times A^S\times X}\Delta(Y),\qquad
\prod_{(\widehat\tau,\px{}(\cdot),y)\in T\times A^S\times Y}\Delta(D)
\]
are compact. By (ii), continuity of marginalization and the polynomial equalities in the direct counterpart of~\eqref{eq:GM_conditional_independence_Y}, $Y^{\otimes}$ is a nonempty compact subset of the first product. At each $(\widehat\tau,\px{}(\cdot),d)\in T\times A^S\times D$, replace the transfer vector by its joint payoff vector in~\eqref{eq:GM_joint_payoff_image}. By (iii), the resulting finite product is compact; each vector is realized by a single transfer vector simultaneously for all $(\theta,\tau,x)$. The design space in these coordinates is therefore compact, with payoffs preserved under every strategy profile.

Fix $\px{}$ and $x(\cdot)$ as in Section~3.2. Truthful implementation requires, for every $(\theta,\tau,s)\in\Theta\times T\times S$, $\mathcal S(\{s\}\mid\theta,\tau,\tau,\px{}(\tau))>0$ implies $x_i(\tau_i,\tau_i,\px{}_i(\tau),s_i)=\px{}_i(\tau)(s_i),\; i\in N.$
This condition is independent of $(\mathcal Y,\mathcal D,t)$. For every $i\in N$, $\tau_i\in T_i$, $\widehat\tau_i\in\mathcal T_i(\tau_i)$, and private-choice strategy $\widehat x_i(\cdot)$, require $\Pi_i(\tau,x(\cdot);\tau_i)\ge\Pi_i((\widehat\tau_i,\tau_{-i}),(\widehat x_i(\cdot),x_{-i}(\cdot));\tau_i).$
By~\eqref{eq:GM_joint_kernel_static} and the direct counterpart of~\eqref{eq:GM_conditional_payoff_integral}, both sides are continuous finite sums of products of kernel and joint-payoff coordinates, with fixed beliefs and signal probabilities. Taking the union of these closed sets over the finitely many allocation rules and implementing tables yields a compact JBIC design space, nonempty by (iv).

For every implementing table, the principal's payoff is likewise
\[
\Pi_P(\Gamma,\tau,x(\cdot);\mathbb P_0)=\sum_{\theta,\tau,s,x,y,d}\mathbb P_0(\{(\theta,\tau)\})\,\mathcal K(\{s\},\{x\},\{y\},\{d\}\mid\theta,\tau,\tau;x(\cdot))\cdot u_P(x,\theta,t(\tau,\px{}(\tau),d)),
\]
where $\mathcal K$ is the direct composite kernel. The objective is continuous on each closed stratum and, by truthful implementation, agrees on intersections. It is thus continuous on their finite union. The Weierstrass theorem yields a maximizer, which (iii) realizes by a transfer vector at every contractual record. Equation~\eqref{eq:GM_joint_YD_information_program} gives~\eqref{eq:GM_joint_optimum_attained}.

Fixing $(\mathcal D,\mathcal Y)$ or $\mathcal Y$ selects a closed fiber of the compact JBIC design space; each nonempty fiber admits a finite maximum. Its projections onto the respective parameter domains are compact and coincide with the domains of finite values. For either parameter, choose optimizers along an implementable subsequence realizing the $\limsup$ of the values. A further subsequence converges in kernel--payoff-image coordinates to a design in the JBIC graph at the limiting parameter by compactness and closedness. Continuity bounds its payoff by the limiting parameter's optimal value. In particular, $\limsup_k\Pi_P^{**}(\mathcal Y^k)\le\Pi_P^{**}(\mathcal Y).$
Outside either compact projection the value is $-\infty$ on a relative neighborhood; nonimplementable sequence terms cannot raise the $\limsup$. This proves both upper semicontinuity claims.

By the definition of supremum,~\eqref{eq:GM_joint_transfer_condition} is equivalent to \(\forall a<\Pi_P^{**}(\mathcal Y), \exists U\ni\mathcal Y:\quad\forall\mathcal Y'\in U, \Pi_P^{**}(\mathcal Y')>a,\) where $U$ is a relative neighborhood in the stated subspace. This characterizes lower semicontinuity and, together with~\eqref{eq:GM_joint_value_usc}, gives the equivalence with continuity and~\eqref{eq:GM_joint_value_continuity}. The identical argument for the parameter pair $(\mathcal D,\mathcal Y)$ characterizes continuity of $\Pi_P^*$.

By compactness of $Y^{\otimes}$ and upper semicontinuity of $\Pi_P^{**}$, the nonempty set of maximizers is closed and hence compact, proving~\eqref{eq:GM_joint_optimal_technology_compact}.
\end{proof}

\begin{proof}[Proof of Proposition~\ref{prop:GM_joint_information_transfer}]
Compactness and closedness of the JBIC design graph give a convergent subsequence of any sequence of optimizers. For every such subsequence, continuity of payoffs and values implies that its limit in the JBIC graph has payoff $\Pi_P^{**}(\mathcal Y)$, proving~\eqref{eq:GM_joint_optimal_rules_stability}. The argmax correspondence has nonempty compact values by Theorem~\ref{thm:recursive_information_design}. Its graph is closed by the preceding argument; compactness of the payoff-equivalent rule space then implies upper hemicontinuity. The identical argument for the parameter pair $(\mathcal D,\mathcal Y)$, using Theorem~\ref{thm:recursive_information_design}, gives the single-star upper hemicontinuity conclusion.
\end{proof}

\begin{proof}[Proof of Theorem~\ref{prop:GM_information_production_dominance}]
Reflexivity and transitivity follow from inclusion of the $\operatorname{FI}$ sets, and mutual inclusion gives equality and the partial order on equivalence classes in (i).

For any $(\mathcal D,\mathcal D')$ satisfying~\eqref{eq:GM_s4_lawful_replication} and $(\px{},t)$, integration over $y$ in~\eqref{eq:GM_joint_kernel_static} preserves the conditional law of $(s,x,d)$ under every reporting--private-choice strategy profile. Since rewards depend only on $(\widehat\tau,\px{}(\cdot),d)$, interim payoffs under each $b_i$ and the principal's payoff under $\mathbb P_0$ are preserved on truthful and jointly deviating paths. Implementation is unchanged in both directions, and payoff integrability is preserved, proving (ii). By (ii), $\Pi_P^*(\mathcal D';\mathcal Y')=\Pi_P^*(\mathcal D;\mathcal Y)$. Taking the supremum over $\mathcal D$ yields $\Pi_P^{**}(\mathcal Y')\ge\Pi_P^{**}(\mathcal Y)$, with equality under mutual dominance. Taking the supremum over $\mathcal Y\in Y^{\otimes}$ establishes (iv). Assumption~\ref{ass:GM_joint_design_regularity}(iv) and (ii) ensure implementability of the dominating technology, so Theorem~\ref{thm:recursive_information_design}(ii) gives attainment.
\end{proof}

\begin{proof}[Proof of Theorem~\ref{thm:GM_optimal_information_production}]
Since production follows private choices, varying $\mathcal Y$ preserves $x=\px{}(\tau)(s)$ almost surely conditional on every $(\theta,\tau)$ under truthful reports. By~\eqref{eq:GM_s5_affine_objective_gaps}, $(\tau,x(\cdot))\in\operatorname{JBNE}(\Gamma)$ if and only if $\Delta(\mathcal Y)\ge0$, a finite system under Assumption~\ref{ass:GM_joint_design_regularity}(i). By~\eqref{eq:GM_joint_kernel_static} and conditional independence, $\Pi_P$ and $\Delta$ are multilinear in the complete marginal kernel arrays. The independent true-type capacity restrictions and compactness of $\mathcal Y_i$ for all $i\in N$, $\tau_i\in T_i$, imply compactness of $Y^{\otimes}$.
By continuity, $\varnothing\ne\{\mathcal Y\in Y^{\otimes}:\Delta(\mathcal Y)\ge0\}$ is compact, so the maximum is attained.

\emph{(i)} For every $i\in N$, if $(\mathcal Y)_i(\mathcal Y^*)_{-i}\in Y^{\otimes}$ and $\Delta((\mathcal Y)_i(\mathcal Y^*)_{-i})\ge0$, global optimality implies $
\Pi_P((\mathcal Y)_i(\mathcal Y^*)_{-i})\le\Pi_P(\mathcal Y^*).$
With polyhedral capacities this is a feasible bounded linear program; linear-programming duality and complementary slackness give the stated equivalence, with multipliers potentially differing across $i$.

\emph{(ii)} For every $\mathcal Y\in Y^{\otimes}$ with $\Delta(\mathcal Y)\ge0$, $\Pi_P(\mathcal Y)\le L(\mathcal Y;\lambda^*)\le L(\mathcal Y^*;\lambda^*)=\Pi_P(\mathcal Y^*).$ Under polyhedral capacities, each component of a maximizer of $L(\cdot;\lambda^*)$ can successively be replaced by an extreme-point maximizer of the corresponding linear component objective, with the other components at their current values. Linearity in each component ensures that the maximum is preserved at each replacement. This applies to $L$, not to the JBIC-constrained primal problem.

\emph{(iii)} Weak duality gives the inequality in~\eqref{eq:GM_production_convexified_dual}. By compactness of $Y^{\otimes}$ and continuity, $\mathcal V$ and $\operatorname{co}\mathcal V$ are compact in finite dimensions. Linearity and the compact-convex minimax theorem give
\[
\begin{aligned}
\inf_{\lambda\ge0}\max_{\mathcal Y\in Y^{\otimes}}L(\mathcal Y;\lambda)
&=\inf_{\lambda\ge0}\max_{(\delta,v)\in\mathcal V}(v+\lambda\cdot\delta) =\inf_{\lambda\ge0}\max_{(\delta,v)\in\operatorname{co}\mathcal V}(v+\lambda\cdot\delta)\\
&=\max_{(\delta,v)\in\operatorname{co}\mathcal V}\inf_{\lambda\ge0}(v+\lambda\cdot\delta) =\max_{\substack{(\delta,v)\in\operatorname{co}\mathcal V\\\delta\ge0}}v,
\end{aligned}
\]
where the inner infimum is $v$ if $\delta\ge0$ and $-\infty$ otherwise. No dual attainment is required. If primal and dual values coincide and $\lambda^*$ attains the dual infimum, all inequalities in (ii) are equalities at any primal optimum, yielding its conditions. The following example establishes strictness in general.
\end{proof}

\begin{proof}[Proof of Theorem~\ref{thm:GM_general_optimal_disclosure}]
Under Assumption~\ref{ass:GM_joint_design_regularity}(i), the deviation set is finite. By~\eqref{eq:GM_joint_kernel_static}, $\Pi_P(\mathcal D)$ and $\Delta(\mathcal D)$ are linear in $\mathcal D$. Thus $\{\mathcal D\in\prod_z\Delta(D):\Delta(\mathcal D)\ge0\}$ is a nonempty compact polytope. Linear-programming duality and complementary slackness yield (i) for every optimum and
\begin{equation}\label{eq:GM_s5_disclosure_primal_dual}
\begin{aligned}
\max_{\mathcal D:\,\Delta(\mathcal D)\ge0}\Pi_P(\mathcal D) =\min_{\lambda\ge0}\max_{\mathcal D}L(\mathcal D;\lambda) =\min_{\lambda\ge0}\sum_z\max_{d\in D}H_z(d;\lambda).
\end{aligned}
\end{equation}
By~\eqref{eq:GM_s5_evidence_score_expansion}, each row contributes at most $\max_{d\in D}H_z(d;\lambda^*)$, with equality if and only if $\operatorname{supp}\mathcal D^*(\cdot\mid z)\subseteq\arg\max_{d\in D}H_z(d;\lambda^*)$. Since rows can be chosen independently, Lagrangian maximization is equivalent to (ii). Under (i), for every $\mathcal D$ with $\Delta(\mathcal D)\ge0$, weak duality gives $\Pi_P(\mathcal D)\le L(\mathcal D;\lambda^*)\le L(\mathcal D^*;\lambda^*)=\Pi_P(\mathcal D^*)$.
\end{proof}

\begin{proof}[Proof of Proposition~\ref{prop:GM_full_disclosure_replication}]
For $(\widehat\tau,\px{}(\cdot),y)\in T\times A^S\times Y$, under (i), convexity of~\eqref{eq:GM_joint_payoff_image} gives $t'\in\mathbb R^n$ satisfying, for all $(\theta,\tau,x)\in\Theta\times T\times X$,
\[
\begin{aligned}
u_i(x,\theta,t'_i)
&=\int_D u_i(x,\theta,t_i(\widehat\tau,\px{}(\cdot),d))
\,\mathcal D(dd\mid\widehat\tau,\px{}(\cdot),y),\ i\in N,\\
u_P(x,\theta,t')
&=\int_D u_P(x,\theta,t(\widehat\tau,\px{}(\cdot),d))
\,\mathcal D(dd\mid\widehat\tau,\px{}(\cdot),y).
\end{aligned}
\] Under (ii), take
\(t'_i(\widehat\tau,\px{}(\cdot),y)
=\int_D t_i(\widehat\tau,\px{}(\cdot),d)\,
\mathcal D(dd\mid\widehat\tau,\px{}(\cdot),y).\)
Under (i), measurability follows from the selection condition; under (ii), it follows from integration against $\mathcal D$. In either case, integration over the unchanged signal, private-choice, and evidence kernels preserves all interim payoffs and the principal's expected payoff. Hence $(\px{},t)\in\mathfrak C(\mathcal D;\mathcal Y)$ implies $(\px{},t')\in\mathfrak C(\mathcal D^F;\mathcal Y)$. Payoff replication gives $\Pi_P^{**}(\mathcal Y)\leq\Pi_P^*(\mathcal D^F;\mathcal Y)$ under the stated reward-class restriction. Conversely, since $\mathcal D^F$ belongs to the disclosure domain in~\eqref{eq:GM_direct_rules}, the reverse inequality holds. Taking the supremum over $\mathcal Y\in Y^{\otimes}$ under the conditions of the last assertion gives that assertion.
\end{proof}

\begin{proof}[Proof of Proposition~\ref{prop:GM_disclosure_purification}]
At each $(\widehat\tau,\px{}(\cdot))\in T\times A^S$, there are finitely many
conditional atomless measures indexed by $(\theta,\tau,x)$.
The Dvoretzky--Wald--Wolfowitz purification theorem
\citep{DvoretzkyWaldWolfowitz1951} supplies a measurable
$d':Y\to D_0$ such that, for every $B\subseteq D_0$ and
$(\theta,\tau,x)$,
\begin{equation}\label{eq:GM_s4_purification_law}
\begin{aligned}
\mathcal Y(\{y:d'(y)\in B\}\mid
  \theta,\tau,\widehat\tau,\px{}(\cdot),x) =\int_Y \mathcal D(B\mid\widehat\tau,\px{}(\cdot),y)\,
 \mathcal Y(dy\mid\theta,\tau,\widehat\tau,\px{}(\cdot),x).
\end{aligned}
\end{equation}
Since $|T|,|A^S|<\infty$, the selections $d'$ define a measurable reward rule $t':T\times A^S\times Y\to\mathbb R^n$ by $t'(\widehat\tau,\px{}(\cdot),y)=t(\widehat\tau,\px{}(\cdot),d'(y))$.
By~\eqref{eq:GM_s4_purification_law}, integration over the unchanged signal and actual-choice laws preserves all interim payoffs and the principal's payoff. Hence $(\px{},t)\in\mathfrak C(\mathcal D;\mathcal Y)$ implies $(\px{},t')\in\mathfrak C(\mathcal D^F;\mathcal Y)$.
\end{proof}

\begin{proof}[Proof of Example~\ref{ex:GM_atomic_score_economy}]
Under uninformative disclosure, the conditional reward laws coincide at $x=0,1$;
hence $x=0$ is strictly optimal, and $t\equiv0$ attains value $0$. Under full-record disclosure, $x=1$
is optimal if and only if
\(
\frac{(\max\{t(1),0\})^4}{1+(\max\{t(1),0\})^4}
-\frac{(\max\{t(0),0\})^4}{1+(\max\{t(0),0\})^4}\ge c.
\)
Thus $t(1)^2\ge\sqrt{c/(1-c)}$, with equality attained at $t(0)=0$, $t(1)=(c/(1-c))^{1/4}$.
For all $t\in\mathbb R$,
\(
\frac{(\max\{t,0\})^4}{1+(\max\{t,0\})^4}\le\frac{t^4}{1+t^4}\le\frac{t^2}{2},
\)
since $t^2(t^2-1)^2\ge0$.
The IC inequality for $x=1$ therefore implies \(c\le\int_D\frac{(\max\{t(d),0\})^4}{1+(\max\{t(d),0\})^4}\mathcal D(dd\mid 1) \le\tfrac12\int_D t(d)^2\mathcal D(dd\mid 1).\) The lower bound $2c$ on expected reward cost is attained by
$\mathcal D(\{1\}\mid 1)=2c$, $\mathcal D(\{1\}\mid 0)=0$, $t(1)=1$, and $t(0)=0$.
Both constructions implement $x=1$ under weak IC. Any implementation of $x=0$ yields at most $0$;
since $v>\sqrt{c/(1-c)}>2c$, the claimed values follow.
\end{proof}

\begin{proof}[Proof of Example~\ref{ex:GM_scoring_three_disclosure_regimes}]
The strictly concave private objective is
$-\tfrac12(\bar a-a)^2+B(d_0-\omega\nu a)$, whose maximizer is
$a^*(\omega)$ since $\bar a\ge B\nu$.
Substitution yields~\eqref{eq:GM_s5_scoring_optimal_action_and_value}.
As
\(
\Pi_P'(\omega)=B\nu(\bar a-v)-2B^2\nu^2\omega,\ \Pi_P''(\omega)=-2B^2\nu^2<0,
\)
\eqref{eq:GM_s5_scoring_three_regimes} follows from the endpoint
and interior first-order conditions.
\end{proof}

\subsection{Proofs for Section 6}

\begin{proof}[Proof of Proposition~\ref{prop:R9_oversight_bound}]
For any $\mathcal D$, \eqref{eq:R9_oversight_expected_reward} and the first-order condition at $a=\theta$ give $\mu[t_2(0)-t_2(1)]=2\eta_2$. Since $0\le t_2(0),t_2(1)\le B$, under truthful high certification,
\(
2\overline\eta_2=\mu[t_2(0)-t_2(1)]\le\mu B,
\)
which establishes \eqref{eq:R9_oversight_global_bound}.

For sufficiency, let $\D$ reveal $y$ and, following a certified report
of $\widehat\eta_2$, set
\begin{equation}\label{eq:R9_oversight_binary_bonus}
t_2(\widehat\tau,\px{}(\widehat\tau),d)=
\begin{cases}
 2\widehat\eta_2/\mu,&d=0,\\
 0,&d=1.
\end{cases}
\end{equation}
By \eqref{eq:R9_oversight_global_bound},
$0\le 2\widehat\eta_2/\mu\le B$ for both certified reports.
Substitution into \eqref{eq:R9_oversight_actor_BR} gives
\begin{equation}\label{eq:R9_oversight_report_response}
 a^*(\theta,\eta_2,\widehat\eta_2)
=\operatorname{proj}_{[0,1]}(\theta+\eta_2-\widehat\eta_2).
\end{equation}
Since $\theta\in[1/4,3/4]$ and $\overline\eta_2-\underline\eta_2<1/4$, $0<\theta+\eta_2-\widehat\eta_2<1$ for all $\eta_2,\widehat\eta_2\in\{\underline\eta_2,\overline\eta_2\}$.
In particular,
\(a^*(\theta,\eta_2,\eta_2)=\theta\), \( a^*(\theta,\overline\eta_2,\underline\eta_2)=\theta+(\overline\eta_2-\underline\eta_2).\)
The supervisor's truthful and false-low-report losses satisfy $w^2\le(\overline\eta_2-\underline\eta_2-w)^2$ if and only if $w\le(\overline\eta_2-\underline\eta_2)/2$, which is \eqref{eq:R9_oversight_monitor_IC}.
The low-certification supervisor cannot report high bias by
\eqref{eq:R9_oversight_verification}. Agent $2$ optimizes its private action for every report; its own report changes neither its reward menu nor its conditional action payoff, and the supervisor has no nontrivial private-choice deviation. Thus pointwise action optimality and the supervisor's reporting inequality imply JBIC of the mechanism for the specified allocation rule.

For necessity of \eqref{eq:R9_oversight_monitor_IC}, first-best implementation after both truthful reports requires $\mu[t_2(1)-t_2(0)]=-2\widehat\eta_2$ after each certified report, independently of reward intercepts and $\mathcal D$. The maintained best-response requirement and \eqref{eq:R9_oversight_actor_BR} then give $a^*(\theta,\overline\eta_2,\underline\eta_2)=\theta+\overline\eta_2-\underline\eta_2$. With the report- and record-independent supervisor fee, truthful certification requires $w^2\le(\overline\eta_2-\underline\eta_2-w)^2$, establishing \eqref{eq:R9_oversight_monitor_IC}.
\end{proof}

\begin{proof}[Proof of Proposition~\ref{prop:R10_oversight_general_menus}]
For any $\mathcal D$ and certified report, \eqref{eq:R9_oversight_raw_reward} gives $t_2(0),t_2(1)\in[0,B]$. At $a=\theta$, $\mu[t_2(0)-t_2(1)]=2\eta_2$; in particular, $2\overline\eta_2\leq\mu B$, establishing necessity of \eqref{eq:R10_oversight_general_frontier}. If it fails,
\eqref{eq:R9_oversight_actor_BR} and the state-support restrictions yield
\(
 a-\theta\ge\overline\eta_2-\frac{\mu B}{2}>0,
 \qquad
 (a-\theta)^2\ge
 \left(\overline\eta_2-\frac{\mu B}{2}\right)^2,
\)
which establishes \eqref{eq:R10_oversight_strict_loss}.

When the bound holds, disclose the raw record and offer the actor the
bonuses in \eqref{eq:R9_oversight_binary_bonus}. By~\eqref{eq:R9_oversight_report_response}, $a^*(\theta,\eta_2,\eta_2)=\theta$ under truthful certification, whereas suppressing a high certificate gives $a^*(\theta,\overline\eta_2,\underline\eta_2)=\theta+\overline\eta_2-\underline\eta_2$. The high supervisor's gain from falsely reporting low is
\(
 w^2-(\overline\eta_2-\underline\eta_2-w)^2
 =(\overline\eta_2-\underline\eta_2)
 (2w-\overline\eta_2+\underline\eta_2).
\)

The high supervisor's reporting IC requires
\(\mathbb E[t_1\mid\tau_1^H,\widehat\tau_1=\tau_1^H] \geq\mathbb E[t_1\mid\tau_1^H,\widehat\tau_1=\tau_1^L]+(\overline\eta_2-\underline\eta_2)(2w-\overline\eta_2+\underline\eta_2).\)
Since $t_1\geq0$, the left-hand side is at least \eqref{eq:R10_oversight_certification_rent}. As in Proposition~\ref{prop:R9_oversight_bound}, the two truthful first-order conditions and the maintained best-response requirement give the same $a^*(\theta,\overline\eta_2,\underline\eta_2)$ for every $\mathcal D$ and reward intercept.
Conversely, pay the supervisor the constant amount
\eqref{eq:R10_oversight_certification_rent} after a high certificate
and zero after a low report. The high supervisor reports truthfully,
and the low supervisor cannot claim high bias. All actor action
choices remain uniquely optimal. The construction proves sufficiency
and achieves the lower bound on the supervisor's expected payment.
The report incentive may bind; strict truth-telling can be obtained
by an arbitrarily small increase in the high-certificate bonus.
\end{proof}

\begin{proof}[Proof of Corollary~\ref{cor:R10_oversight_verification}]
The high supervisor's incentive condition is
\eqref{eq:R9_oversight_monitor_IC}. If the low supervisor can
also claim high bias, the actor instead chooses
$a=\theta-(\overline\eta_2-\underline\eta_2)$, so the low
supervisor's truth condition is
$w^2\leq(w+\overline\eta_2-\underline\eta_2)^2$.
Together these conditions give the displayed interval. The report
restrictions remove the low supervisor's upward deviation without
altering the actor's hidden-action incentives.
\end{proof}

\begin{proof}[Proof of Proposition~\ref{prop:R9_oversight_joint}]
Proposition~\ref{prop:R10_oversight_general_menus} establishes the truthful implementing
allocation. For any nonnegative record-based actor reward, the
obedience condition gives $t_2(0)-t_2(1)=2\eta_2/\mu$ for rewards conditional on raw records. Under $a=\theta$,
\(\mathbb E[t_2\mid\eta_2,a=\theta]=\frac{t_2(0)+t_2(1)}2=t_2(1)+\frac{\eta_2}{\mu}\geq\frac{\eta_2}{\mu},\)
with equality under~\eqref{eq:R9_oversight_erasure_bonus}. Adding the fixed operating expense yields
\eqref{eq:R9_oversight_J}. For $\mu$, a policy with
$\mu\omega B>2\overline\eta_2$ admits a smaller $\omega$ with
unchanged expected actor payment \eqref{eq:R9_oversight_expected_bonus}
and a strictly smaller release cost, after the specified bonus is
recalibrated. Hence, at the optimum,
\(
 \mu^*\omega^*B=2\overline\eta_2.
\) Substitute its equality into the objective to
obtain \eqref{eq:R9_oversight_J_reduced}. Its second derivative is
\(
\kappa+
\frac{12\lambda\overline\eta_2^2}{B^2\mu^4}
+\frac{\underline\eta_2+\overline\eta_2}{\mu^3}>0,
\)
where the final strict inequality follows from $\kappa>0$ and
nonnegative biases. Compactness of the interval gives existence,
strict convexity gives uniqueness, and differentiation gives
\eqref{eq:R9_oversight_FOC}. Boundary solutions are obtained by
clipping the unique unconstrained solution to the stated interval.
For the comparative statics, differentiate the interior equation:
\(
\frac{d\mu^*}{d\lambda}
=\frac{4\overline\eta_2^2/B^2}
{4\kappa(\mu^*)^3-(\underline\eta_2+\overline\eta_2)/2}>0.
\)
The denominator is positive by the first-order condition, since
$4\kappa(\mu^*)^3-(\underline\eta_2+\overline\eta_2)/2$
equals $3(\underline\eta_2+\overline\eta_2)/2
+16\lambda\overline\eta_2^2/(B^2\mu^*)$.
Because $\omega^*=2\overline\eta_2/(B\mu^*)$, at an interior optimum
\(
\frac{d\omega^*}{d\lambda}
=-\frac{2\overline\eta_2}{B(\mu^*)^2}
\frac{d\mu^*}{d\lambda}<0.
\)
The derivative comparison does not assert strict changes at a binding endpoint.
\end{proof}

\begin{proof}[Proof of Proposition~\ref{prop:R9_fund_IC}]
Under high true and reported capacity, the high manager's
effort action yields $\Prob(y=1)=1/2$ and therefore
\(
\E[t_1\mid\tau_1^H,\widehat\tau_1=\tau_1^H,a=1]=B_H/2.
\)
Its net payoff is $B_H/2-k_H$. Under the hidden deviation $a=0$,
$\Prob(y=1)=q$ independently of $\theta$; the on-path posterior-based
transfer schedule remains fixed, yielding
\begin{equation}\label{eq:R9_fund_shirk_high}
\E[t_1\mid\tau_1^H,\widehat\tau_1=\tau_1^H,a=0]
=B_H\left[\frac12-\mu\omega\left(\frac12-q\right)\right].
\end{equation}
Thus the effort comparison is
\(\frac{B_H}{2}-k_H \ge B_H\left[\frac12-\mu\omega\left(\frac12-q\right)\right] \) if and only if \( B_H\mu\omega\left(\frac12-q\right)\ge k_H,\)
namely the first inequality in \eqref{eq:R9_fund_IC}. Under a concealed certificate and a low report, the uninformative
experiment and $k_H>0$ make $a=0$ optimal.
The high manager's truthful-report comparison is therefore
\(\frac{B_H}{2}-k_H\ge \sup_{a\in\{0,1\}} \left\{\mathbb E[t_1\mid\widehat\tau_1=\tau_1^L,a]-k_Ha\right\} =\frac{B_L}{2},\)
which is the second inequality in \eqref{eq:R9_fund_IC}.
These comparisons exhaust $(\widehat\tau_1,a)\in\mathcal T_1(\tau_1^H)\times\{0,1\}$.

For the low manager, the only permitted report is $\tau_1^L$ and
\(
\mathbb E[t_1\mid\tau_1^L,\widehat\tau_1=\tau_1^L,a]-k_La
=\frac{B_L}{2}-k_La,
\qquad a\in\{0,1\}.
\)
Since $k_L>0$, $\arg\max_{a\in\{0,1\}}\{B_L/2-k_La\}=\{0\}$.

For the last claim, consider the counterfactual removal of the hard
certificate restriction while holding the proposed pricing schedule.
A low manager that falsely reports high and chooses $a=0$ obtains
\eqref{eq:R9_fund_shirk_high}. When the first inequality binds,
this is $B_H/2-k_H>B_L/2$, its truthful payoff, by the strict second inequality. Since $k_L>k_H$, any effort
imitation would be still more expensive and cannot restore truthful
reporting. This proves the strict verification effect at the
binding frontier.
\end{proof}

\begin{proof}[Proof of Proposition~\ref{prop:R11_fund_value}]
With truthful certified reports and the target actions,
\eqref{eq:R9_fund_Bayes_H} and the law of total variance give
\eqref{eq:R11_fund_MSE}; the low-type forecast and both types'
expected transfers do not vary with $\mu,\omega$. Subtracting the
constant no-information payoff therefore gives
\eqref{eq:R11_fund_net_value}. The two incentive constraints of
Proposition~\ref{prop:R9_fund_IC} are satisfied by
\eqref{eq:R11_fund_value_conditions} and the indicated technology.

At any incentive-compatible $(\mu,\omega)$, $\mu\omega\geq
k_H/(1/2-q)$ and $\mu\leq1$ imply
$\omega\geq k_H/(1/2-q)$. For $\omega>0$, the marginal value of precision is
\(
 \frac{\partial}{\partial\mu}
 \left(\frac{\mu^2\omega}{8}
 -\frac{\kappa}{2}\mu^2-\frac{\lambda}{2}\omega^2\right)
 =\mu\left(\frac{\omega}{4}-\kappa\right)>0
\)
under \eqref{eq:R11_fund_value_conditions}. Hence $\mu^*=1$. At this precision,
the objective is a strictly concave quadratic in $\omega$.
Its first-order condition and strict second-order condition are
\(
 \frac18-\lambda\omega=0,
 \qquad -\lambda<0,
\)
so $\omega^*=1/(8\lambda)$, with $k_H/(1/2-q)<\omega^*<1$ by the third restriction. In particular,
\(
 \mu^*\omega^*=\frac{1}{8\lambda}>
 \frac{k_H}{1/2-q},
\)
so high-type hidden-action IC is strict. Substitution yields
\eqref{eq:R11_fund_value_gain}, which is strictly positive by the
last restriction in \eqref{eq:R11_fund_value_conditions}.
With both types shirking, the record is uninformative under their
true experiments. Selecting the uninformative experiment already
contained in their capacities and no publication incurs zero
operating expense and yields zero net improvement by the same
normalization.
Thus the diligence policy dominates the no-information target.
Strict concavity in $\omega$ establishes its strict advantage
over mandatory full publication. JBIC follows from Proposition~\ref{prop:R9_fund_IC}.
\end{proof}

\begin{proof}[Proof of Proposition~\ref{prop:R16_procurement_cost}]
Given $(\widehat\tau,\px{}(\widehat\tau))$ with $\px{}_i(\widehat\tau)=1$, the same $t_i'(0),t_i'(1)\in[0,B]$ apply to $x_i=0,1$, since $\mathcal D$ and $t_i$ do not condition on the actual private choice. Effort obedience and the payment bounds imply
\(
 k_i\le\mu_i[t_i'(1)-t_i'(0)]\le\mu_i B.
\)
Using $t_i'(0)\ge0$ and
$t_i'(1)-t_i'(0)\ge k_i/\mu_i$, the expected transfer under effort satisfies
$\E[t_i\mid x_i=1,\px{}_i=1]=\frac{1+\mu_i}{2}t_i'(1)+\frac{1-\mu_i}{2}t_i'(0)$. This equals $\frac{1+\mu_i}{2}[t_i'(1)-t_i'(0)]+t_i'(0)$ and is at least $\frac{1+\mu_i}{2}\frac{k_i}{\mu_i}$.
Equality holds at $t_i'(0)=0$ and $t_i'(1)=k_i/\mu_i$. Under selective release, the analogous difference is $\mu_i\omega_i t_i(d=i)$, giving \eqref{eq:R16_procurement_bonus_IC}.

For supplier 1, $|T_1|=1$; if $\px{}_1=1$, \eqref{eq:R16_procurement_bonus_IC} ensures obedience, and if $\px{}_1=0$, $t_1=0$ and $x_1=0$ maximizes $-k_1x_1$. For $\tau_2^H$ when selected, effort IC gives $\E[t_2\mid x_2=1]-k_2\ge\E[t_2\mid x_2=0]\ge0$ conditional on the truthful report and award. Reporting $\tau_2^L$ yields $\px{}_2=0$, $t_2=0$, and maximum utility zero. If unselected under the truthful report, its maximum utility is likewise zero. For $\tau_2^L$, $\mathcal T_2(\tau_2^L)=\{\tau_2^L\}$ and $\mathcal X_2(\tau_2^L)=\{0\}$. Since agent 3 has singleton reporting and private-choice spaces, the recommended allocation satisfies JBIC.

For the counterfactual unrestricted report, the low type faces the same $H$-report reward rule but generates each raw record with probability $1/2$. Hence, using high-type effort obedience and nonnegativity,
$\E[t_2\mid\tau_2^L,\widehat\tau_2=\tau_2^H,x_2=0]=\frac{t_2'(1)+t_2'(0)}2\ge\frac{t_2'(1)-t_2'(0)}2\ge\frac{k_2}{2\mu_2}$.
Equality holds at $t_2'(0)=0$, $t_2'(1)=k_2/\mu_2$, attainable by full-record disclosure. The low type obtains zero after its truthful report, so the positive deviation payoff violates screening. The argument uses conditional expected settlements and applies to arbitrary disclosure alphabets.
\end{proof}

\begin{proof}[Proof of Proposition~\ref{prop:R17_procurement_collateral}]
Given $(\widehat\tau,\px{}(\widehat\tau))$ with $\px{}_i(\widehat\tau)=1$, let $t_i'(0),t_i'(1)\in[-\ell,B]$. For the effort-capable type, hidden-action obedience and interim participation respectively require
\begin{equation}\label{eq:R17_collateral_ics}
 \mu_i[t_i'(1)-t_i'(0)]\ge k_i,
 \qquad \frac{1+\mu_i}{2}t_i'(1)
 +\frac{1-\mu_i}{2}t_i'(0)\ge k_i.
\end{equation}
From \eqref{eq:R17_collateral_ics} and
$-\ell\le t_i'(0),t_i'(1)\le B$,
\(
 B+\ell\ge t_i'(1)-t_i'(0)\ge\frac{k_i}{\mu_i},
\qquad
 t_i'(1)\ge\frac{k_i(1+\mu_i)}{2\mu_i}.
\)
These are precisely the necessary bounds in
\eqref{eq:R17_collateral_feasibility}. They are sufficient: reveal $y_i$, set
\[
 t_i'(0)=\max\left\{-\ell,\ k_i-\frac{k_i(1+\mu_i)}{2\mu_i}\right\},\qquad
 t_i'(1)=t_i'(0)+\frac{k_i}{\mu_i}.
\]
Indeed, the constructed success payment satisfies
\(
 t_i'(1)=\max\!\left\{\frac{k_i}{\mu_i}-\ell,
                 \frac{k_i(1+\mu_i)}{2\mu_i}\right\}\le B,
\)
where the last inequality follows exactly from the two conditions in
\eqref{eq:R17_collateral_feasibility}. This contract meets effort IC; its expected payment attains \eqref{eq:R17_collateral_minpayment}. Conversely, the first inequality of \eqref{eq:R17_collateral_ics} and $t_i'(0)\ge-\ell$ imply expected payment at least $k_i(1+\mu_i)/(2\mu_i)-\ell$, and participation implies payment at least $k_i$.

Without qualification, $\tau_2^H\in\mathcal T_2(\tau_2^L)$ and $\mathcal X_2(\tau_2^L)=\{0\}$. Reporting IC and high-type IR require, respectively,
\(\frac{t_2'(1)+t_2'(0)}2\leq0\), \( \frac{1+\mu_2}{2}t_2'(1)+\frac{1-\mu_2}{2}t_2'(0)\geq k_2.\) Together these give
\(
 k_2\le\frac{\mu_2}{2}[t_2'(1)-t_2'(0)]
 +\frac{t_2'(1)+t_2'(0)}{2}
 \le \mu_2 t_2'(1),
\)
so $t_2'(1)\ge k_2/\mu_2$; screening also implies $t_2'(0)\le-t_2'(1)\le-k_2/\mu_2$. This proves necessity of \eqref{eq:R17_uncertified_collateral}, even under arbitrary disclosure. For sufficiency, reveal the raw record and set
\(
 t_2'(1)=\frac{k_2}{\mu_2},\qquad
 t_2'(0)=-\frac{k_2}{\mu_2}.
\)
Under these rewards, the high type obtains zero utility from either $x_2=1$ or $x_2=0$ after reporting $H$, and zero from reporting $L$. The low type obtains zero from either report, with $\mathcal X_2(\tau_2^L)=\{0\}$. Thus truthful reporting and high-type effort constitute a JBNE under the stated tie selection.
\end{proof}

\begin{proof}[Proof of Proposition~\ref{prop:R16_procurement_optimum}]
Given $\mu_i,\omega_i$, Proposition~\ref{prop:R16_procurement_cost} and the posted-success constraint imply that a least-cost reward binds effort IC, $t_i(d=i)=k_i/(\mu_i\omega_i)$, so $\mu_i\omega_i B\ge k_i$. Conditional on effort, expected supplier payment is $k_i(1+\mu_i)/(2\mu_i)$, independent of $\omega_i$. Strict monotonicity of the release fee in $\omega_i$ gives
\(
\omega_i^*=\frac{k_i}{B\mu_i},\qquad
 t_i^*(d=i)=B,
\)
and substitution yields \eqref{eq:R16_procurement_optimal_rules}. Its second derivative on the positive real line is
\(
 \frac{k_i}{\mu_i^3}+c_i+\frac{3h k_i^2}{B^2\mu_i^4}>0,
\)
so the continuous objective has a unique minimizer on its compact interval. The interior first-order condition is \eqref{eq:R16_procurement_FOC}; boundary optima obey the corresponding derivative inequalities. Given $\widehat\tau_2=\tau_2^H$, the possible recommendations are $(1,0,0),(0,1,0),(0,0,0)$, yielding $v$ minus the minimized expression in \eqref{eq:R16_procurement_optimal_rules} for $i=1,2$, and zero, respectively. Given $\widehat\tau_2=\tau_2^L$, only $(1,0,0)$ and $(0,0,0)$ can be selected. Proposition~\ref{prop:R16_procurement_cost} verifies reporting and obedience whenever a supplier is awarded the contract; the all-zero allocation is obedient as well. The strict reversal is exhibited in Example~\ref{ex:R16_procurement_example}.
\end{proof}

\begin{proof}[Proof of Corollary~\ref{cor:R17_procurement_comparative_statics}]
The intervals in \eqref{eq:R16_procurement_optimal_rules} are nested as $\overline\mu_i$ increases; hence the minimized value is nonincreasing, and strict convexity yields strict improvement whenever the upper bound binds below the unconstrained minimizer. For an interior minimum, differentiate \eqref{eq:R16_procurement_FOC}. Its derivative with respect to $\mu_i$ is $4c_i\mu_i^3-k_i/2>0$ at the minimum, because it equals $\mu_i^3$ times the strictly positive second derivative of the reduced objective. Implicit differentiation therefore gives
\(
 \frac{\partial\mu_i^*}{\partial h}
 =\frac{k_i^2/B^2}{4c_i(\mu_i^*)^3-k_i/2}>0,
 \qquad
 \frac{\partial\mu_i^*}{\partial c_i}
 =-\frac{(\mu_i^*)^4}{4c_i(\mu_i^*)^3-k_i/2}<0.
\)
Since $\omega_i^*=k_i/(B\mu_i^*)$, \eqref{eq:R17_procurement_disclosure_power} follows and
\(\frac{\partial\omega_i^*}{\partial h}=-\frac{k_i}{B(\mu_i^*)^2}\frac{\partial\mu_i^*}{\partial h}<0\), \( \frac{\partial\omega_i^*}{\partial c_i}=-\frac{k_i}{B(\mu_i^*)^2}\frac{\partial\mu_i^*}{\partial c_i}>0.\) If the release fee is zero, the reduced precision objective remains strictly convex, but the release frequency need not be unique. For $h=0$, the policies
\((\omega_i,t_i(d=i))=\left(\frac{k_i}{B\mu_i^*},B\right) \) and \( \left(1,\frac{k_i}{\mu_i^*}\right)\)
with zero failure reward induce the same conditional expected reward for each $x_i\in\{0,1\}$. The equality
$\omega_i^* B=k_i/\mu_i^*$ preserves the conditional expected
settlement for each private action and hence the effort incentive
and expected procurement payment. Full release incurs no extra
publication fee when $h=0$. This is an equivalent implementation
within the stated reward-adjustment institution, not a general
strict preference for full disclosure.
\end{proof}

\end{document}